\documentclass[11pt,a4paper]{article}
\usepackage[utf8]{inputenc}
\usepackage{lmodern,microtype}
\usepackage[T1]{fontenc}
\usepackage[margin=24mm,top=25mm,bottom=25mm,headheight=15pt]{geometry}
\usepackage{amsmath,amssymb,amsthm,booktabs,xcolor,graphicx,fancyhdr,array}
\usepackage[section]{placeins}

\definecolor{jspblue}{HTML}{075a64}
\usepackage[colorlinks,urlcolor=jspblue,linkcolor=jspblue,citecolor=jspblue]{hyperref}

\newtheorem{theorem}{Theorem}
\newtheorem{corollary}{Corollary}
\newtheorem{proposition}{Proposition}
\newtheorem{lemma}{Lemma}
\theoremstyle{remark}
\newtheorem{remark}{Remark}

\newcommand{\E}{\mathbb E}
\newcommand{\Prb}{\mathbb P}
\newcommand{\HH}{\mathcal H}
\newcommand{\PP}{\mathcal P}
\newcommand{\QQ}{\mathcal Q}
\newcommand{\ZZ}{\mathcal Z}
\newcommand{\para}[1]{\par\smallskip\textbf{#1.}\enspace}

\usepackage{tikz}
\definecolor{rust}{HTML}{A3431E}

\hypersetup{pdfauthor={Frédéric Lechenault},pdfsubject={Statistical Mechanics and Disordered Systems},pdftitle={Positive pressure after the Shannon entropy density vanishes in a coalescing system}}
\begin{document}
\thispagestyle{fancy}
\begin{center}
{\LARGE\bfseries Positive pressure after the Shannon entropy\\[3pt] density vanishes in a coalescing system\par}
\bigskip
{\large\bfseries Fr\'ed\'eric Lechenault\par}
\smallskip
{\small\itshape Laboratoire de Physique de l'\'Ecole Normale Sup\'erieure, ENS, Universit\'e PSL, CNRS,\\
Sorbonne Universit\'e, Universit\'e Paris Cit\'e, 24 rue Lhomond, F-75005 Paris, France\par}
\smallskip
{\small E-mail: \href{mailto:frederic.lechenault@phys.ens.fr}{\texttt{frederic.lechenault@phys.ens.fr}}\par}
\end{center}
\begin{abstract}
A uniform sample of a coalescing system can miss the trajectories that determine its pressure. We prove this for $2^L$ residues of the shortened $3x+1$ map driven by common binary digits. After $L+\lfloor\tau L\rfloor$ steps the Shannon entropy per initial bit of the affine classes vanishes at and above $\tau_c=\log3/\log(4/3)$, while exponentially many classes survive for $\tau<2\tau_c$. For $\tau_c<\tau<2\tau_c$, every fixed $\alpha>0$ and window of length $\lfloor\alpha L\rfloor$ give zero limiting pressure at sufficiently small positive inverse temperature and positive lower limiting pressure at sufficiently large inverse temperature. In the latter regime we identify, before observation, classes of exponentially small total uniform mass that carry asymptotically all the Gibbs weight. Their trajectories have kept their width above one throughout the common preparation. Deleting all classes below a suitable uniform mass threshold and normalizing the survivors leaves a pressure tending to zero. We obtain explicit bounds by preserving the disorder law during a change of measure and exploiting a constraint on two consecutive parities. At $(\alpha,\beta)=(0.215,0.8)$ positivity holds through $\tau=4.595$ and the pressure vanishes from $\tau=7.43$ onward.


\end{abstract}

\section{Three ways to sample a coalescing system}\label{sec:intro}

Suppose that two trajectories, once merged, receive the same reward at every subsequent step. Prepare a large family of trajectories without rewarding them, then turn on the reward for a fixed time window. How much does one lose by discarding a set of initial conditions of vanishing probability before opening the window?

There are three natural measurements. Count the distinct states at entry. Draw a uniform initial condition and ask how much information is needed to specify its entry state. Finally weight each trajectory by the exponential of its score in the window. The first measurement counts each class once, the second samples it in proportion to its size, and the third tests whether a future gain can pay for a small initial mass.

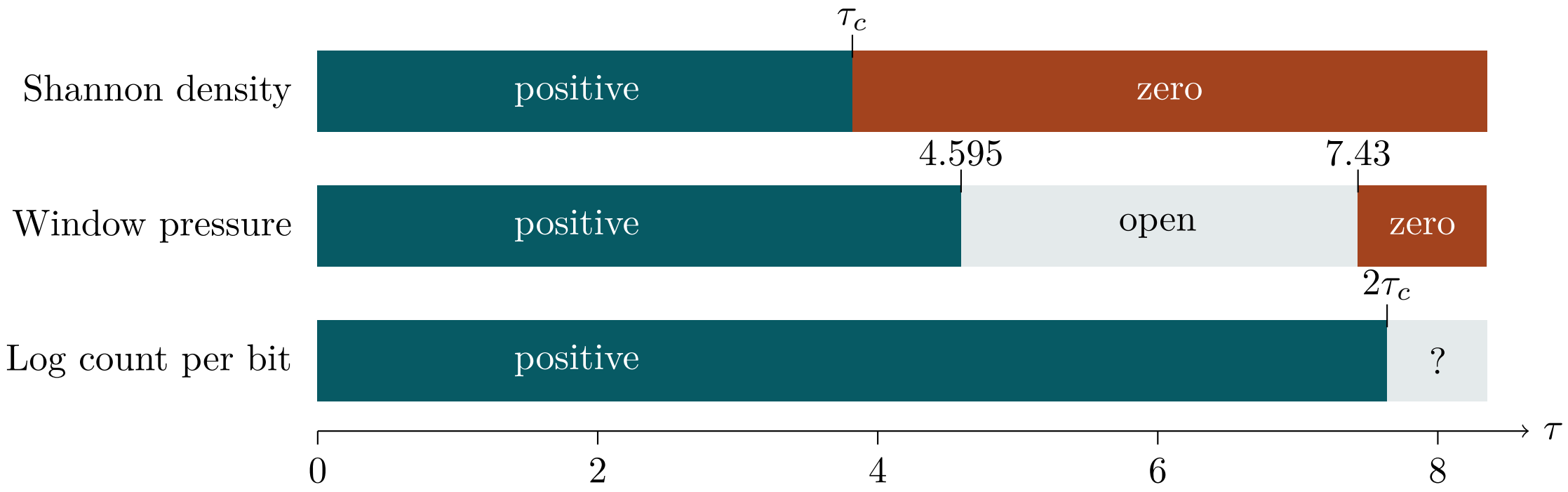
\begin{figure}[!htbp]
\centering
\begin{tikzpicture}[x=1.32cm,y=1.27cm,font=\small]
\definecolor{pale}{HTML}{E4EAEB}
\foreach \y/\name in {2/Shannon density,1/Window pressure,0/Log count per bit}{
\node[anchor=east] at (-.08,\y){\name};
\fill[pale] (0,\y-.30) rectangle (8.35,\y+.30);}
\foreach \y/\x in {2/3.81884,1/4.595,0/7.63768}{
\fill[jspblue] (0,\y-.30) rectangle (\x,\y+.30);
\node[white] at (1.85,\y){positive};}
\foreach \y/\x in {2/3.81884,1/7.43}{
\fill[rust] (\x,\y-.30) rectangle (8.35,\y+.30);
\node[white] at ({(\x+8.35)/2},\y){zero};}
\node at (6,1){open};
\node at (8,0){?};
\foreach \x/\y/\s in {3.81884/2/{\tau_c},4.595/1/{4.595},7.43/1/{7.43},7.63768/0/{2\tau_c}}{
\draw (\x,\y+.25)--(\x,\y+.42) node[above,inner sep=1pt]{$\s$};}
\draw[->] (0,-.52)--(8.65,-.52) node[right]{$\tau$};
\foreach \x in {0,2,4,6,8}{\draw (\x,-.52)--(\x,-.62) node[below]{$\x$};}
\end{tikzpicture}
\caption{Proved regimes at $\alpha=0.215$ and $\beta=0.8$. Positive denotes a strictly positive lower limit for the pressure and a positive lower bound in probability for the scaled log count. The count bound holds for $\tau<2\tau_c$. The grey intervals show what these estimates leave undecided.}\label{fig:bands}
\end{figure}

\subsection{Separation of the three scales}
Fix $\tau\ge0$, $\alpha>0$ and $\beta>0$ as $L\to\infty$, always taking $n\ge1$. Write $p_\nu$ for the fraction of initial residues in entry class $\nu$, $\widetilde U_t$ for the class count and $S_\nu$ for its sum of $n=\lfloor\alpha L\rfloor$ parity signs. The next section gives the precise construction. Set
\[
 H=-\sum_\nu p_\nu\log p_\nu,\qquad
 F_L=\frac1n\log\sum_\nu p_\nu e^{\beta S_\nu},\qquad
 W_\nu=p_\nu e^{\beta S_\nu-nF_L}.
\]
Thus $\E F_L$ is a pressure relative to the uniform probability measure. The normalization removes the initial entropy $L\log2$.

\begin{theorem}[Entropy, pressure and surviving classes]\label{thm:main}
Let $\tau_c=\log3/\log(4/3)$ and $a=1/(2\tau_c)$.
\begin{enumerate}
\item $\E H/L\to [(\log3)/2-\tau\log(2/\sqrt3)]_+$. For every $\tau<2\tau_c$ and $\epsilon>0$, with probability tending to one,
\[
 L^{-1}\log\widetilde U_t\ge \frac{1-a\tau}{1+a}\log2-\epsilon .
\]
\item For $\tau\le\tau_c$, $F_L$ exceeds a positive constant with probability tending to one. For $\tau_c<\tau<2\tau_c$ there exist $0<\beta_-\le\beta_+<\infty$ depending on $\tau,\alpha$ such that $F_L\to0$ in probability for $0<\beta<\beta_-$ and $F_L$ exceeds a positive constant with probability tending to one for $\beta>\beta_+$. The corresponding statements for $\E F_L$ are convergence to zero and strict positivity of the lower limit.
\item At $(\alpha,\beta)=(0.215,0.8)$ the positive conclusion holds for every fixed $0\le\tau\le4.595$ and the zero conclusion for every fixed $\tau\ge7.43$.
\end{enumerate}
\end{theorem}
\begin{proof}
Theorem~\ref{thm:shannon} and Corollary~\ref{cor:count} give the first part. For the second, the sufficient small-$\beta$ test~\eqref{eq:easy_zero} has a strictly positive right hand side above $\tau_c$. In~\eqref{eq:duration} any admissible fixed $x>0$ gives unbounded gain as $\beta$ grows. Below $\tau_c$ small $x$ has zero cost and at equality its cost is $O(x^2)$, whereas the gain is linear. Apply Theorem~\ref{thm:positive}. Since $|F_L|\le\beta$, these probability bounds imply the mean statements. The witness at $4.595$ in Table~\ref{tab:transfer} gives strict gain by Theorem~\ref{thm:transfer}. Interpolating the preparation as in Section~\ref{sec:adaptive_width} preserves this gain down to $\tau_c$. Table~\ref{tab:zerotest} verifies the zero-pressure test at $7.43$, and the negative coefficient of $1+\tau$ in~\eqref{eq:zero_test} preserves it at later times.
\end{proof}

\para{An experiment at fixed disorder}
Set $(\tau,\alpha,\beta)=(4.595,.215,.8)$. Delete all classes of uniform mass at most $e^{-.003L}$ before observing the window. Renormalize what remains and read the very same window bits. The retained labels have uniform mass tending to one, yet their pressure tends to zero. With all labels present the pressure exceeds $.00003382$ with probability tending to one. In a separate experiment the same conclusion holds if we keep only classes in which at least one trajectory has reached unit width during preparation. Corollary~\ref{cor:deletion} proves both comparisons. Its vanishing-pressure statement requires no assumption on the pressure before deletion.

\begin{corollary}[Where the Gibbs mass goes]\label{cor:rare}
Suppose $\tau\ge\tau_c$ and $\Prb(F_L\ge f)\to1$ for some $f>0$. For any $0<d<\alpha f^2/(2\beta^2)$ let $A_d=\{\nu:p_\nu\le e^{-dL}\}$. Then
\[
 \sum_{\nu\in A_d}p_\nu\longrightarrow0,\qquad
 \sum_{\nu\in A_d} W_\nu\longrightarrow1
 \quad\text{in probability}.
\]
For $\tau>\tau_c$ the first sum even has exponentially small expectation. The second sum differs from one by an exponentially small amount with probability tending to one.
\end{corollary}
\begin{proof}
The first sum is at most $H/(dL)$. For $\tau>\tau_c$ it is also bounded by $e^{-(1-m)dL}\sum_\nu p_\nu^m$ with $m=m_c(\tau)<1$. Theorem~\ref{thm:multifractal} bounds the expectation of the sum by a polynomial. For the second claim choose $\beta\sqrt{2d/\alpha}<u<f$. Given the preparation, at most $e^{dL}$ classes lie outside $A_d$. Each score is a sum of independent fair signs under the fresh disorder. The probability that any such score exceeds $nu/\beta$ is at most $\exp(dL-nu^2/(2\beta^2))$. Off this event and on $F_L\ge f$, their total Gibbs weight is at most $e^{-n(f-u)}$. In particular
\[
 \Prb\{W(A_d^c)>e^{-n(f-u)}\}
 \le \Prb(F_L<f)+\exp\{dL-nu^2/(2\beta^2)\},
\]
where $W(A_d^c)=\sum_{\nu\notin A_d}W_\nu$. The first term need only be $o(1)$. Section~\ref{sec:geometry} gives a direct geometric proof of exponential rarity and extends the range of $d$.
\end{proof}

\subsection{Why the preparation matters}
The random energy model and polymers on trees provide two points of comparison~\cite{Derrida1981,DerridaSpohn1988}. Here a single stream of bits drives even the paths that have yet to meet: sequential binary shift-and-add steps~\cite{MichelRogierLechenault2025} merge distinct register states irreversibly, compressing the addressable state space much as in common-drive multistable memories~\cite{JulesMichelDouinLechenault2023}. Their scores have identical one-path laws. Independence across classes would change the problem. The cumulative pressure studied in~\cite{Lechenault2026I} rewards trajectories during the common evolution. By postponing the tilt we can ask which part of the unbiased distribution supplies the pressure. Corollary~\ref{cor:rare} identifies a set using only information available before the window opens. It leaves open how many members of that set compete after reweighting.

At zero extra preparation, let $\phi_L^{\rm arith}$ denote the expected logarithm of the unnormalized sum divided by $L$, with $n$ rewarded steps. Then $\E F_L=(L/n)(\phi_L^{\rm arith}-\log 2)$. At positive preparation length, subtracting two cumulative log partition sums would weight the entry classes by their past scores. Here the preparation fixes only their uniform masses.

Section~\ref{sec:geometry} separates trajectories by the first time their width reaches one. This distinction controls both the Gibbs mass of rare classes and the upper bounds of Sections~\ref{sec:window_pressure} and~\ref{sec:zero_region}. The lower bound pays a preparation cost to retain a spread of states. A first construction earns the full annealed gain on a short prefix (Section~\ref{sec:positive}). Allowing dependent input bits and using the residual entropy after this prefix extends the range. The last improvement comes from a two-step arithmetic constraint (Section~\ref{sec:transfer}). Readers interested in the resulting bounds can proceed directly to Sections~\ref{sec:slices} and~\ref{sec:fp_phase}.

\section{Preparation, observation and the three observables}\label{sec:model}
We use the shortened map~\cite{Lagarias1985,BernsteinLagarias1996}
\begin{equation}\label{eq:T_def}
 T(x) := \frac{3^{e(x)} x + e(x)}{2}, \qquad e(x) := x\bmod 2 \in \{0,1\}.
\end{equation}
At depth $d$ the parity word is a bijection on residues modulo $2^d$. Indeed, fixing the low bit leaves an affine function with odd slope in the unread bits. Iteration recovers each successive input bit from the corresponding parity. We use this finite identity throughout. No assumption about infinite integer orbits is needed.

Fix an initial bit depth $L\ge 1$, a preparation horizon $t=\lfloor\tau L\rfloor$ ($\tau\ge 0$), and an active observation window of duration $n=\lfloor\alpha L\rfloor$ ($\alpha>0$). All statements with a window pressure or overlap assume $n\ge1$, equivalently $L\ge\lceil1/\alpha\rceil$. We allow $t=0$. Let $J\in\{0,1,\ldots,2^t-1\}$ and $Z\in\{0,1,\ldots,2^n-1\}$ denote independent uniform binary disorder integers. To each microstate (initial residue) $r\in\{0,1,\ldots,2^L-1\}$ we associate the starting integer
\begin{equation}\label{eq:Xr_def}
 X_r := 2^{L+t} Z + 2^L J + r .
\end{equation}
Because each application of~$T$ divides by~$2$ once, the first $L+t$ parity bits of $X_r$ depend exclusively on $(r,J)$ and not on~$Z$: after $L+t$ unbiased preparation steps, trajectory~$r$ enters the active window in the affine state
\begin{equation}\label{eq:entry_state}
 T^{L+t}(X_r) = 3^{K_{L+t}(r,J)} Z + B_{L+t}(r,J), \qquad B_{L+t}(r,J) := T^{L+t}(2^L J + r),
\end{equation}
where $K_{L+t}(r,J)\in\{0,\ldots,L+t\}$ counts the odd steps executed during preparation. Over the subsequent $n$~window steps $j\in\{0,\ldots,n-1\}$, let $e_j^r(J,Z) := T^{L+t+j}(X_r)\bmod 2\in\{0,1\}$ denote the $(j+1)$-st window parity bit, $\sigma_j^r(J,Z) := 2e_j^r(J,Z)-1\in\{-1,+1\}$ the associated Ising parity spin, and define the window action, Hamming disagreement count, and temporal parity overlap:
\begin{equation}\label{eq:S_D_Q}
 S_r := \sum_{j=0}^{n-1}\sigma_j^r(J,Z), \qquad
 D := \sum_{j=0}^{n-1}\mathbf 1_{\{\sigma_j^{r_a}\neq\sigma_j^{r_b}\}}, \qquad
 Q(r_a,r_b;J,Z) := \frac{1}{n}\sum_{j=0}^{n-1}\sigma_j^{r_a}\sigma_j^{r_b} = 1 - \frac{2D}{n}.
\end{equation}
For a fixed disorder realization $\omega=(J,Z)$ and reference inverse temperature $\beta_a\ge 0$, let
\begin{equation}\label{eq:gibbs_def}
 \mu_{\beta_a,\omega}(r) := \frac{2^{-L}\exp\!\big(\beta_a S_r(\omega)\big)}{\ZZ_n(\omega;\beta_a)}, \qquad
 \ZZ_n(\omega;\beta_a) := \frac{1}{2^L}\sum_{r=0}^{2^L-1}\exp\!\big(\beta_a S_r(\omega)\big),
\end{equation}
where $\omega=(J,Z)$. Unless specified otherwise we use $\beta_a=\beta$. Conditional on $J$, each fixed trajectory has a uniform window word by the same bijection applied to the odd slope in~\eqref{eq:entry_state}. Different trajectories use exactly the same bits.
\subsection{Class masses and pressure}
By~\eqref{eq:entry_state}, two microstates $r_1,r_2\in\{0,\ldots,2^L-1\}$ enter the window at step $L+t$ with identical affine dependence on all future bits~$Z$ if and only if they belong to the same depth-$(L+t)$ balanced-coalescence class $\nu=(K_{L+t}(r,J),B_{L+t}(r,J))$. Let $\PP_{L+t}(J)=\{\mathcal C_1(J),\ldots,\mathcal C_{\widetilde U_t(J)}(J)\}$ denote the resulting partition of $\{0,\ldots,2^L-1\}$, with normalized class masses $p_\nu(J):=2^{-L}|\mathcal C_\nu(J)|$ ($\sum_{\nu=1}^{\widetilde U_t(J)}p_\nu(J)=1$). For $m\ge 0$, the quenched $m$-R\'enyi entropy of $\PP_{L+t}(J)$ is
\begin{equation}\label{eq:Renyi_def}
 \HH_m\big(\PP_{L+t}(J)\big) := \frac{1}{1-m}\log\sum_{\nu=1}^{\widetilde U_t(J)} p_\nu(J)^m \;\; (m\neq 1), \quad
 \HH_1\big(\PP_{L+t}(J)\big) := -\sum_{\nu=1}^{\widetilde U_t(J)} p_\nu(J)\log p_\nu(J),
\end{equation}
so $\HH_0(\PP_{L+t})=\log\widetilde U_t(J)$ is the logarithm of the number of surviving affine classes and $\HH_1(\PP_{L+t})=-\E_{r_a}[\log W_{L+t}(r_a,J)\mid J]$, where $W_{L+t}(r_a,J):=p_{\nu(r_a)}(J)$ is $r_a$'s cluster weight. Denoting by $\PP_{L+t}^{\mathrm{int}}(J)$ the coarser \emph{intercept partition} by $B_{L+t}(r,J)$ alone (of size $U_t(J)\le\widetilde U_t(J)$), each integer $B$ splits into at most $L+t+1$ values of $K_{L+t}$, so
\begin{equation}\label{eq:aff_vs_orb}
 0 \;\le\; \HH_1\big(\PP_{L+t}(J)\big) - \HH_1\big(\PP_{L+t}^{\mathrm{int}}(J)\big) \;\le\; \log(L+t+1) = O(\log L)
\end{equation}
pointwise for every~$J$. The intercept is the integer at $Z=0$. Grouping by the realized integer $3^K Z+B$ for a fixed $Z$ gives the same entropy bound because the count recovers the intercept. The partitions can differ. At $L=3,t=0$, residues 1 and 4 have $(K,B)=(2,2)$ and $(1,2)$. At $Z=1$ the realized integers are 11 and 5, whose second parities differ.

Finally, let $\QQ_{t,n}(J,Z)$ denote the partition of $\{0,\ldots,2^L-1\}$ according to the realized $n$-bit window parity word $\boldsymbol e(r;J,Z)=(e_0^r(J,Z),\ldots,e_{n-1}^r(J,Z))\in\{0,1\}^n$.

The third observable is the quenched pressure per window step
\begin{equation}\label{eq:phi_q_def}
 \varphi_{\mathrm{q},n}(\beta) := \frac{1}{n}\,\E_{J,Z}\!\big[\log\ZZ_n(J,Z;\beta)\big]
 = \frac{1}{n}\,\E_{J,Z}\!\left[\log\!\left(\sum_{\nu=1}^{\widetilde U_t(J)} p_\nu(J)\,e^{\beta S_\nu(Z)}\right)\right] \in [0,\log\cosh\beta],
\end{equation}
where $S_\nu(Z)$ is the common window action of class~$\nu$, and the bounds follow from Jensen's inequality ($\E_Z[S_\nu(Z)]=0$ and $\E_Z[e^{\beta S_\nu(Z)}]=(\cosh\beta)^n$). Revealing the window bits $Z=\sum_{j=0}^{n-1}z_j 2^j$ sequentially yields an exact martingale decomposition.

The preparation contributes no Boltzmann factor. In particular extending the preparation and extending the observation window define different experiments. We use natural logarithms except where a base is indicated. Write $h(p)=-p\log p-(1-p)\log(1-p)$ with $0\log0=0$. Let $p_*$ be the unique root in $(1/2,1)$ of $h(p_*)=p_*\log3$ and put $c=h(p_*)$. Two useful scales are
\begin{equation}\label{eq:two_thresholds}
 \tau_c := \frac{\frac12\log 3}{\log 2 - \frac12\log 3} = \frac{\log 3}{\log(4/3)} \simeq 3.81884,
 \qquad
 \tau_{\mathrm{ext}} := \frac{c}{\log 2 - c} \simeq 27.8887,
\end{equation}
where only the first is identified as a sharp threshold. For the second we prove a sufficient counting bound.
\subsection{A field probing the same window}
All pressure estimates can be read at $\lambda=0$. To record what the constructions imply about overlap, draw $r_a$ uniformly, keep its word fixed and give a second word an extra weight $\exp(\lambda nQ)$. In the convention of Franz and Parisi~\cite{FranzParisi1997} the resulting pressure is
\begin{equation}\label{eq:FP0_def}
 \Phi_n^{\mathrm{FP},0}(\beta,\lambda) := \frac{1}{n}\,\E_{r_a,J,Z}\!\left[\log\!\left(\frac{1}{2^L}\sum_{r_b=0}^{2^L-1}\exp\!\big(\beta S_{r_b} + \lambda n\,Q(r_a,r_b;J,Z)\big)\right)\right].
\end{equation}
Here $q_{\mathrm{EA},n}(0)$ denotes the mean overlap of two independent uniform residues in the same disorder. Section~\ref{sec:fp_phase} studies the response to the field.

\section{What survives the loss of Shannon entropy?}\label{sec:renyi}
\subsection{The mass seen by a uniform residue}
\begin{theorem}[Sharp bulk coalescence transition of the quenched Shannon entropy]\label{thm:shannon}
Set $t=\lfloor\tau L\rfloor$ and $n=\lfloor\alpha L\rfloor$ with $\tau\ge 0$ and $\alpha>0$. Unconditionally:
\begin{enumerate}
\item \emph{(Exact piecewise-linear thermodynamic limit).} Both $\PP_{L+t}(J)$ and $\PP_{L+t}^{\mathrm{int}}(J)$ obey
\begin{equation}\label{eq:s_cluster}
\begin{aligned}
 s_{\mathrm{cluster}}(\tau) &:= \lim_{L\to\infty}\frac{1}{L}\,\E_J\!\Big[\HH_1\big(\PP_{L+t}(J)\big)\Big]
 = \lim_{L\to\infty}\frac{1}{L}\,\E_J\!\Big[\HH_1\big(\PP_{L+t}^{\mathrm{int}}(J)\big)\Big] \\
 &= \left[\frac{1}{2}\log 3 - \tau\Big(\log 2 - \frac{1}{2}\log 3\Big)\right]_+ ,
\end{aligned}
\end{equation}
vanishing identically for all $\tau\ge\tau_c=\log 3/\log(4/3)\simeq 3.81884$ with a slope discontinuity at~$\tau_c$.
\item \emph{(Window parity-word entropy bracket).} The window parity-word partition $\QQ_{t,n}(J,Z)$ satisfies at every finite $(L,t,n)$ the deterministic inequality $\HH_1(\PP_{L+t}(J))-\HH_1(\PP_{L+t+n}(2^t Z+J))\le\HH_1(\QQ_{t,n}(J,Z))\le\min\{\HH_1(\PP_{L+t}(J)),n\log 2\}$, and hence unconditionally
\begin{equation}\label{eq:Q_entropy_bracket}
\begin{aligned}
 s_{\mathrm{cluster}}(\tau) - s_{\mathrm{cluster}}(\tau+\alpha)
 &\le \liminf_{L\to\infty}\frac{1}{L}\E_{J,Z}\!\Big[\HH_1\big(\QQ_{t,n}(J,Z)\big)\Big] \\
 &\le \limsup_{L\to\infty}\frac{1}{L}\E_{J,Z}\!\Big[\HH_1\big(\QQ_{t,n}(J,Z)\big)\Big]
 \le \min\!\big\{s_{\mathrm{cluster}}(\tau),\,\alpha\log 2\big\}.
\end{aligned}
\end{equation}
\end{enumerate}
\end{theorem}

\begin{proof}
(1)~Put $N:=L+t$. When $(r,J)$ is uniform on $\{0,\ldots,2^L-1\}\times\{0,\ldots,2^t-1\}$, $X_0:=2^L J+r$ is uniform on $\{0,\ldots,2^N-1\}$, so by dyadic bijection~\cite{BernsteinLagarias1996} its first $N$ parity bits $(e_0,\ldots,e_{N-1})\in\{0,1\}^N$ are i.i.d.\ $\mathrm{Bernoulli}(1/2)$. Iterating~\eqref{eq:T_def} $N$~times gives
\begin{equation}\label{eq:TN_expand}
 T^N(2^L J + r) = \frac{3^{K_N} J}{2^t} + \frac{3^{K_N} r}{2^N} + R_N(r,J), \qquad
 R_N(r,J) := \sum_{m=0}^{N-1} e_m\,\frac{3^{K_{\mathrm{suf}}(m+1)}}{2^{N-m}},
\end{equation}
where $K_N=\sum_{m=0}^{N-1}e_m$ and $K_{\mathrm{suf}}(m+1):=\sum_{u=m+1}^{N-1}e_u$. Fix $\varepsilon>0$ and define the good microstate set at fixed~$J$:
\[
 \mathcal G_\varepsilon(J) := \Big\{r\in\{0,\ldots,2^L-1\} : |K_N(r,J)-\tfrac{N}{2}|\le\varepsilon L \;\text{ and }\; \forall s\le N,\; K'_{\mathrm{suf}}(s)\log 3 - s\log 2 \le \varepsilon L\Big\},
\]
where $K'_{\mathrm{suf}}(s):=\sum_{u=N-s}^{N-1}e_u\ge K_{\mathrm{suf}}(N-s+1)$. Under the joint uniform measure on $(r,J)$, Hoeffding's inequality gives $\Prb(|K_N-N/2|>\varepsilon L)\le 2e^{-2\varepsilon^2 L^2/N}$. Moreover, for each $s\in\{1,\ldots,N\}$, $\E[\exp\{\frac12(e_u\log 3-\log 2)\}]=(1+\sqrt 3)/(2\sqrt 2)<1$, so Chernoff's bound and a union bound over $1\le s\le N$ yield $\Prb(\exists s : K'_{\mathrm{suf}}(s)\log 3-s\log 2>\varepsilon L)\le N e^{-\varepsilon L/2}$. Hence $q_{\mathrm{bad}}(J):=1-2^{-L}|\mathcal G_\varepsilon(J)|$ satisfies $\E_J[q_{\mathrm{bad}}(J)]\le (N+2)e^{-c_\varepsilon L}\to 0$ exponentially in~$L$.

\emph{Upper bound.} Fix $J$ and $k\in\{0,\ldots,N\}$ with $|k-N/2|\le\varepsilon L$. For every $r\in\mathcal G_\varepsilon(J)$ with $K_N(r,J)=k$, we have $0\le R_N(r,J)\le\sum_{s=1}^N e^{\varepsilon L}=N e^{\varepsilon L}$ and $0\le 3^k r/2^N < 3^k 2^{-t}\le \exp(L[\frac12\log 3-(t/L)(\log 2-\frac12\log 3)+\varepsilon\log 3])$. By~\eqref{eq:TN_expand}, the integer $T^N(2^L J+r)$ lies in $[\frac{3^k J}{2^t},\,\frac{3^k J}{2^t}+3^k 2^{-t}+N e^{\varepsilon L}]$, so across all $k$ with $|k-N/2|\le\varepsilon L$, good residues occupy deterministically at most
\[
 M_{\mathrm{good}}(L) := (N+1)\Big(2 + \big\lfloor \exp\!\big(L[\tfrac12\log 3-(t/L)(\log 2-\tfrac12\log 3)+\varepsilon\log 3]\big) + N e^{\varepsilon L}\big\rfloor\Big)
\]
classes of $\PP_{L+t}(J)$, while bad residues occupy at most $2^L$ classes. Separating good and bad residues via grouping concavity of Shannon entropy gives $\HH_1(\PP_{L+t}(J))\le h(q_{\mathrm{bad}}(J))+\log M_{\mathrm{good}}(L)+q_{\mathrm{bad}}(J)L\log 2$. Dividing by~$L$, averaging over~$J$ (using $\E[h(q_{\mathrm{bad}})]\le h(\E[q_{\mathrm{bad}}])\to 0$), and sending $L\to\infty$ followed by $\varepsilon\downarrow 0$ yields $\limsup_{L\to\infty}L^{-1}\E_J[\HH_1(\PP_{L+t}(J))]\le s_{\mathrm{cluster}}(\tau)$.

\emph{Lower bound.} Nonnegativity $\HH_1\ge 0$ covers $\tau\ge\tau_c$. For $0\le\tau<\tau_c$, fix~$J$ and draw $r\sim\mathrm{Unif}\{0,\ldots,2^L-1\}$. Let $C:=(K_N(r,J),T^N(2^L J+r))$ and $I:=\mathbf 1_{\{r\in\mathcal G_\varepsilon(J)\}}$. By the Shannon chain rule,
\[
 L\log 2 = H(r\mid J) = H(C\mid J) + H(r\mid C,J) \le \HH_1\big(\PP_{L+t}(J)\big) + h\big(q_{\mathrm{bad}}(J)\big) + H(r\mid C,I,J).
\]
Conditional on $I=1$ and $C=(k,y)$, we have $|k-N/2|\le\varepsilon L$ and $0\le R_N(r,J)\le N e^{\varepsilon L}$, so~\eqref{eq:TN_expand} confines the integer $r=2^N 3^{-k}(y-R_N(r,J))-2^L J$ to an interval of width $2^N 3^{-k} N e^{\varepsilon L}\le N e^{\varepsilon(1+\log 3)L}\exp(L[(1+\tau)\log 2-\frac{1+\tau}{2}\log 3])$, bounding $H(r\mid C=(k,y),I=1,J)$ by the logarithm of $1$~plus this width. Since $H(r\mid C,I=0,J)\le L\log 2$ occurs with probability $q_{\mathrm{bad}}(J)$, averaging over~$J$ gives $L^{-1}\E_J[H(r\mid C,I,J)]\le (1+\tau)\log 2-\frac{1+\tau}{2}\log 3+\varepsilon(1+\log 3)+o(1)$. Subtracting from $\log 2$ and letting $\varepsilon\downarrow 0$ yields $\liminf_{L\to\infty}L^{-1}\E_J[\HH_1(\PP_{L+t}(J))]\ge\log 2-[(1+\tau)\log 2-\frac{1+\tau}{2}\log 3]=s_{\mathrm{cluster}}(\tau)$, and~\eqref{eq:aff_vs_orb} transfers the limit to $\PP_{L+t}^{\mathrm{int}}(J)$.

(2)~At fixed $(J,Z)$, knowing $C_t(r)=(K_{L+t},B_{L+t})$ fixes $T^{L+t}(X_r)=3^{K_{L+t}}Z+B_{L+t}$ and hence deterministically fixes both the window parity word $\boldsymbol e(r;J,Z)=(e_0,\ldots,e_{n-1})$ and the depth-$(L+t+n)$ class $C_{t+n}(r)=(K_{L+t+n},B_{L+t+n})$ (with $J_{\mathrm{full}}=2^t Z+J$). Conversely, given $(\boldsymbol e,C_{t+n})$, one recovers $K_{L+t}=K_{L+t+n}-\sum_{j=0}^{n-1}e_j$ uniquely and inverts the $n$~known injective affine steps $y_j=(2y_{j+1}-e_j)/3^{e_j}$ backward from $y_n=B_{L+t+n}$ to $y_0=3^{K_{L+t}}Z+B_{L+t}$, recovering $B_{L+t}$ uniquely. Thus $C_t\leftrightarrow (\boldsymbol e,C_{t+n})$ is a bijection at every fixed $(J,Z)$, so $\HH_1(\PP_{L+t}(J))=H(\boldsymbol e,C_{t+n}\mid J,Z)\le \HH_1(\QQ_{t,n}(J,Z))+\HH_1(\PP_{L+t+n}(2^t Z+J))$, while $\HH_1(\QQ_{t,n})\le\min\{\HH_1(\PP_{L+t}),n\log 2\}$ holds trivially. Since $2^t Z+J$ is uniform on $\{0,\ldots,2^{t+n}-1\}$, taking $L^{-1}\E_{J,Z}$ and applying~(1) with $(t+n)/L\to\tau+\alpha$ (the same proof allows any such sequence) yields~\eqref{eq:Q_entropy_bracket}.
\end{proof}

\begin{remark}[Entropy and counting complexity]\label{rem:hierarchy}
The upper extinction cone alone cannot establish positive counting complexity. Lemma~\ref{lem:spread} supplies the needed lower bound for $\tau<2\tau_c$, independently of the Shannon limit. Also, $H_1=o(L)$ does not imply a positive participation ratio; the uniform law on $\lceil e^{\sqrt L}\rceil$ classes has $H_1/L\to0$ and $\sum_\nu p_\nu^2\to0$. The sufficient horizon $\tau_{\mathrm{ext}}$ is not asserted to be optimal. For odd multipliers $q\ge5$, positive unbiased logarithmic drift prevents reuse of the present contraction argument but does not itself classify their entropy transitions.
\end{remark}

\subsection{The cost of keeping a spread of entry states}
A rare set can be large in cardinality. To construct one, reserve $xL$ bits for the future spread and bias the odd count in the remaining bits. The following notation will also serve for the pressure lower bound.
Write $I(u)=I_{1/2}(u)=\log 2-h(u)$ and set
\[
 a=\frac{\log 2}{\log 3}-\frac12=\frac{1}{2\tau_c},\qquad
 g=\log\cosh\beta,\qquad
 u_\tau(x)=\frac{a(\tau+x)}{1-x}.
\]
The duration $x$ is measured in units of $L$. Define
\begin{equation}\label{eq:duration}
 \begin{aligned}
 \mathcal X_{\tau,\alpha}
   &=\{x:\ 0<x\le\alpha,\ (1+a)x<1-a\tau\},\\
 C_\tau(x)&=(1-x)I\big(\max\{1/2,u_\tau(x)\}\big),\qquad
 B_\tau(x)=xg-C_\tau(x),\\
 \mathcal B(\tau,\alpha,\beta)
   &=\alpha^{-1}\sup\big(\{0\}\cup\{B_\tau(x):x\in\mathcal X_{\tau,\alpha}\}\big).
 \end{aligned}
\end{equation}
The strict inequality in $\mathcal X_{\tau,\alpha}$ ensures $x<1$ and $u_\tau(x)<1$. The zero option is separate from the cost of selecting a rare type.
\subsection{Preparation with free high bits}\label{sec:prep_bits}

We first work without a restriction on the observation length. Fix $0<x<(1-a\tau)/(1+a)$, set $N=L+t$, $h_0=\lfloor xL\rfloor$, $q=2^{h_0}$ and $b=\lceil L^{3/5}\rceil$. Write $K=K_N$, $B=B_N$ and $W_K=3^K2^{-t}$, so that~\eqref{eq:TN_expand} reads $B=W_K(J+r/2^L)+R_N$.

\begin{lemma}[Dispersion of selected residues]\label{lem:spread}
There is a deterministic subset of residues of uniform mass $P_L=\exp(-LC_\tau(x)+o(L))$. Under the uniform law on this subset, retain a further selection depending on $J$. Let $\mu_K(c)$ be the resulting subprobability at exponent $K$ and $B\equiv c\bmod q$, with $w_K=\sum_c\mu_K(c)$ and $m_*=\sum_Kw_K$. Then $m_*\to1$ in probability over $J$, and for all sufficiently large $L$, uniformly in $J$,
\begin{equation}\label{eq:cap}
 \begin{aligned}
 \#\{K:w_K>0\}&=O(b),\qquad
 \max_{K,c}\mu_K(c)\le3(1+\log L)/q,\\
 \mathcal D&:=q\sum_{K:w_K>0}\frac{\sum_c\mu_K(c)^2}{w_K}=O(b\log L).
 \end{aligned}
\end{equation}
\end{lemma}

\begin{proof}
Suppose $1/2\le u_\tau(x)<1$. Take $m=h_0+4b$, $d=L-m$ and write $r=z+2^d y$, with $z$ on $d$ bits and $y$ on $m$ bits. Select the type with $K_d(z)=k_L$, the nearest integer to
\[
 (t+h_0+2b)(a+1/2)-(t+m)/2 .
\]
By the parity bijection $P_L=2^{-d}\binom{d}{k_L}$, and $k_L/d\to u_\tau(x)$, proving the cost by Stirling's formula. This includes $u_\tau(x)=1/2$, where the logarithmic cost is $o(L)$. For each selected $z$, the integer $y+2^mJ$ is uniform on $m+t$ bits under the joint law of $y,J$. Its coefficient after $d$ steps is odd. Thus the remaining $m+t$ preparation parities are independent fair bits under this law. The mean of $\log_2 W_K$ is $h_0+2b+O(1)$ and its variance is $O(L)$. Retain $h_0+b\le\log_2W_K\le h_0+3b$.

If $u_\tau(x)<1/2$, take all residues, $d=0$, $m=L$ and $P_L=1$. Here $K$ has law $\mathrm{Bin}(N,1/2)$ under the joint law. Retain $|K-N/2|\le b$. On this set $L^{-1}\log_2 W_K$ converges uniformly to $(1/2-a\tau)/(1/2+a)\in(x,1)$. In both cases there are $O(b)$ retained exponents. Their total probability tends to one, and $q\le W_K\le2^m$ for large $L$.

Also require $R_N\le\log L$. With $C_i=\sum_{v<i}e_v$ during preparation, the first $d$ terms of the remainder satisfy
\[
 3^K2^{-N}\sum_{i<d}2^i e_i3^{-C_{i+1}}\le W_K2^{-m}\le1
\]
on the retained exponents, even for highly biased types. Before restricting $K$, the remaining terms have uniformly bounded moment of order $1/2$ by subadditivity and the geometric sum with ratio $(1+\sqrt3)/(2\sqrt2)<1$. Thus $\E_J(1-m_*)=o(1)$, which gives the claimed convergence.

Fix $J,z$ and a candidate $K$. Before adding $R_N$, the grid indexed by all $y$ has step $W_K/2^m$ and width at most $W_K$. Count all points in the intervals $[c+jq-\log L,c+jq]$, $j\in\mathbb Z$, including candidates whose actual exponent differs from $K$. Dividing by $2^m$ and averaging over $z$ gives
\[
 \mu_K(c)\le
 \frac{(1+(W_K+\log L)/q)(1+2^m\log L/W_K)}{2^m}
 \le\frac{3(1+\log L)}q .
\]
The denominator is the full grid size. Indeed, multiplying the middle expression by $q$ and writing $l=\log L$ gives $(q+W_K+l)2^{-m}+(q+W_K+l)l/W_K$. For large $L$ use $l\le q\le W_K\le2^m$ to bound this by $3(1+l)$. Finally $\sum_c\mu_K(c)^2\le w_K\max_c\mu_K(c)$ proves~\eqref{eq:cap}.
\end{proof}

\begin{corollary}[Counting complexity]\label{cor:count}
For $0\le\tau<2\tau_c$ and every $\varepsilon>0$,
\[
 \Prb_J\left\{L^{-1}\log U_t(J)\ge
       \frac{1-a\tau}{1+a}\log 2-\varepsilon\right\}\longrightarrow1 .
\]
This also holds for $\widetilde U_t(J)$ and gives the same lower bound on the liminf of both expected log counts per bit.
\end{corollary}
\begin{proof}
For each fixed admissible $x$ in Lemma~\ref{lem:spread}, at least $m_*q/[3(1+\log L)]$ pairs $(K,c)$ are occupied. Each integer $B$ accounts for at most $N+1$ pairs. Choose $x$ arbitrarily close to $(1-a\tau)/(1+a)$ from below. The log counts are nonnegative, giving the expectation bound as well.
\end{proof}

Thus for $\tau_c\le\tau<2\tau_c$ an exponential number of classes coexists with zero Shannon entropy density. In fact, for any $0<\delta<(1-a\tau)\log 2/(1+a)$, at most $e^{\delta L}$ classes have mass above $e^{-\delta L}$, while the total mass at or below this cutoff is at most $\HH_1/(\delta L)$ and tends to zero in probability by Theorem~\ref{thm:shannon}.

\subsection{Which classes have reached unit width?}\label{sec:geometry}

We now bound the number of classes from above and identify a set that can carry the pressure. The construction uses only the preparation bits. For $0\le s\le t$ write $J_s=J\bmod 2^s$, $K_s^*=K_{L+s}(r,J_s)$ and $B_s^*=T^{L+s}(2^LJ_s+r)$. Subtract the translation common to a fixed count and define a width with a lower barrier at one:
\begin{equation}\label{eq:reflected}
 A_s=B_s^*-3^{K_s^*}2^{-s}J_s,\qquad
 P_0=3^{K_0^*},\qquad P_{s+1}=\max\{1,3^{e_s}P_s/2\}.
\end{equation}
Here $e_s$ is the parity at depth $L+s$. Call a label returned if $P_s=1$ at some date $0\le s\le t$, including the starting date. Put a whole entry class in $\mathcal R$ if \emph{at least one} of its labels has returned. All other classes form $\mathcal N$. Thus a mixed class belongs to $\mathcal R$ even if most of its labels have never returned.

\begin{lemma}[Counting by returns]\label{lem:cone}
There is a constant $C=C(\tau)$ such that $|\mathcal R|\le C(1+L)^3$ for every $J$. Put $N=L+t$. Within $\mathcal N$ let $N_k$ count the classes with final count $k$ and let $M_k$ be their total uniform mass. Then
\begin{equation}\label{eq:count_geometry}
 N_k\le C(1+L)3^k2^{-t},\qquad
 \E_J M_k\le 2^{-N}\binom Nk .
\end{equation}
In particular, we strengthen the in-probability upper bound of~\cite{Lechenault2026I} by controlling the first moment directly.
\[
 \limsup_{L\to\infty}L^{-1}\log\E_J\widetilde U_t
 \le [c-\tau(\log2-c)]_+ .
\]
\end{lemma}
\begin{proof}
For the next bit $j_s$ we have $B_{s+1}^*=T(B_s^*+3^{K_s^*}j_s)$. Since $K_{s+1}^*=K_s^*+e_s$, the term containing $j_s$ cancels in $A_{s+1}$. By~\eqref{eq:TN_expand}, both the initial linear term and the remainder are bounded by $3^{K_0^*}$. Thus $0\le A_0\le2P_0$ and induction gives
\begin{equation}\label{eq:floor_width}
 A_{s+1}=(3^{e_s}A_s+e_s)/2,\qquad 0\le A_s\le (2+s/2)P_s .
\end{equation}
When $P_s=1$, each of at most $L+s+1$ counts allows at most $3+\lfloor s/2\rfloor$ integer intercepts. For a fixed continuation each such pair has one descendant. Summing over dates gives the bound on $|\mathcal R|$.

For every label in $\mathcal N$ the barrier was never reached, so $P_t=3^k2^{-t}>1$. At fixed $k$ the translation in~\eqref{eq:reflected} is common. The length bound~\eqref{eq:floor_width} plus one gives the first inequality in~\eqref{eq:count_geometry}. Dropping the no-return restriction and averaging over $r,J$ gives the second by the parity bijection. Since $N_k\le2^L M_k$, for $q=k/N$ we obtain
\[
 \E_J N_k\le C(1+L)\exp\{N\min(q\log3,h(q))-t\log2\}.
\]
For $q\le p_*$ use $q\log3\le c$ and for $q\ge p_*$ use $h(q)\le c$. Summing gives $\E_J\widetilde U_t\le C(1+L)^3+C(1+L)(N+1)e^{Nc-t\log2}$. The floor changes the exponent by a bounded amount.
\end{proof}

\subsection{A geometric criterion for rare classes}
For a collection $\mathcal A$ of entry classes write $p(\mathcal A)=\sum_{\nu\in\mathcal A}p_\nu$ and $W(\mathcal A)=\sum_{\nu\in\mathcal A}W_\nu$. For $\tau>\tau_c$ define
\begin{equation}\label{eq:rare_rate}
 q_0(\tau)=\frac{\tau\log2}{(1+\tau)\log3},\qquad
 R(\tau)=(1+\tau)I(q_0(\tau))>0 .
\end{equation}

\begin{corollary}[Gibbs mass on classes with no return]\label{cor:geometry}
At fixed $\tau>\tau_c$,
\begin{equation}\label{eq:rare_mass}
 \E_J p(\mathcal N)\le e^{-LR(\tau)+O(1)},\qquad
 \E_J p(A_d)\le C(1+L)^3e^{-dL}+e^{-LR(\tau)+O(1)}
 \quad(d>0).
\end{equation}
If $\Prb(F_L\ge f)\to1$ for some $f>0$, then for each $0<u<f$, with probability tending to one,
\[
 W(\mathcal R)\le e^{-n(f-u)} .
\]
Consequently both conclusions of Corollary~\ref{cor:rare} hold throughout
\begin{equation}\label{eq:rare_extended}
 0<d<\max\{R(\tau),\alpha f^2/(2\beta^2)\}.
\end{equation}
\end{corollary}
\begin{proof}
Membership in $\mathcal N$ implies $K_{L+t}>t\log2/\log3$. Under the joint law of a uniform label and $J$, this count is binomial with parameters $N,1/2$. For large $L$, $q_0(t/L)>1/2$, so Chernoff's inequality bounds the probability by
$\exp\{-N I(q_0(t/L))\}=\exp\{-LR(\tau)+O(1)\}$. The classes in $A_d\cap\mathcal R$ have total mass at most $|\mathcal R|e^{-dL}$.

Conditional on $J$, the returned classes supply only polynomially many scores. Each is a sum of $n$ fair independent signs. Taking a union bound before intersecting with the pressure event gives
\[
 \Prb\{W(\mathcal R)>e^{-n(f-u)}\}
 \le \Prb(F_L<f)+C(1+L)^3 e^{-nu^2/(2\beta^2)} .
\]
Indeed, if every returned class scores at most $nu/\beta$, their combined contribution to the partition function is at most $e^{nu}$. For $d<R(\tau)$, Markov's inequality and~\eqref{eq:rare_mass} give $p(\mathcal N)\le e^{-dL}$ with probability tending to one. On that event $\mathcal N\subset A_d$. Combining this range with Corollary~\ref{cor:rare} proves~\eqref{eq:rare_extended}.
\end{proof}

\subsection{Deleting classes before observing the window}\label{sec:deletion}
For a retained set $B$ chosen from the preparation with $p(B)=\sum_{\nu\in B}p_\nu>0$, write
\[
 F_L^B=\frac1n\log\left(\frac{\sum_{\nu\in B}p_\nu e^{\beta S_\nu}}{p(B)}\right).
\]
We compare this pressure and $F_L$ at the same realization $(J,Z)$. The two experiments below differ only in which labels enter the sum.

\begin{corollary}[Pressure after deletion]\label{cor:deletion}
Fix $\tau>\tau_c$, $\alpha,\beta>0$ and $0<d<R(\tau)$. Retain either $B=A_d^c=\{\nu:p_\nu>e^{-dL}\}$ or $B=\mathcal R$. Then $p(B)\to1$ and $F_L^B\to0$ in probability. For either choice and every fixed $u>0$,
\begin{equation}\label{eq:deletion_tail}
 \Prb\{p(B)>0,\ |F_L^B|>u\}
 \le e^{-(R(\tau)-d)L+O(1)}+2C(1+L)^3 e^{-nu^2/(2\beta^2)}.
\end{equation}
For $B=\mathcal R$ the first term can be omitted. The probability of retaining zero mass is exponentially small. If also $\Prb(F_L\ge f)\to1$ for some $f>0$, the drop $F_L-F_L^B$ is at least $f-u$ with probability tending to one for every $0<u<f$.
\end{corollary}
\begin{proof}
Corollary~\ref{cor:geometry} bounds $\E[1-p(B)]$ exponentially in both cases. In particular it bounds the probability $p(B)=0$. By Markov's inequality, $p(\mathcal N)>e^{-dL}$ has probability at most $e^{-(R(\tau)-d)L+O(1)}$. Otherwise every class of $\mathcal N$ is in $A_d$, so $A_d^c\subset\mathcal R$. This uses the whole mass of each entry class, including every label of a mixed class.

For any nonempty retained subset of $\mathcal R$, the normalized weighted average is between the smallest and largest exponentials on $\mathcal R$. Thus $|F_L^B|\le(\beta/n)\max_{\nu\in\mathcal R}|S_\nu|$. Given $J$, a two-sided union bound over the polynomially many returned classes gives the second term of~\eqref{eq:deletion_tail}. Intersect with $\{F_L\ge f\}$ only for the last assertion. Its failure probability may have no exponential rate.
\end{proof}

\para{The cost of relying on the scores alone}
At $(\tau,\alpha,\beta)=(4.595,0.215,0.8)$ the witness in Table~\ref{tab:transfer} gives a pressure bound strictly above $f=0.00003382$. The score comparison alone allows $d$ below approximately $1.92\times10^{-10}$. Here $R(4.595)\simeq0.00369235$, so one can take $d=0.003$. This is a guaranteed exponent, with no claim of optimality. At $\tau=\tau_c$ the binomial rate vanishes and the Shannon argument of Corollary~\ref{cor:rare} still applies.

\section{Pressure bounds from the preparation masses}\label{sec:window_pressure}
\subsection{The pressure gained from one more bit}
\begin{proposition}[Window Doob--Rao--Blackwell identity and quadratic high-temperature slope]\label{prop:rb_window}
Let $\mathcal G_j$ ($0\le j\le n$) be the $\sigma$-algebra generated by $J$ and $Z_{<j}=\sum_{m=0}^{j-1}z_m 2^m$, and define the predictive partial Gibbs weights $w_{\nu,j}(\beta)\propto p_\nu(J)\exp(\beta\sum_{m=0}^{j-1}\sigma_m^\nu)$ and squared predictive magnetization
\begin{equation}\label{eq:Mj_def}
 M_j(\beta)^2 := \left(\sum_{\nu=1}^{\widetilde U_t(J)} w_{\nu,j}(\beta)\,\sigma_j^\nu(J,Z)\right)^{\!2} \in [0,1],
\end{equation}
which is $\mathcal G_j$-measurable (independent of~$z_j$). Then for every finite $(L,t,n)$ and $\beta\ge 0$:
\begin{equation}\label{eq:rb_phi_q}
 \varphi_{\mathrm{q},n}(\beta) = \log\cosh\beta + \frac{1}{2n}\sum_{j=0}^{n-1}\E\!\Big[\log\!\big(1 - M_j(\beta)^2\tanh^2\beta\big)\Big],
 \qquad
 \left.\frac{\partial^2\varphi_{\mathrm{q},n}(\beta)}{\partial\beta^2}\right|_{\beta=0} = 1 - q_{\mathrm{EA},n}(0).
\end{equation}
\end{proposition}

\begin{proof}
At window step~$j$, $T^{L+t+j}(X_r)=3^{K_\nu^{(j)}}Z_{\ge j}+B_\nu^{(j)}$ with $K_\nu^{(j)},B_\nu^{(j)}\in\mathcal G_j$ and $3^{K_\nu^{(j)}}$ odd. Hence $e_j^\nu\equiv z_j+B_\nu^{(j)}\pmod 2$, so $\sigma_j^\nu=(2z_j-1)\eta_{\nu,j}$ with $\eta_{\nu,j}=1-2(B_\nu^{(j)}\bmod 2)\in\{-1,+1\}$ $\mathcal G_j$-measurable. Since $(2z_j-1)^2=1$, $M_j(\beta)^2=(\sum_\nu w_{\nu,j}\eta_{\nu,j})^2\in\mathcal G_j$. Conditional on~$\mathcal G_j$, $2z_j-1=\pm 1$ with probability $1/2$ each, multiplying the partial partition sum $\ZZ_j$ by $\cosh\beta\,(1\pm |M_j(\beta)|\tanh\beta)$; averaging $\log(\ZZ_{j+1}/\ZZ_j)$ over~$z_j$ and summing over $0\le j<n$ gives the first identity in~\eqref{eq:rb_phi_q}. Expanding in $\beta\to 0$ at fixed $(L,t,n)$ gives $\varphi_{\mathrm{q},n}(\beta)=\frac12\beta^2(1-n^{-1}\sum_{j=0}^{n-1}\E[M_j(0)^2])+O_n(\beta^3)$, where $M_j(0)^2=(\sum_\nu p_\nu\sigma_j^\nu)^2=\E_{r_a,r_b}[\sigma_j^{r_a}\sigma_j^{r_b}\mid J,Z]$ averages to $q_{\mathrm{EA},n}(0)$.
\end{proof}

\subsection{Strict loss relative to the annealed pressure}
The unbiased preparation lets us estimate fractional moments of the input masses independently of the temperature in the window.
\begin{theorem}[R\'enyi moments and the loss of pressure]\label{thm:multifractal}
Fix $\alpha>0$ and set $t=\lfloor\tau L\rfloor$, $n=\lfloor\alpha L\rfloor$.
\begin{enumerate}
\item \emph{(Strict depression for all $\tau>\tau_c$ at all $\beta>0$).} For every $\tau>\tau_c$, the equation $m\log(1+3^{(1-m)/m})=\frac{m+\tau}{1+\tau}\log 2$ admits a unique root $m_c(\tau)\in(0,1)$, with $m_c(\tau)>1/2$. Then $\lim_{L\to\infty}L^{-1}\log\E_J[\sum_{\nu=1}^{\widetilde U_t(J)}p_\nu(J)^m]=0$ for all $m\in[m_c(\tau),1]$, and unconditionally for every $\tau>\tau_c$ and every $\beta>0$:
\begin{equation}\label{eq:phi_q_multifractal}
 \limsup_{L\to\infty}\varphi_{\mathrm{q},n}(\beta)
 \le \inf_{0<m\le 1}\left\{\frac{\log\cosh(m\beta)}{m} + \frac{\psi_{\mathrm{UB}}(m;\tau)}{\alpha m}\right\}
 \le \frac{\log\cosh(m_c(\tau)\beta)}{m_c(\tau)} < \log\cosh\beta,
\end{equation}
where $\psi_{\mathrm{UB}}(m;\tau):=(1-m)[c-\tau(\log 2-c)]_+$ for $0<m<m_c(\tau)$ and $\psi_{\mathrm{UB}}(m;\tau):=0$ for $m_c(\tau)\le m\le 1$.
\item \emph{(Unconditional vanishing and predictive polarization beyond $\tau_{\mathrm{ext}}$).} For every $\tau\ge\tau_{\mathrm{ext}}=c/(\log 2-c)\simeq 27.8887$,
\begin{equation}\label{eq:phi_q_zero}
 \lim_{L\to\infty}\varphi_{\mathrm{q},n}(\beta) = 0 \quad (\forall\beta\ge 0), \qquad\text{and}\qquad
 \lim_{L\to\infty}\frac{1}{n}\sum_{j=0}^{n-1}\E\!\big[M_j(\beta)^2\big] = 1 \quad (\forall\beta>0).
\end{equation}
\end{enumerate}
\end{theorem}

\begin{proof}
(1)~For any $m\in(0,1]$, Jensen's inequality over~$Z$ and $(\sum_\nu x_\nu)^m\le\sum_\nu x_\nu^m$ yield
\[
 \E_Z\big[\log\ZZ_n(\omega;\beta)\,\big|\,J\big]
 \le \frac{1}{m}\log\E_Z\!\big[\ZZ_n(\omega;\beta)^m\,\big|\,J\big]
 \le \frac{n}{m}\log\cosh(m\beta) + \frac{1}{m}\log\sum_{\nu=1}^{\widetilde U_t(J)} p_\nu(J)^m.
\]
Averaging over the preparation, Jensen and H\"older give
\[
 \E_J\log\sum_\nu p_\nu^m
 \le \log\E_J\sum_\nu p_\nu^m
 \le (1-m)\log\E_J\widetilde U_t .
\]
Together with Lemma~\ref{lem:cone} this gives the counting bound for every $m\in(0,1]$. To improve it near one, split the same sum according to returns. For $0<m<1$ the part on $\mathcal R$ is at most $[C(1+L)^3]^{1-m}$ since its total mass is at most one. For $\mathcal N$, use the deterministic width bound and the mean mass bound in~\eqref{eq:count_geometry} separately. With $N=L+t$,
\begin{align*}
 \E_J\sum_{\nu\in\mathcal N}p_\nu^m
 &\le \sum_{k=0}^N \E_J[N_k^{1-m}M_k^m]\\
 &\le [C(1+L)]^{1-m}2^{-(1-m)t-mN}
 \sum_{k=0}^N3^{(1-m)k}\binom Nk^m\\
 &\le [C(1+L)(N+1)]^{1-m}
 \exp\{N\Lambda(m)-(mL+t)\log2\},
\end{align*}
where $\Lambda(m)=m\log(1+3^{(1-m)/m})$. In the second line replace $N_k$ by its deterministic bound before applying Jensen to $M_k^m$. No independence between the two quantities is needed. The last applies $\sum a_k^m\le(N+1)^{1-m}(\sum a_k)^m$ to $a_k=3^{(1-m)k/m}\binom Nk$.

The limiting exponent per preparation step is
$F(m;\tau)=\Lambda(m)-(m+\tau)\log2/(1+\tau)$. It is strictly convex since
$\Lambda''(m)=(\log3)^2 q_m(1-q_m)/m^3$ with $q_m=(1+3^{-(1-m)/m})^{-1}$. Moreover
\[
 F(1/2;\tau)=\frac{\log2}{2(1+\tau)}>0,\qquad
 F(1;\tau)=0,\qquad
 F'(1;\tau)=\frac{\tau}{1+\tau}\log2-\tfrac12\log3>0 .
\]
Thus the unique interior root $m_c$ lies above $1/2$ and $F\le0$ on $[m_c,1]$. In this interval $\E_J\sum_\nu p_\nu^m$ is bounded below by one and above by a polynomial, including the root since $t-\tau L=O(1)$. At $m=1$ the sum is exactly one. Substituting these estimates into the pressure bound proves~\eqref{eq:phi_q_multifractal}, since $\log\cosh z/z$ is strictly increasing for $z>0$.

(2)~By $\ZZ_n(J,Z;\beta)\le\max_{1\le\nu\le\widetilde U_t(J)}e^{\beta S_\nu(Z)}$ and the exponential maximum estimate $\E_Z[\max_\nu S_\nu\mid J]\le\inf_{z>0}\{z^{-1}\log\widetilde U_t(J)+nz/2\}$ (also zero for a single class), $0\le n^{-1}\E_Z[\log\ZZ_n\mid J]\le\min\{\beta,\beta\sqrt{2\log\widetilde U_t(J)/n}\}$. For $\tau\ge\tau_{\mathrm{ext}}$, $n^{-1}\log\widetilde U_t(J)\to 0$ in probability by Lemma~\ref{lem:cone}, so dominated convergence yields $\varphi_{\mathrm{q},n}(\beta)\to 0$. For $\beta>0$, rewriting~\eqref{eq:rb_phi_q} as $\varphi_{\mathrm{q},n}(\beta)=\frac{1}{2n}\sum_{j=0}^{n-1}\E\log[1+(1-M_j(\beta)^2)\sinh^2\beta]$ and using concavity $(1-x)\log\cosh\beta\le\frac12\log[1+(1-x)\sinh^2\beta]$ on $x\in[0,1]$ yields $0\le n^{-1}\sum_{j=0}^{n-1}\E[1-M_j(\beta)^2]\le\varphi_{\mathrm{q},n}(\beta)/\log\cosh\beta\to 0$.
\end{proof}

\begin{remark}[Non-commutation of $\beta\to 0$ and $L\to\infty$ beyond $\tau_{\mathrm{ext}}$]
The finite-size curvature at $\beta=0$ remains bounded below by the overlap estimate of Lemma~\ref{lem:sub_unity}, whereas the pressure converges pointwise to zero at each fixed $\beta>0$ for $\tau\ge\tau_{\mathrm{ext}}$. Thus differentiation at zero and the thermodynamic limit need not commute. Theorem~\ref{thm:multifractal} proves average predictive polarization; it does not prove a $\sqrt L$ class-count law, a universal $O(\beta^{-2})$ selection time, or posterior concentration on a single surviving class.
\end{remark}

\section{A zero-pressure region before counting extinction}\label{sec:zero_region}

Write $g(x)=\log\cosh x$, $\ell(x)=\log((1+e^x)/2)$ and $c_3=\log_2 3$. For $0<m\le1,\ 0\le\delta\le1-m$ define
\begin{equation}\label{eq:zero_test}
 \begin{aligned}
 D_{m,\delta}&=\alpha g(m\beta)+(1-m)\log2\\
 &\quad +(1+\tau)\left[(1-\delta)\ell\left(\frac{\delta\log3}{1-\delta}\right)-\delta\log2\right],\\
 \mathcal E&=\{(\tau,\alpha,\beta):\tau>\tau_c,\ \alpha,\beta>0,\ 
                       D_{m,\delta}<0\ \text{for some admissible }m,\delta\}.
 \end{aligned}
\end{equation}

\begin{theorem}[Pointwise vanishing of the pressure]\label{thm:zero_region}
On $\mathcal E$ one has $\E\log\ZZ_n=O(\sqrt{L\log L})$. On its closure relative to $\tau>\tau_c,\ \alpha,\beta>0$, both $\varphi_{\rm q,n}$ and $n^{-1}\log\ZZ_n$ tend to zero, the latter in probability. The open set contains every $\tau\ge\tau_{\rm ext}$, and for each $\tau>\tau_c$ contains
\begin{equation}\label{eq:easy_zero}
 \alpha g(\beta)<(1+\tau)I(q_0(\tau))=R(\tau).
\end{equation}
\end{theorem}

\subsection{Separating labels at a preparation prefix}
Use $A_s,P_s$ from~\eqref{eq:reflected} and abbreviate $K_s^*,B_s^*$ by $K_s,B_s$ in this section. The letter $r$ in a return time indexes a date. In contrast with Corollary~\ref{cor:geometry}, we split the labels at an earlier date and track their original masses even if they later merge.
Choose $\tau_c<u<\tau$, put $s_x=\lfloor xL\rfloor$, and retain labels with $P_r=1$ at least once by $s_u$, including $r=0$. Count each part of a mixed class with its own multiplicity. Fix a horizon $CL$ containing all dates under consideration.

\begin{lemma}[Classes after a return]\label{lem:floor}
At every date from $s_u$ onward up to $CL$ the retained population has at most $O(L^3)$ distinct classes deterministically. For each $M>0$ there is $A<\infty$ such that, except with probability $O(L^{-M})$, all their adjusted intercepts are at most $L^A$ throughout this interval. The following assertion also allows $u=\tau$. At $u=\tau_{\rm ext}$ the polynomial bounds hold for the entire population with the same probability, allowing a larger exponent for the count.
\end{lemma}
\begin{proof}
At a deterministic date $r$ the labels at the floor have $O(L)$ possible counts and, per count, $O(L)$ possible integer intercepts by~\eqref{eq:floor_width}. Sum over $r\le s_u$ and use the fact that classes can only merge. For each such class the future unreflected product of multipliers $3^{e_j}/2$ is a positive mean-one martingale, conditional on the prefix. The next parity is fair since the common slope is odd. The maximal inequality at $L^B$ followed by a union over all return dates up to $CL$ costs $O(L^{3-B})$. From the last return to any later date this product equals $P_s$. We never condition on a return being the last one.

For labels without a return by $s\ge s_{\tau_{\rm ext}}$, $P_s=3^{K_s}2^{-s}$. With $y=\log(p_* /(1-p_*))$, the expected number for which this exceeds $L^B$ is at most
\[
 \exp\{L\log2+(L+s)\ell(y)-ys/c_3-y B\log L/\log3\}.
\]
This follows from the binomial count of a uniform label. The first three terms cancel at $s=\tau_{\rm ext} L$ since $q_0(\tau_{\rm ext})=p_*$ and $(1+\tau_{\rm ext})I(p_*)=\log2$. Their slope is negative. Sum over dates, choose $B$ large and count integers at fixed slope using~\eqref{eq:floor_width}.
\end{proof}

\begin{proof}[Proof of Theorem~\ref{thm:zero_region}]
For labels without a return by $s_u$, put $N'=L+s_u$ and let $p_{ki}$ denote the uniform submass of their $i$th class of count $k$. Write $M_k=\sum_i p_{ki}$. Then
\[
 \E M_k\le 2^{-N'}\binom{N'}k,\qquad
 \#\{i:p_{ki}>0\}\le\min(CL\,3^k2^{-s_u},2^LM_k).
\]
The first bound drops the restriction and uses the parity bijection. The second uses $P_{s_u}=3^k2^{-s_u}>1$ and~\eqref{eq:floor_width}. Interpolating the two counts in the concavity bound for the $m$th powers gives
\[
 \sum_i p_{ki}^m\le (CL)^\delta 3^{\delta k}2^{-\delta s_u}
       2^{L(1-m-\delta)} M_k^{1-\delta}.
\]
Let $\ZZ^-$ be the contribution of the excluded labels in the original normalization. Conditional on the prefix, each class has a fair window score even after a delay. Use subadditivity of the $m$th power, then Jensen on $M_k^{1-\delta}$. For $K\sim{\rm Bin}(N',1/2)$, H\"older gives
\[
 \sum_k3^{\delta k}\Prb(K=k)^{1-\delta}
 \le (N'+1)^\delta\big(\E e^{K\delta\log3/(1-\delta)}\big)^{1-\delta}.
\]
Consequently
\begin{equation}\label{eq:exclude}
 \E(\ZZ^-)^m\le (CL(N'+1))^\delta
       \exp\{L D_{m,\delta}(s_u/L,n/L,\beta)\}.
\end{equation}
By strictness choose a rectangular neighborhood of the durations with lower preparation endpoint $\tau_-$, upper window endpoint $\alpha_+$ and $\tau_c<u<\tau_-$ and negative exponent bounded away from zero at $(u,\alpha_+,\beta)$. This also works for all smaller positive inverse temperatures, with the same constants. Markov and a union over $O(L^2)$ windows give $\ZZ^-\le e^{-cL}$ throughout, up to exponentially small probability. Jensen gives $\log\ZZ_n\ge\beta 2^{-L}\sum_i S_i$. The average score is a martingale with increments bounded by one. Azuma gives $\log\ZZ_n\ge-cL/2$ simultaneously except with exponentially small probability. Thus the removed Gibbs mass is exponentially small. Its uniform mass has exponentially small expectation since $q_0(u)>1/2$.
For a simultaneous assertion over $[0,\beta]$, apply the same bound on the excluded sum at both endpoints. Convexity of that sum in inverse temperature bounds it throughout the interval. The Jensen lower bound for the complete partition sum holds throughout on the same score event. The strict margin is needed for this exclusion estimate.

Conditionally on the preparation prefix, before testing success of the global estimates, the positive part of the maximum score among retained classes has expectation $O(\sqrt{L\log L})$ by Lemma~\ref{lem:floor} and a sub-Gaussian union bound. On the exceptional event use $\log\ZZ_n\le\beta n$. The lower bound follows from Jensen in expectation and Azuma in probability. For the closure, couple the windows on the common bit stream. The score of any label changes by at most $2|t-t'|+|n-n'|$. Together with $|S_i|\le n$ this gives a uniform local continuity bound for $L^{-1}\log\ZZ_n$ up to rounding by $O(1/L)$. Approximate by interior points and divide by $n/L$.

\para{An equivalent description}
Write $q_0=q_0(\tau)$ from~\eqref{eq:rare_rate}. For $q\ge q_0$ put $w=(1+\tau)q\log3-\tau\log2$, $r=(1+\tau)I(q)$ and
\[
 H_m=\max_{q_0\le q\le1}\min\big\{(1-m)w-mr,(1-m)\log2-r\big\}.
\]
This alternative exponent follows by using the two count bounds separately at each $k$ and summing over $k$, since absence of a return forces $k/N'>\frac{s_u}{c_3N'}$. The test $\alpha g(m\beta)+H_m<0$ for some $m$ describes exactly $\mathcal E$. Indeed, a convex combination of the two branches with first weight $\delta/(1-m)$, maximized over all $q$, gives $D_{m,\delta}-\alpha g(m\beta)$ by binomial conjugacy. At $m=1$ the same upper bound follows directly. Conversely, for $q_0\le p_*$, the first branch is active to the left of $p_*$ and the second decreases to its right. The maximizer is
\[
 \widehat q=\max(q_0,\min(p_*,q_m)),\qquad q_m=(1+3^{-(1-m)/m})^{-1}.
\]
When $q_0\le q_m\le p_*$ take $\delta=1-m$. When $q_m>p_*$ take $\delta_*=\log(p_* /(1-p_*))/(\log3+\log(p_* /(1-p_*)))$ so the free maximizer equals $p_*$. Both choices give equality. If $q_m<q_0$, $H_m=-m(1+\tau)I(q_0)$. Decrease $m$ to the value giving $q_m=q_0$. Strict negativity persists since $g(m\beta)/m$ increases. Finally for $q_0\ge p_*$ take $m$ small and $\delta=\delta_*$. Then $D_{m,\delta}=\alpha g(m\beta)+(1-m)\log2-(1+\tau)I(p_*)<0$. This includes $\tau_{\rm ext}$ and a neighborhood at fixed $\alpha,\beta$. Taking $m=1$ in the count test proves~\eqref{eq:easy_zero}.
\end{proof}

\section{Positive window pressure from an active prefix}\label{sec:positive}

A preparation can have vanishing Shannon entropy density and still contain exponentially many small classes. We select a family of residues by prescribing the number of odd steps in an initial block. We first leave the high bits of the residue free to spread the entry states over a dyadic window. We then allow dependence between the low and high bits. A Fourier estimate recovers the annealed gain on a prefix. A further control uses the remaining uncertainty in the trajectory to obtain a second contribution. The remaining steps contribute a nonnegative conditional drift to the log partition function.

\subsection{The lower bound and its range}

Recall the cost and gain in~\eqref{eq:duration}. The admissible length $xL$ must now fit inside the window.
\begin{theorem}[Positive quenched pressure and a uniform-reference bound]\label{thm:positive}
Fix $\tau\ge0$, $\alpha>0$ and $\beta>0$. For every $\varepsilon>0$,
\begin{equation}\label{eq:positive}
 \liminf_{L\to\infty}\varphi_{\mathrm q,n}(\beta)\ge\mathcal B,\qquad
 \Prb_{J,Z}\!\left\{n^{-1}\log\ZZ_n\ge\mathcal B-\varepsilon\right\}\longrightarrow1 .
\end{equation}
For each $x\in\mathcal X_{\tau,\alpha}$ and each fixed $\lambda\in\mathbb R$,
\begin{equation}\label{eq:fp_prefix}
 \liminf_{L\to\infty}\Phi_n^{\mathrm{FP},0}(\beta,\lambda)
 \ge \frac{B_\tau(x)-|\lambda|(\alpha-x)}{\alpha}.
\end{equation}
To describe the strict positivity set of $\mathcal B$, put $\ell(y)=\log((1+e^y)/2)$ and define
\[
 ay_\beta+\ell(y_\beta)=g,\quad y_\beta>0,\quad
 v_\beta=\ell'(y_\beta),\quad
 x_s=\frac{I(v_\beta)}{g+I(v_\beta)},\quad
 T_\infty=\frac{\ell(y_\beta)}{ay_\beta}.
\]
Then $\mathcal B>0$ if and only if $0\le\tau<T_+(\alpha,\beta)$, where
\begin{equation}\label{eq:Tpositive}
 T_+(\alpha,\beta)=
 \begin{cases}
 T_\infty,&\alpha\ge x_s,\\[2pt]
 (1-\alpha)v_\alpha/a-\alpha,&0<\alpha<x_s .
 \end{cases}
\end{equation}
In the second line $v_\alpha\in(1/2,v_\beta)$ solves $I(v_\alpha)=\alpha g/(1-\alpha)$.
\end{theorem}

In particular the pressure has positive lower limit for every $\beta>0$ at $\tau=\tau_c$ and below. If $0<\alpha\le(1/2-a\tau)/(1/2+a)$, taking $x=\alpha$ gives zero cost, hence $\varphi_{\mathrm q,n}\to g$ by~\eqref{eq:phi_q_def}. For $\tau_c<\tau<2\tau_c$, every fixed $\alpha>0$ admits a positive bound at sufficiently large $\beta$. For $\tau\ge2\tau_c$ the set of admissible durations is empty. The boundary in~\eqref{eq:Tpositive} describes this first construction. The adaptive law in Section~\ref{sec:adaptive} gives a strictly positive bound even at that boundary.

\subsection{From the filtered prefix to the full window}\label{sec:prefix_extension}

Restrict now to $x\in\mathcal X_{\tau,\alpha}$. For a starting state $z$, let $S_h(z)$ denote the sum of its first $h$ spins. Put $M=\lceil L^{9/10}\rceil<h_0$ for large $L$. On the group of order $q$ consider
\begin{equation}\label{eq:delayed}
 f_{h_0,d}(z)=\exp\{\beta(S_{h_0}(z)-S_d(z))-(h_0-d)g\},\qquad
 \bar f(z)=M^{-1}\sum_{d=0}^{M-1}f_{h_0,d}(z).
\end{equation}
Each density has uniform mean one. We use the normalized Fourier transform $\widehat f(k)=q^{-1}\sum_z f(z)e^{-2\pi ikz/q}$. The following estimate is proved in Appendix~\ref{app:filter}.

\begin{lemma}[Delayed dyadic filter]\label{lem:delayed}
For fixed $x,\beta>0$,
\[
 \Delta_L^2:=\max_{0<k<q}|\widehat{\bar f}(k)|^2
       =o(L^{-3/5}/\log L).
\]
For fixed $x$ the estimate is uniform over $0\le\tanh\beta\le2a$.
\end{lemma}

\begin{proof}[Proof of the bounds in Theorem~\ref{thm:positive}]
At fixed $J$ put $Y_K=\sum_c\mu_K(c)\bar f(3^K Z+c)$ and $Y=\sum_KY_K$. Since $h_0\le n$, $3^K Z\bmod q$ is uniform and $\E_Z Y=m_*$. Parseval gives
\[
 \operatorname{Var}_Z Y_K
 \le\Delta_L^2\left(q\sum_c\mu_K(c)^2-w_K^2\right).
\]
Cauchy--Schwarz with weights $w_K$ gives
$\operatorname{Var}_Z Y\le m_*\Delta_L^2(\mathcal D-m_*)=o(1)$ by Lemmas~\ref{lem:spread} and~\ref{lem:delayed}. This allows arbitrary correlations across sectors. Hence $Y\to1$ in joint probability. For each delay in~\eqref{eq:delayed},
$e^{\beta S_{h_0}}\ge e^{h_0g-M(\beta+g)}f_{h_0,d}$. Denote by $\ZZ_j$ the physical partition using the first $j$ window spins. Restoring the mass of the selected type yields
\begin{equation}\label{eq:prefix_gain}
 \ZZ_{h_0}\ge P_L e^{h_0g-M(\beta+g)}Y,
 \qquad
 \log\ZZ_{h_0}\ge LB_\tau(x)-o(L)\quad\text{on }\{Y\ge1/2\}.
\end{equation}

\para{Extension to later steps}
Allow a nonempty restriction $A$ of the residues decided from $J$ and the first $h_0$ bits of $Z$, possibly using an independent uniform reference $r_a$. Include $r_a$ in $\mathcal G_0$ and all subsequent $\mathcal G_j$ of Proposition~\ref{prop:rb_window}. Write $\ZZ_j^A$ for the restricted sum with the original factor $2^{-L}$. At $j\ge h_0$ each spin is $(2z_j-1)\eta_{r,j}$ with $\eta_{r,j}\in\{-1,1\}$ known at $\mathcal G_j$, by oddness of the affine coefficient. With the current normalized Gibbs weights on $A$, let $m_j$ be the weighted mean of $\eta_{r,j}$. The two equally likely ratios $\ZZ_{j+1}^A/\ZZ_j^A$ are $\cosh\beta\pm m_j\sinh\beta$. Hence
\[
 \E\left[\log(\ZZ_{j+1}^A/\ZZ_j^A)\mid\mathcal G_j\right]
 =\tfrac12\log(1+(1-m_j^2)\sinh^2\beta)\ge0 .
\]
Each log ratio has absolute value at most $\beta$. After subtracting the drifts the increments are orthogonal with total variance at most $\beta^2(n-h_0)$. Thus the probability of losing more than $\varepsilon L$ is at most $\beta^2(n-h_0)/(\varepsilon L)^2$. Individual realizations can lose weight. For $A$ equal to all residues this extends~\eqref{eq:prefix_gain} to $n$ and, starting at time zero, gives the zero option. Choose a fixed $x$ approaching the supremum to any prescribed accuracy when $\mathcal B>0$. The deterministic lower bound $n^{-1}\log\ZZ_n\ge-\beta$ yields the expectation claim.

\para{Uniform reference}
At fixed $J,Z$ push the retained auxiliary mass onto spin words of length $h_0$, obtaining $\nu$. For each $K$ a word prescribes a unique $c$ by the parity bijection. Thus $\nu(\sigma)\le C_L2^{-h_0}$ with $C_L=O(b\log L)$ by~\eqref{eq:cap}. For any word event $E$,
\[
 \sum_{\sigma\in E}\nu(\sigma)\bar f(\sigma)
 \le \frac{C_L}{M}\sum_{d<M}\pi_d(E),\qquad
 \pi_d(\sigma)=2^{-h_0} f_{h_0,d}(\sigma).
\]
Under $\pi_d$ the spins are independent with means zero for $d$ steps and $\tanh\beta$ thereafter. The reference prefix $A_j=\sigma_j^{r_a}$ satisfies $|\sum_{j<h_0} A_j|\le\varepsilon h_0/4$ with probability tending to one, by uniformity of $Z$. For every such fixed word, $Q_0=h_0^{-1}\sum_{j<h_0} A_j\sigma_j$ satisfies
\[
 |\E_{\pi_d} Q_0|\le\varepsilon/4+M/h_0\le\varepsilon/2,\qquad
 \pi_d(|Q_0|>\varepsilon)\le2e^{-h_0\varepsilon^2/8}
\]
by Hoeffding's inequality for large $L$. This deterministic comparison allows the reference and the bundle to share the same disorder. On $\{Y\ge1/2\}$ with such a reference, the filtered mass of words with $|Q_0|\le\varepsilon$ is at least $1/4$ for large $L$.

Use these selected residues as $A$ in~\eqref{eq:prefix_gain}, replacing $Y$ by the restricted mass. This choice is measurable at time $h_0$. On an empty selection one may use all residues to define the extension process. The coupling costs at most $|\lambda|\varepsilon h_0$ on the retained prefix and $|\lambda|(n-h_0)$ thereafter. Applying the drift estimate to the scores alone and using the lower bound $-\beta-|\lambda|$ per step for the full coupled sum on exceptional events proves~\eqref{eq:fp_prefix} after $\varepsilon\downarrow0$.
\end{proof}

\subsection{Optimizing the active duration}\label{sec:optimize}

\begin{proof}[Proof of the positivity criterion in Theorem~\ref{thm:positive}]
For $u\in[0,1)$ and $y\ge0$, convex duality gives $I(\max\{1/2,u\})\ge uy-\ell(y)$. Equality holds at $y=0$ for $u\le1/2$ and at $y=I'(u)$ otherwise. Consequently every admissible duration satisfies
\begin{equation}\label{eq:affine_dual}
 B_\tau(x)\le \ell(y)-a\tau y+x[g-ay-\ell(y)] .
\end{equation}
The unique $y_\beta>0$ in the theorem makes this upper bound constant. It touches at
\[
 x_f=\frac{v_\beta-a\tau}{v_\beta+a}
\]
whenever $0<x_f\le\alpha$. If $x_f\le0$, the constant is at most $-I(v_\beta)<0$. If $0<\alpha<x_f$, take $y=\max\{0,I'(u_\tau(\alpha))\}<y_\beta$. The affine bound increases and touches at $\alpha$. Thus for $x_f>0$,
\begin{equation}\label{eq:optx}
 x_*=\min\{\alpha,x_f\},\qquad
 \mathcal B=\frac{[B_\tau(x_*)]_+}{\alpha}.
\end{equation}
In particular the argument controls the open ends of the interval without a uniform limit over $x$.

At $\tau=T_\infty$ the constant in~\eqref{eq:affine_dual} vanishes and $x_f=x_s$, since $I(v_\beta)=v_\beta y_\beta-\ell(y_\beta)$. For $\alpha\ge x_s$ the same $x_s$ gives a strict gain at every smaller $\tau$ by decreasing the cost. For $\alpha<x_s$ and $\tau\le T_\infty$ the optimum is at $\alpha$. The cost there crosses $\alpha g$ exactly once, since $0<\alpha g/(1-\alpha)<I(v_\beta)$. This gives~\eqref{eq:Tpositive}. For $\tau>T_\infty$ the constant upper bound is negative.
\end{proof}

\para{Inverse threshold}
The ratio $\ell(y)/y$ increases strictly from $1/2$ to $1$, with derivative $I(\ell'(y))/y^2$. For $\tau_c<\tau<2\tau_c$, let $y_\tau>0$ solve $\ell(y_\tau)/y_\tau=a\tau$. The least cost per active step occurs at
\[
 x_b=\min\left\{\alpha,\frac{\ell'(y_\tau)-a\tau}{\ell'(y_\tau)+a}\right\},
 \qquad
 \beta_{\rm suff}=\operatorname{arcosh}\!\left(\exp(C_\tau(x_b)/x_b)\right).
\]
Indeed $(C_\tau(x)/x)'=(\ell(y)-a\tau y)/x^2$ for $y=I'(u_\tau(x))>0$. Thus $\mathcal B>0$ precisely for $\beta>\beta_{\rm suff}$ in this range. At $\tau=\tau_c$, $C_\tau(x)=2(a+1/2)^2x^2+O(x^3)$ as $x\downarrow0$, so any $g>0$ suffices. For smaller $\tau$ a short prefix has zero cost.

\para{Dependence on the window length}
As $\beta\downarrow0$, expanding $\ell(y)=y/2+y^2/8+O(y^4)$ gives
\[
 T_\infty=\tau_c+\frac{\beta^2}{16a(a+1/2)}+O(\beta^4),\qquad
 x_s=\frac{\beta^2}{16(a+1/2)^2}+O(\beta^4).
\]
As $\beta\to\infty$, $T_\infty=2\tau_c-(1+a)\log 2/(a\beta)+o(1/\beta)$. These statements concern the bound after the large-$L$ limit at fixed parameters. In particular $M<h_0$ need not hold for a shrinking $x$.

For all $\beta>0$, $x_s<0.163$. To see this, write $v=v_\beta$, $y=I'(v)$, $H=(v+a)y$ and $E=v(1-v)y$. Then $x_s=I/H$ and $I'/H'=E/(E+v+a)$. The sign of the derivative of this last ratio is that of $(v+a)E'-E$, decreasing from positive to negative since $E''=-2y+(1-2v)/(v(1-v))<0$. Hence $H(I'/H')-I$ first increases from zero and then decreases to $-\log 2$. Its unique interior zero maximizes $I/H$. This proves uniqueness without any numerical search.

\para{Numerical location}
Substitution brackets the zero between $y=2.17044999$ and $2.17045000$, giving $\max x_s\simeq0.162499$. Saturation of the horizon does not imply saturation of the pressure bound.

At $(\tau,\alpha)=(4,0.1)$ one obtains $x_b\simeq0.034864$ and $\beta_{\rm suff}\simeq0.50921826$. At $\beta=0.52$ the full window gives $B_\tau(\alpha)/\alpha\simeq-0.039015$, whereas $x_*\simeq0.037505$ gives $\mathcal B\simeq0.001847$. At $\beta=0.8$ the optimum uses the entire window and $\mathcal B\simeq0.122225$.

\para{Scope of the cost minimization}
For a free high-bit fraction $\rho$ and a fixed odd-step density $u$ on the rest, the typical width exponent is $w=[(1-\rho)u+\rho/2-a\tau]/(a+1/2)$. The proof of Lemma~\ref{lem:spread} uses $x\le w\le\rho$. If $z=(a+1/2)x+a\tau-1/2>0$, these inequalities imply $(1-\rho)(u-1/2)\ge z$ and $\rho\ge x$. By convexity of $I$, $l I(1/2+z/l)$ decreases in $l$ on its domain. The minimum type cost therefore occurs at $\rho=x$ and $u=u_\tau(x)$ up to sublinear margins. For $z\le0$ zero cost suffices. This argument concerns grids with these width constraints. It gives no converse for other preparations.

\section{Adaptive preparation with uniform disorder}\label{sec:adaptive}

The upper width constraint in Section~\ref{sec:optimize} came from counting high bits at a fixed low residue. We now count them after averaging over that residue. This allows correlations between the low and high bits while preserving the joint uniform law of the high bits and the preparation disorder. The resulting reduction in type cost is first order in a small bias. The additional likelihood cost is second order.

Write $c_3=\log_2 3$ and $F(u)=I(u)+(c_3u-1)_+\log2$. For $\tau\ge\tau_c$, $0<x\le\alpha$, $x<1$, $\delta>0$ and $0<\rho,\theta<1/2$, set
\begin{equation}\label{eq:adaptive_params}
 \begin{aligned}
 u&=\frac{a(\tau+x)-\delta\rho\theta}{1-x},\\
 \gamma&=\delta\big[\log2-h(\rho)-\rho I(1/2+\theta)\big]-(1-x)F(u),\\
 G&=xg-(1-x)I(u)-\delta\rho I(1/2+\theta).
 \end{aligned}
\end{equation}
Call the choice feasible if
\begin{equation}\label{eq:adaptive_feasible}
 1/2<u<1,\qquad \delta<\min\{c_3u(1-x),x+\tau\},\qquad \gamma>0 .
\end{equation}

\begin{theorem}[Adaptive pressure bound]\label{thm:adaptive}
For every fixed feasible choice and $\beta>0$,
\begin{equation}\label{eq:adaptive_bound}
 \liminf_L\varphi_{\mathrm q,n}(\beta)\ge\frac{[G]_+}{\alpha},\qquad
 \liminf_L\Phi_n^{\mathrm{FP},0}(\beta,\lambda)
 \ge\frac{G-|\lambda|(\alpha-x)}{\alpha}
 \quad(\lambda\in\mathbb R).
\end{equation}
The first bound holds for $n^{-1}\log\ZZ_n$ with probability tending to one up to any fixed positive error. For fixed $\alpha,\beta>0$ define
\[
 T_{\rm ad}(\alpha,\beta)
 =\sup\{\tau\ge\tau_c:\text{some feasible choice gives }G>0\}.
\]
The set in this supremum is $[\tau_c,T_{\rm ad})$, and
\begin{equation}\label{eq:adaptive_improvement}
 \tau_c<T_+(\alpha,\beta)<T_{\rm ad}(\alpha,\beta)<2\tau_c .
\end{equation}
\end{theorem}

\subsection{A hidden residue and a sequence of fair bits}\label{sec:adaptive_law}

Use $b=\lceil L^{3/5}\rceil$, $h_0=\lfloor xL\rfloor$, $m=h_0+4b$, $d=L-m$ and write $r=z+2^dy$. The $m+t$ bits of $Y=y+2^mJ$ are read from low to high. In this proof $D=\lfloor\delta L\rfloor$ counts controlled preparation steps, and $A=\rho D$. The independent window disorder $Z$ is only used after preparation.

\para{The initial type}
Choose $k$ nearest to
\begin{equation}\label{eq:adaptive_k}
 (t+h_0+2b)/c_3-(m+t)/2-\theta A.
\end{equation}
Then $k/d\to u$, $D\le m+t$ and $2^D\le3^k$ for large $L$. Select the low residues $z$ with $k$ odd steps in their first $d$ steps, requiring also that every suffix of length $j$ of this parity word have its count within $b$ of $jk/d$. Under independent Bernoulli$(k/d)$ trials the probability of violating the suffix condition is at most $2d\exp(-2b^2/d)$. Conditioning on the type costs a factor $O(\sqrt d)$. By the parity bijection and Stirling's formula the uniform mass of this set is
\[
 P_L=2^{-d}\binom dk(1-o(1))=\exp\{-L(1-x)I(u)+o(L)\}.
\]
Write $\nu$ for the uniform law on this set and $\Prb_0$ for its product with the uniform law of $Y$.

\para{Counting residues for a prescribed word}
For fixed $Y$, the next $D$ parities are read from $3^kY+T^d(z)$. Each word specifies one residue of $T^d(z)$ modulo $2^D$. With $V=3^k$ the suffix condition and~\eqref{eq:TN_expand} give
\[
 T^d(z)=2^{-d}Vz+R_d,\qquad 0\le R_d\le R_*=d\,3^b\max(1,V2^{-d}).
\]
There are at most $1+(V+R_*)/2^D$ integers in the prescribed class and at most $1+2^dR_*/V$ possible $z$ per integer. Since $2^D\le V$ and $R_*/V=o(1)$, the product is at most $e^{o(L)}2^{-D}\max(V,2^d)$. Dividing by $2^dP_L$ gives, uniformly in $Y$ and the word $w$,
\begin{equation}\label{eq:adaptive_fiber}
 \Prb_0\{\text{next }D\text{ parities}=w\mid Y\}
 \le \exp\{-D\log2+(1-x)F(u)L+o(L)\}.
\end{equation}
This count uses the entire low block. At a fixed shorter prefix with $k_0$ odd steps the next block would enter with multiplier $3^{k_0}$, changing its grid width.

\para{A change of law with two filtrations}
Let $\mathcal F_j=\sigma(Y_{<j})$ and $\mathcal H_j=\sigma(z,Y_{<j})$. The spin at preparation step $d+j$ can be written
\[
 s_j=(2Y_j-1)\eta_j(z,Y_{<j}),\qquad \eta_j\in\{-1,1\},
\]
because the coefficient of the unused bits is odd. Start with $z\sim\nu$. At each observable prefix keep the posterior $p_j(z)$ and a counter $S_j(z)$ for every possible $z$, with $p_0=\nu$ and $S_0=0$. These counters are local to the construction. For $0\le j<D$, put
\begin{equation}\label{eq:adaptive_center}
 \begin{aligned}
 E_j&=\{z:S_j(z)<A\},\qquad
 M_j=\frac{\sum_{z\in E_j}p_j(z)\eta_j(z,Y_{<j})}{\sum_{z\in E_j}p_j(z)},\\
 v_j(z)&=\mathbf1_{E_j}(z)\frac{1-\eta_j(z,Y_{<j})M_j}{2},
 \qquad S_{j+1}(z)=S_j(z)+v_j(z).
 \end{aligned}
\end{equation}
Set $M_j=0$ if $E_j$ is empty. The arrays at this stage depend only on the observable prefix. All possible $z$ use the same center. Under the new law $\Prb_*$ draw
\begin{equation}\label{eq:adaptive_step}
 \Prb_*(Y_j=e\mid\mathcal H_j)
   =\tfrac12+(2e-1)\theta v_j(z)\eta_j(z,Y_{<j}),\qquad e=0,1 .
\end{equation}
The two probabilities are positive. For each active state $v_j$ is the fraction of active posterior mass of the opposite sign. Thus the two active sign groups contribute equal and opposite amounts, giving
\[
 \sum_z p_j(z)v_j(z)\eta_j(z,Y_{<j})
   =\tfrac12\sum_{z\in E_j}p_j(z)(\eta_j(z,Y_{<j})-M_j)=0 .
\]
Consequently $Y_j$ is fair given $\mathcal F_j$. Bayes' formula updates the array by $p_{j+1}(z)=p_j(z)(1+2\theta v_j(z)s_j(z,Y))$. This induction defines the law at every node, including nodes with only one active sign. For $j\ge D$, use independent fresh fair bits and put $v_j=0$.

In particular, writing $\mathcal L=d\Prb_*/d\Prb_0$, the full joint mass is
\begin{equation}\label{eq:adaptive_law}
 \Prb_*(z,Y)=2^{-m-t}p_D(z\mid Y_{<D}),\qquad
 p_D(z\mid Y_{<D})=\nu(z)\mathcal L(z,Y),\qquad
 \mathcal L=\prod_{j<D}(1+2\theta v_j s_j).
\end{equation}
The marginal of $(y,J)$ is exactly uniform even when $D>m$. Conditioning on the hidden residue or on successful stopping can change the law of $J$. We use~\eqref{eq:adaptive_law} before the final selection and keep unnormalized masses thereafter.

\subsection{Reaching the target and returning to the physical law}\label{sec:adaptive_stop}

\begin{proof}[Proof of~\eqref{eq:adaptive_bound}]
Given $\mathcal H_j$, the probability of an odd step is $1/2+\theta v_j$. The conditional expected log likelihood increment is $I(1/2+\theta v_j)\le v_j I(1/2+\theta)$ by convexity. Both centered sums are martingales in $\mathcal H_j$ with total variance $O_\theta(L)$ since $\theta<1/2$ is fixed. As $S_D\le A+1$, with probability tending to one under $\Prb_*$,
\begin{equation}\label{eq:adaptive_cost}
 \log\mathcal L\le B_L:=(A+1)I(1/2+\theta)+b,\qquad
 |K-k-(m+t)/2-\theta S_D|\le b/4 .
\end{equation}
Here $K$ counts all $N=L+t$ preparation steps. The first martingale subtracts the actual conditional means, before their convex upper bound is used.

\para{The stopping estimate}
Fix $Y$. If $S_D<A$, the state was active at every controlled step. Its word then satisfies
$\sum_{j<D}M_j\eta_j>D(1-2\rho)$. At fixed $Y$ the centers are constants and the transformation from spin words to sign words is a bijection. For any $s>0$ the number of such words is at most
\[
 2^D e^{-sD(1-2\rho)}\prod_{j<D}\cosh(sM_j)
 \le 2^D e^{-sD(1-2\rho)}\cosh(s)^D .
\]
This exponential moment counts all abstract binary words. It makes no independence assumption on the actual paths. Taking $s=\tfrac12\log((1-\rho)/\rho)$ yields $e^{Dh(\rho)}$. Apply~\eqref{eq:adaptive_fiber} under $\Prb_0$, then change measure only on the good likelihood event. This gives
\[
 \Prb_*(S_D<A)
 \le e^{B_L}\Prb_0(S_D<A)+\Prb_*(\log\mathcal L>B_L)
 \le e^{-\gamma L+o(L)}+O_\theta(L/b^2)=o(1).
\]
The last probability is controlled under the changed law without an exponential prefactor.

\para{Width and remainder}
Retain $A\le S_D\le A+1$ and~\eqref{eq:adaptive_cost}. Equations~\eqref{eq:adaptive_k} and~\eqref{eq:adaptive_cost} imply
$|\log_2 W_K-h_0-2b|\le c_3 b/4+O(1)<b$.
Thus $q=2^{h_0}\le W_K\le 2^m$ and $O(b)$ exponents remain. The first $d+D$ terms in $R_N$ contribute at most
\[
 W_K2^{-m}(1+2^D/3^k)\le2
\]
by splitting the sum at $d$ and using $k$ preceding odd steps in the second part. Before selection, condition only on $\mathcal H_D$. The state at step $d+D$ is a known integer plus an odd multiple of the independent uniform integer $\lfloor Y/2^D\rfloor$. The remaining parities are therefore independent fair bits. As in Lemma~\ref{lem:spread}, the internal remainder of these steps has bounded moment of order $1/2$. Requiring $R_N\le\log L$ loses $o(1)$ mass in addition to the previous exclusions.

\para{Counting at fixed disorder}
Let $\mathcal A$ denote the resulting selection. At fixed $J$ use the masses $2^{-m}p_D(z\mid Y_{<D})\mathbf1_{\mathcal A}$ on $(y,z)$. Their sum $m_*(J)$ satisfies $2^{-t}\sum_J(1-m_*(J))=\Prb_*(\mathcal A^c)=o(1)$. Hence $m_*\to1$ in probability for uniform $J$. At each $y$ the sum over $z$ is at most $2^{-m}$. For a given exponent $K$, $B\equiv c\bmod q$ implies
\[
 W_K(J+y/2^m)\in\bigcup_{j\in\mathbb Z}[c+jq-H,c+jq],
 \qquad H=1+\log L ,
\]
since $W_K z/2^L\le1$. Counting the $y$ grid after summing over $z$ gives
\[
 \mu_K(c)\le 2^{-m}(1+(W_K+H)/q)(1+2^mH/W_K)\le3(1+H)/q .
\]
In particular $\mathcal D=O(b\log L)$. On every retained pair at fixed $J$ the likelihood ratio relative to physical weight $2^{-L}$ is
\begin{equation}\label{eq:adaptive_payment}
 \frac{2^{-m}p_D(z\mid Y_{<D})}{2^{-L}}
 =\frac{\mathcal L(z,Y)}{P_L}
 \le \exp\{L[(1-x)I(u)+\delta\rho I(1/2+\theta)]+o(L)\}.
\end{equation}

The retained masses are independent of $Z$. Lemma~\ref{lem:delayed} and the sector variance bound in the proof of Theorem~\ref{thm:positive} give filtered mass $1+o_{\Prb}(1)$. Using~\eqref{eq:adaptive_payment} in the pointwise comparison~\eqref{eq:prefix_gain} yields $\log\ZZ_{h_0}\ge LG-o(L)$ with probability tending to one. Each spin word has auxiliary mass at most $O(b\log L)/q$ since it prescribes one residue per exponent. The same uniform-reference restriction, conditional drift and deterministic exceptional-event bounds as in Section~\ref{sec:prefix_extension} now give both inequalities in~\eqref{eq:adaptive_bound}.
\end{proof}

\subsection{Strict improvement and the two width constraints}\label{sec:adaptive_width}

\begin{proof}[Proof of the horizon statement in Theorem~\ref{thm:adaptive}]
At $\tau=T_+(\alpha,\beta)$ take $x=\min(\alpha,x_s)$. Then $u_0=u_\tau(x)\in(1/2,1)$ and $xg=(1-x)I(u_0)$. Choose
\[
 (1-x)F(u_0)/\log2<\delta<c_3u_0(1-x).
\]
When $c_3u_0\ge1$ this interval has length $(1-x)h(u_0)/\log2>0$. On $[1/2,1/c_3]$, convexity and the two endpoint values give $I(u)-u\log3<0$. Also $\delta<x+\tau$ since $c_3<\tau_c$. Choose $\rho>0$ small enough for strict feasibility at $\theta=0$ in the continuous extension of~\eqref{eq:adaptive_params}. Then
\[
 \left.\frac{\partial G}{\partial\theta}\right|_{\theta=0}
 =\delta\rho I'(u_0)>0.
\]
A sufficiently small fixed $\theta>0$ gives strict gain at the old boundary and, by continuity, in a right neighborhood of it.

To see that there are no gaps, start from any feasible positive choice at $\tau_1$, with parameters $u_1,\delta_1$. For $\tau_c\le\tau\le\tau_1$ put
\[
 r_*=\frac{a(\tau+x)-(1-x)/2}{a(\tau_1+x)-(1-x)/2},\qquad
 \delta=r_*\delta_1,\qquad u=1/2+r_*(u_1-1/2).
\]
Here $0<r_*\le1$ and the new $u$ satisfies~\eqref{eq:adaptive_params}. The width condition holds because $u\ge r_*u_1$, and $F(u)\le r_*F(u_1)$ by convexity. Thus $\gamma$ stays positive and neither cost increases. Every feasible positive point extends to the right by continuity.

Finally $u_{\rm eff}=a(\tau+x)/(1-x)=u+\delta\rho\theta/(1-x)$. For $c_3u\le1$ it is below $1/c_3+1/4<1$. Otherwise~\eqref{eq:adaptive_feasible} implies $c_3u h(\rho)<h(u)$, so $\rho<1-u$ and $u_{\rm eff}<u+(c_3/2)(1-u)<1$. This forces $\tau<2\tau_c$. A sequence with $\tau\uparrow2\tau_c$ would require $x\to0$, $u_{\rm eff}\to1$ and hence $u\to1$. The type cost would tend to $\log2$ while $xg\to0$ at fixed $\beta$. This rules out equality of the supremum with $2\tau_c$.
\end{proof}

\begin{proposition}[Independent high bits and marginal dispersion]\label{prop:independent_suffix}
Under the full auxiliary law before selection, let $f$ be the maximum number of high bits of $r$ forming a uniform block independent of all lower bits of $r$. Then
\[
 (x-\delta)_+\le\liminf_L f/L\le\limsup_L f/L\le(x-\rho\delta)_+ .
\]
In the second row of Table~\ref{tab:adaptive}, $f=0$ for all sufficiently large $L$, although $y$ remains uniform for every $J$.
\end{proposition}

\begin{proof}
The last $(m-D)_+$ bits of $y$ are fresh. For the upper bound choose two low parity words starting with $10$ and $01$ in chronological order, followed by the same suffix of length $d-2$ with $k-1$ successes. Taking successive differences of $\lfloor i(k-1)/(d-2)\rfloor$ makes each suffix count differ by at most two from the target of slope $k/d$. Both words therefore survive the type cutoff. For the corresponding $z,z'$, the first two iterates are $(3z+1)/4$ and $(3z'+2)/4$ at time two, and
\[
 2^d(T^d(z')-T^d(z))=3^{k-1}(3(z'-z)+1).
\]
The difference is a nonzero multiple of $3^{k-1}$ with quotient prime to 3. Both states lie in $[0,3^k+R_*]$ with $R_*/3^k=o(1)$. The absolute difference is therefore $3^{k-1}$ or $2\cdot3^{k-1}$.

For $j\ge1$ the parity of $T^j(n)$ on the group of order $2^{j+1}$ changes under translation by $2^j$. It has no nonzero period, as every nontrivial subgroup contains $2^j$. The state difference just found is nonzero modulo $2^{j+1}$. Since $3^kY$ ranges over the group, the two states give opposite signs $\eta_j$ for some prefix of $j$ bits. Set $j=\min(m,\lceil A\rceil)-1$, which is at least one for large $L$. All states are still active since $S_j\le j<A$. The separating prefix has positive probability and $|M_j|<1$ there. By~\eqref{eq:adaptive_step} the bit $Y_j$ is biased given the low bits and this prefix. No independent uniform high block can contain it. Hence $f\le m-\min(m,\lceil A\rceil)$, which is zero eventually if $\rho\delta>x$.
\end{proof}

\para{Size of the dependence}
For $m<D$, suppose $0<\rho'<1/2$, $x\rho'<\delta\rho$ and
\[
 x[\log2-h(\rho')-\rho'I(1/2+\theta)]>(1-x)F(u).
\]
Then $\Prb_*(S_m<\rho'm)=o(1)$. Indeed on this event the original control is active through $m$ steps. Apply~\eqref{eq:adaptive_fiber} at length $m$, the same sign count with $\rho'$ and the likelihood estimate through $m$ steps with compensator at most $\rho'm I(1/2+\theta)$ on the event. The centers remain unchanged. The chain rule for mutual information in nats and $I(1/2+s)\ge2s^2$ give
\[
 \operatorname{MI}_*(z;y)=\sum_{j<m}\E_* I(1/2+\theta v_j)
 \ge2\theta^2(\E_* S_m)^2/m .
\]
In the second row of Table~\ref{tab:adaptive}, $\rho'=0.15$ gives a margin above $0.00454$, hence $\liminf_L\operatorname{MI}_*(z;y)/L\ge 0.00003759966$.

\para{The remaining support restriction}
At fixed $J$, suppose $e^{o(L)}$ sectors carry order-one total mass with $W_K\le 2^{wL+o(L)}$ and a remainder of subexponential range in each sector. Then at most $2^{\max(w,0)L+o(L)}$ pairs $(K,B\bmod q)$ are occupied within these sectors. A per-pair cap of $2^{-xL+o(L)}$ forces $x\le\max(w,0)$. The same follows from subexponential $\mathcal D$ by Cauchy--Schwarz. This is a restriction on full-prefix dispersion. The following construction obtains pressure beyond this width using a weaker bound on word masses.

\section{Pressure beyond the dispersion width}\label{sec:two_blocks}

We use the first block twice. Its statistics give a contribution to the score and control how many trajectories can produce the same word in the next block. This second use requires bounds on the actual integer states. The extra reward below concerns the combined weight of the two blocks. It need not bound the increment of the unrestricted log partition function between their endpoints.

Use a feasible preparation from~\eqref{eq:adaptive_params}--\eqref{eq:adaptive_feasible} at $x=w$ and write
\[
 C=(1-w)I(u)+\delta\rho I(1/2+\theta).
\]
We allow $wg-C\le0$. Choose $1/2<p<1$, $s>0$ with $w+s\le\alpha$, and $0<r,\phi<1/2$. In this construction $r$ is a control parameter and $i$ indexes the physical residues. Put
\begin{equation}\label{eq:two_rewards}
 \begin{aligned}
 R_1&=w[\beta(2p-1)-I(p)],&
 R_2&=sr[2\beta\phi-I(1/2+\phi)],\\
 E&=\min(s,c_3pw)\log2-wF(p),&
 G_2&=R_1+R_2-C .
 \end{aligned}
\end{equation}
The second block requires
\begin{equation}\label{eq:two_slack}
 \gamma_1=E-s[h(r)+rI(1/2+\phi)]>0 .
\end{equation}
Since $E\le s\log2$, there is then a unique $r_*\in(r,1/2)$ with $h(r_*)=E/s-rI(1/2+\phi)$. The thermal choice $p=1/2+\phi=(1+\tanh\beta)/2$ gives $R_1=wg$ and $R_2=srg$. A different $p$ allows a trade-off between the first reward and the remaining dispersion.

\begin{theorem}[Two consecutive window blocks]\label{thm:two_blocks}
For fixed parameters as above, $\tau\ge\tau_c$ and $\beta>0$,
\begin{equation}\label{eq:two_bound}
 \begin{aligned}
 \liminf_L\varphi_{\mathrm q,n}(\beta)&\ge [G_2]_+/\alpha,\\
 \liminf_L\Phi_n^{\mathrm{FP},0}(\beta,\lambda)
 &\ge \big[G_2-|\lambda|(\alpha-w-2sr_*)\big]/\alpha
 \qquad(\lambda\in\mathbb R).
 \end{aligned}
\end{equation}
The first bound also holds for $n^{-1}\log\ZZ_n$ with probability tending to one up to any fixed positive error. Define $T_2(\alpha,\beta)$ as the supremum of $\tau\ge\tau_c$ admitting either a feasible $G>0$ in Theorem~\ref{thm:adaptive} or a choice satisfying~\eqref{eq:two_slack} with $G_2>0$. This set is $[\tau_c,T_2)$, with $T_{\rm ad}\le T_2<2\tau_c$. For $p_\beta=(1+\tanh\beta)/2$,
\begin{equation}\label{eq:two_long}
 \alpha>\left(1+\frac{F(p_\beta)}{\log2}\right)
             \frac{1-aT_+(\alpha,\beta)}{1+a}
 \quad\Longrightarrow\quad T_2>T_{\rm ad}.
\end{equation}
In particular $\alpha\ge(1+c_3)/(2(1+a))\simeq1.1428484$ suffices for every $\beta>0$.
\end{theorem}

\subsection{A bound on the mass of each future word}\label{sec:two_word}

Set $H=\lfloor wL\rfloor$, $D=\lfloor sL\rfloor$ and $Z=Z_0+2^H U$ with $0\le Z_0<2^H$. Here $D$ refers to the second window block. The independent uniform integer $U$ has $n-H\ge D$ bits. Let $\mu_i$ denote the retained preparation masses from Section~\ref{sec:adaptive_stop}. Their sum tends to one in probability over $J$, and $\mu_i\le 2^{-L}\exp(LC+o(L))$. At most $O(b)$ exponents $K$ remain. For each of them, the masses per class of $B\bmod 2^H$ are $O((1+\log L)2^{-H})$ and the actual $B$ values lie in an interval of length at most $2^{H+3b}+\log L$. Both statements are uniform in $J$.

\para{First block and selection}
Put $A_i=3^{K_i}Z_0+B_i$, where $B_i=T^N(2^LJ+i)$. Use~\eqref{eq:delayed} with depth $H$, $M=\lceil L^{9/10}\rceil$ and inverse temperature $\beta_p=\frac12\log(p/(1-p))$, denoting the resulting density by $\bar f_p$. Lemma~\ref{lem:delayed} and the variance calculation in Section~\ref{sec:prefix_extension} give $\sum_i\mu_i\bar f_p(A_i)\to1$ in probability over $J,Z_0$.

Require every suffix of length $j\le H$ in the first block to have its number of odd steps within $3M$ of $pj$. Each word has preparation mass $O(b\log L)2^{-H}$ by the parity bijection at fixed exponent. Under each delayed product law the mean suffix count differs from $pj$ by at most $M$. Hence the discarded filtered mass is $O(b\log L)\,2H\exp(-8M^2/H)=o(1)$ by Hoeffding's inequality. For the coupled bound additionally require first-block overlap of absolute value at most $\varepsilon$ with the uniform reference. The reference prefix is balanced to within $\varepsilon H/4$ in spin sum with probability tending to one. For each such fixed reference, the comparison in Section~\ref{sec:prefix_extension} costs $O(b\log L)\exp(-\varepsilon^2 H/8)$. Both restrictions are decided before $U$ is used.

On the event that the remaining mass $Y_0$ is at least $1/4$, normalize to
$\nu_i=\mu_i\bar f_p(A_i)\mathbf1_{\rm retained}/Y_0$.
This event has probability tending to one. Write $v_i$ for the odd count and $S_{i,H}$ for the spin sum on the first block. On the selection, $v_i=pH+O(M)$ and every log density in the delayed average equals $HI(p)+O_{\beta_p}(M)$, by $\beta_p(2p-1)-\log\cosh\beta_p=I(p)$. Bounding the average between the extrema gives
\begin{equation}\label{eq:two_price}
 2^{-L}e^{\beta S_{i,H}}\ge\nu_i e^{L(R_1-C)-o(L)},\qquad
 \sum_{i:K_i=K,\ B_i=B}\nu_i\le e^{-Hh(p)+o(L)} .
\end{equation}
The second inequality uses the entire mass of a congruence class. It accounts for trajectories that already share the same integer state.

\begin{lemma}[Remaining word dispersion]\label{lem:remaining}
Uniformly on these prefixes, for any $U$ and any word $\sigma$ of $D$ subsequent spins,
\begin{equation}\label{eq:two_cap}
 \nu\{i:\text{the second word of }i\text{ is }\sigma\}
 \le \exp\{-LE+o(L)\}.
\end{equation}
\end{lemma}
\begin{proof}
After $H$ steps the state is $B'_i+3^{K_i+v_i}U$ with $B'_i=T^H(A_i)$. Fix $(K_i,v_i)=(K,v)$ and put $V=3^v$. If $e_j$ are the first-block parities and $c_j$ counts successes in the last $j$ positions, then $|c_j-jv/H|\le6M$. Consequently
\[
 B'_i=V2^{-H}A_i+R'_i,\quad
 0\le R'_i=\tfrac12\sum_{j=0}^{H-1}e_{H-1-j}3^{c_j}2^{-j}
 \le H3^{6M}\max(1,V2^{-H})=:R_* .
\]
The real span $\Delta$ of $A_i$ in the sector is at most $2^{H+3b}+\log L$. At fixed $U$, the prescribed word forces one class of $B'_i$ modulo $2^D$ since the coefficient of $U$ is common. For each integer output $B'$, possible inputs lie between $2^H(B'-R_*)/V$ and $2^HB'/V$. The number of distinct input values is therefore at most
\[
 \left(1+\left\lfloor\frac{V2^{-H}\Delta+R_*}{2^D}\right\rfloor\right)
 \left(1+\left\lfloor\frac{2^HR_*}{V}\right\rfloor\right)
 \le e^{o(L)}\max(1,V2^{-D})\max(1,2^H/V).
\]
Each input fixes $B$ at fixed $K,Z_0$. Apply~\eqref{eq:two_price} without conditioning $\nu$ on the sector, then sum over $O(b(H+1))$ sectors. Since $v=pH+O(M)$, the exponent is
\[
 wh(p)-(c_3pw-s)_+\log2-w(1-c_3p)_+\log2
 =\min(s,c_3pw)\log2-wF(p).
\]
The positive parts also cover equality at either crossover and the regime $s>c_3pw$ where the exponent saturates.
\end{proof}

\para{Why the suffix condition matters}
A total count alone would fail even for uniform inputs $A<2^H$ in one sector. Take $H=3m$, $p=2/3$, $D=2H$. The $\binom{2m}{m}$ integers $z<2^{2m}$ with $m$ odd steps in $2m$ steps have outputs below $2\cdot3^m$ by the affine expansion. At least $\binom{2m}{m}/(2\cdot3^m)$ share an output $B$. Choose the same $0\le j<2^m$ with $B+3^mj\equiv-1\bmod 2^m$ and lift them to $A=z+2^{2m}j$. Their final $m$ steps are all odd. They have the prescribed total count, the same endpoint and the same future word. The zero delay alone gives each mass at least $e^{-Hh(p)}/M$ under the uniform-input filter. Their exponentially large multiplicity violates~\eqref{eq:two_cap} without the suffix test, which excludes this entire family for large $m$.

\subsection{Composing the two changes of measure}\label{sec:two_law}

\begin{proof}[Proof of~\eqref{eq:two_bound}]
Draw $J,Z_0$ and, when needed, the reference index under their physical law. On $Y_0<1/4$ use the physical law throughout. On a good prefix restart the construction of Section~\ref{sec:adaptive_law} with hidden index $i\sim\nu$, target $rD$ and bias $\phi$. At step $j<D$ the spin is $\sigma_{i,H+j}=(2U_j-1)\eta_{i,j}$, where $\eta_{i,j}$ is determined by $i$ and the observed past since $3^{K_i+v_i}$ is odd. Start with $P_0=\nu$ and counters $a_{i,0}=0$. Let $m_j$ be the $P_j$-weighted mean of $\eta_{i,j}$ among the active indices $a_{i,j}<rD$, zero if none remain. Put
\[
 b_{i,j}=\mathbf1_{\{a_{i,j}<rD\}}(1-\eta_{i,j}m_j)/2,\quad
 a_{i,j+1}=a_{i,j}+b_{i,j},\quad
 \Prb_*(U_j=e\mid i,U_{<j})=\tfrac12+(2e-1)\phi b_{i,j}\eta_{i,j}.
\]
We suppress the fixed prefix data. As $\sum_iP_j(i)b_{i,j}\eta_{i,j}=0$, the observable bit is fair and Bayes' formula gives
\[
 P_D(i)=\nu_i\mathcal L_2(i,U),\qquad
 \mathcal L_2=\prod_{j<D}(1+2\phi b_{i,j}\sigma_{i,H+j}),\qquad
 \sum_iP_D(i)=1.
\]
At each fixed observed word the joint mass of that word and $i$ is $2^{-D}P_D(i)$. Take all remaining bits independently fair. Thus the disorder marginal is exactly preserved before the last selection. On the support of $\nu$, writing $\mathcal L_1$ for the preparation likelihood in~\eqref{eq:adaptive_law}, we have the full density identity
\begin{equation}\label{eq:two_identity}
 \frac{P_D(i)}{2^{-L}}
 =\frac{\mathcal L_1(i,J)}{P_L}\,
   \frac{\bar f_p(A_i)}{Y_0}\,\mathcal L_2(i,U).
\end{equation}
Here $P_L$ is the initial truncated type mass. The first selection is already included in $\mu_i$. The normalization $Y_0$ is local to the observed prefix and never weights its physical law.

\para{Stopping and payment}
Write $S_2(i)$ for the second spin sum and $I_\phi=I(1/2+\phi)$. Given $i$ and the past, the spin has mean $2\phi b_{i,j}$ and the expected log likelihood increment is $I(1/2+\phi b_{i,j})\le b_{i,j}I_\phi$. Centering by the exact conditional means gives total variances $O_\phi(D)$. As $a_{i,D}\le rD+1$, except on a set of controlled probability $O_\phi(D/b^2)$,
\[
 \log\mathcal L_2\le (rD+1)I_\phi+b=:B_L,\qquad
 |S_2(i)-2\phi a_{i,D}|\le b.
\]
At fixed $U$, failure to reach $rD$ implies $\sum_{j<D}m_j\eta_{i,j}>D(1-2r)$. The centers are common to all candidates. The exponential moment count in Section~\ref{sec:adaptive_stop} bounds the number of such sign words by $e^{Dh(r)}$, and the sign-to-spin map is bijective. By Lemma~\ref{lem:remaining},
\[
 \Prb_*(a_{i,D}<rD)
 \le e^{B_L+Dh(r)-LE+o(L)}+\Prb_*(\log\mathcal L_2>B_L)
 \le e^{-\gamma_1L+o(L)}+o(1).
\]
Hence the posterior mass of indices reaching the target and satisfying both estimates is at least $1/2$ with probability tending to one over uniform $U$, by averaging and Markov's inequality. For each such index,
$\nu_i e^{\beta S_2(i)}=P_D(i)e^{\beta S_2(i)-\log\mathcal L_2}\ge P_D(i)e^{LR_2-o(L)}$.
Multiply~\eqref{eq:two_price} by $e^{\beta S_2(i)}$ and sum at fixed disorder. The selected physical sum is at least $\frac12 e^{LG_2-o(L)}$. We never condition the disorder on successful stopping.

\para{The second overlap}
Fix $r\le q<r_*$. At fixed $U$, second words with absolute overlap above $1-2q$ with the reference lie in two Hamming balls about its word and the opposite word. Their combined size is at most $2e^{Dh(q)}$. On the good likelihood set their posterior mass is at most
\[
 2e^{B_L+Dh(q)-LE+o(L)}=o(1)
\]
by~\eqref{eq:two_cap}, even though the reference shares the disorder. Excluding them leaves mass at least $1/2-o(1)$ on the good realizations. All restrictions are known at time $H+D$. The drift and exceptional-event estimates of Section~\ref{sec:prefix_extension} now apply, with coupling cost at most $|\lambda|(\varepsilon H+(1-2q)D+n-H-D)$. Taking the lower limit in $L$, then $\varepsilon\downarrow0$ and $q\uparrow r_*$, gives the coupled claim. The zero option from time zero gives the positive part in the pressure bound.
\end{proof}

\subsection{Separation of the sufficient horizons}\label{sec:two_range}

\begin{proof}[Proof of the horizon statement in Theorem~\ref{thm:two_blocks}]
Take $p=p_\beta$ and $\phi=p-1/2$. By Section~\ref{sec:adaptive_width}, $F(p)<c_3p\log2$. Choose
\[
 F(p)/\log2<\kappa<c_3p,\qquad
 0<r<1/2,\qquad \kappa[I(r)-rI(p)]>F(p),
\]
which is possible for $r$ small. With $s=\kappa w$ we have $\gamma_1>0$ and $R_1+R_2=(1+\zeta)wg$, where $\zeta=\kappa r>0$.

Approach $T_{\rm ad}$ along feasible positive choices of Theorem~\ref{thm:adaptive} with $\tau>T_+$. Write
\[
 d=\delta/(1-w),\quad Q=u+d\rho\theta,\quad
 c=I(u)+d\rho I(1/2+\theta),\quad \tau=(1-w)Q/a-w.
\]
We have $Q<1$ as shown in Section~\ref{sec:adaptive_width}. Hence
$w<(1-a\tau)/(1+a)\le1/(2(1+a))<1/2$ and $c<wg/(1-w)<g$. The widths stay bounded away from zero. Otherwise on a subsequence $c\to0$, $u\to1/2$ and $(d\rho\theta)^2\le d\rho c/2\to0$, since $d\rho<c_3/2$ and $I(1/2+\theta)\ge2\theta^2$. This would force $\tau\to\tau_c$.

Under~\eqref{eq:two_long}, take $\kappa$ close enough to its lower endpoint that $(1+\kappa)w<\alpha$ along the sequence, then fix $r$. Keep $u,d,\rho,\theta$ and set
\[
 \epsilon=\frac{\zeta}{2(1+\zeta)},\quad w'=(1-\epsilon)w,\quad
 s'=\kappa w',\quad \delta'=d(1-w'),\quad
 \tau'=\tau+\epsilon w(1+Q/a).
\]
The preparation margin divided by $1-w'$ is unchanged and $\delta'<c_3u(1-w')<\tau_c$. The gain increases by
\[
 (1+\zeta)w'g-(1-w')c-[wg-(1-w)c]
 =w(\zeta g/2-\epsilon c)>0.
\]
The time increase is uniformly positive along the sequence. This proves strict improvement without assuming attainment. The uniform sufficient length follows from $aT_+>1/2$ and $F(p)<c_3\log2$.

The interpolation in Section~\ref{sec:adaptive_width} with $w$ fixed leaves the window parameters unchanged and does not increase $C$. Every strictly positive choice persists to the right by continuity. There are thus no gaps. Finally $2sr<c_3pw$ by~\eqref{eq:two_slack} and $h(r)\ge2r\log2$. Duality gives $R_1+R_2\le(w+sr)g$. Approaching $2\tau_c$ forces $w\to0$, $Q\to1$ and $u\to1$ as before. The gross reward would vanish while the type cost tends to $\log2$, proving $T_2<2\tau_c$.
\end{proof}

\para{Duration and reward}
For fixed $\alpha,\beta>0$ take $\tau=\tau_c+w$, $\delta=1/2$, $\rho=1/4$, $\theta=w^2$ and $s=\alpha-w$. For small positive $w$, $u-1/2\sim(2a+1/2)w$, the preparation margin tends to $I(1/4)/2>0$ and $C=O(w^2)$. With the thermal choice, $E>0$ for small $w$. Choose $r>0$ small enough for each such $w$ before taking $L\to\infty$. This gives positive gain with $(w+s)/w$ arbitrarily large. However $sr\log(1/r)\le sh(r)<c_3w\log2$, so the equivalent duration $x_{\rm eq}=(R_1+R_2)/g$ satisfies
\[
 x_{\rm eq}\le w+sr\le w+\frac{c_3w\log2}{\log(2s/(c_3w))}
 \qquad(2s>c_3w).
\]
The extra gain per unit width therefore vanishes in this construction as $s/w\to\infty$.

\para{Short windows and a global exclusion test}
For an arbitrary feasible width $z$ in Theorem~\ref{thm:adaptive}, put $q=\delta\rho/(1-z)<c_3u/2$. For $y>0$ put $\widetilde y=y+(c_3/2)\log\cosh(y/2)$. Use
$I(u)\ge u\widetilde y-\ell(\widetilde y)$ and $I(1/2+\theta)\ge y\theta-\log\cosh(y/2)$. Since $(1-z)(u+q\theta)=a(\tau+z)$, the earlier gain satisfies
\begin{equation}\label{eq:old_exclusion}
 G\le(1-z)[\ell(\widetilde y)-a\tau y]+z[g-a(1+\tau)y].
\end{equation}
Strict negativity of both brackets excludes all widths, even on a neighborhood of $\tau$. This bounds the earlier criterion only. Table~\ref{tab:two} gives five such examples with $G_2>0$, including
$T_{\rm ad}(0.215,0.8)<4.41<4.414<T_2(0.215,0.8)$.

\section{Entropy transfer and the arithmetic gain on two steps}\label{sec:transfer}

The second block in Theorem~\ref{thm:two_blocks} pays a likelihood cost to reach a stopping threshold. We give an alternative control that uses all the predictive entropy. A two-step identity then improves the resulting pressure bound even in examples where the predictive entropy itself admits no strict improvement.

\subsection{Two lower bounds from the same first block}
Retain the preparation and the parameters $w,p,s$ of~\eqref{eq:two_rewards}, with $E>0$, $w+s\le\alpha$ and $\beta>0$. We dispense with~\eqref{eq:two_slack}. Write $\psi$ for the inverse of $h$ on $[0,1/2]$, $g(t)=\log\cosh t$, $g=g(\beta)$, and define
\begin{equation}\label{eq:transfer_functions}
 R_\beta(q)=\inf_{t\in\mathbb R}
  [qg(\beta+t)+(1-q)g(\beta-t)],\qquad f_\beta(e)=R_\beta(\psi(e)).
\end{equation}
Set $e=E/s\in(0,\log2)$, $q_e=\psi(e)$ and $d=f_\beta'(e)$. Choose $0<l<q_e<r<1/2$, where $r$ now denotes an interval endpoint. Put
\begin{equation}\label{eq:arith_constants}
\begin{aligned}
 B(x)&=R_\beta(x)-f_\beta(e)-d[h(x)-e], &\kappa&=(1+e^{4\beta})^{-1},\\
 A_0&=\min\{B(l),B(r)\}, & A_1&=d\kappa l(1-2r)^2,\\
 \Delta&=\frac{A_0A_1}{A_0+2A_1}, &
 G_{\rm ent}&=R_1-C+s f_\beta(e),\\
 G_{\rm ar}&=G_{\rm ent}+s\Delta.&&
\end{aligned}
\end{equation}

\begin{theorem}[Entropy transfer and arithmetic improvement]\label{thm:transfer}
For $\tau\ge\tau_c$ and the above feasible choices, $\Delta>0$. For $G_*=G_{\rm ent}$ or $G_{\rm ar}$,
\begin{equation}\label{eq:transfer_bound}
\begin{aligned}
 \liminf_{L\to\infty}\varphi_{\mathrm q,n}(\beta)&\ge [G_*]_+/\alpha,\\
 \liminf_{L\to\infty}\Phi_n^{\mathrm{FP},0}(\beta,\lambda)
 &\ge [G_*-|\lambda|(\alpha-w-2sq_e)]/\alpha .
\end{aligned}
\end{equation}
The same bounds hold for the respective normalized log sums with probability tending to one up to any fixed positive error, at fixed $\lambda$. The first gain uses the word-mass bound in Lemma~\ref{lem:remaining} and predictability alone. The second also uses the affine arithmetic of the trajectories.
\end{theorem}

\subsection{The local coupling and its curvature}\label{sec:local_coupling}
Let $\eta,X$ be signs with $\Prb(\eta=1)=q$ and $X$ fair. Then $R_\beta(q)$ is the maximum of $\beta\E[\eta X]-\mathrm{MI}(\eta;X)$ over their couplings, where $\mathrm{MI}$ denotes mutual information in nats. Indeed, add $t\E X=0$ and use the Gibbs variational formula on each conditional law of $X$ relative to the fair law. The two maximizing means are $\tanh(\beta+t)$ and $-\tanh(\beta-t)$. The marginal is fair precisely when
\begin{equation}\label{eq:transfer_t}
 \sinh(2t)=(1-2q)\sinh(2\beta).
\end{equation}
Thus $|t|\le\beta$, and all entries of the resulting channel are at least $\kappa$. A row of zero source mass may use the same formula.

The function $R_\beta$ is symmetric and concave as an infimum of affine functions. In entropy coordinates $f_\beta$ is increasing and strictly convex. Indeed for $0<q<1/2$, put $z=1-2q$, $k=\tanh\beta$ and use~\eqref{eq:transfer_t}. Stationarity removes the derivative of $t$ and gives
\[
 f_\beta'(h(q))=\frac{g(\beta+t)-g(\beta-t)}{\log((1-q)/q)}
 =\frac{\operatorname{artanh}(k\tanh t)}{\operatorname{artanh}z}.
\]
The numerator is increasing and concave in $z$ since $t$ is increasing and concave and the outer derivative in $t$ is $k/[1+(1-k^2)\sinh^2t]$. The denominator is increasing and strictly convex. Both vanish at zero, so division of each by $z$ proves that the ratio decreases strictly in $z$. This proves $d>0$, $A_0>0$ and $B(x)\ge A_0$ outside $[l,r]$ on the lower half. Since $f_\beta(0)=0$ and $f_\beta(\log2)=g$,
\begin{equation}\label{eq:transfer_chord}
 2qg\le R_\beta(q)\le h(q)g/\log2\qquad(0\le q\le1/2).
\end{equation}
The lower bound follows from concavity of $R_\beta$ and its endpoint values on this half.

\subsection{Reconstruction under an arbitrary disorder law}\label{sec:reconstruct}
Let a finite hidden index $i$ have initial distribution $\nu$. For a word of $D$ signs $X$, put $\mathcal F_j=\sigma(X_{<j})$, $\sigma_j=X_j\eta_j(i,X_{<j})$, $0\le j<D$. A reference spin is $X_j\xi_j(X_{<j})$ with $\xi_j$ predictable. Consider the physical logarithm
\[
 \mathcal B(X)=\log\sum_i\nu_i
 \exp\left\{\sum_{j<D}(\beta X_j\eta_j+\lambda\xi_j\eta_j)\right\}.
\]
Assume that for each fixed $X$, every spin word has $\nu$-mass at most $e^{-m}$, $0\le m\le D\log2$. Write $\mathcal U$ for the fair product law.

\begin{lemma}[Finite entropy transfer]\label{lem:transfer}
For any law $P$ of $X$, write $p_j=P(X_j=1\mid\mathcal F_j)$ and $T_P=\sum_j\E_P|2p_j-1|$. With $b_m=D[f_\beta(m/D)-|\lambda|(1-2\psi(m/D))]$,
\begin{equation}\label{eq:transfer_tail}
 \E_P\mathcal B\ge b_m-\beta T_P,\qquad
 \mathcal U\{\mathcal B\le b_m-z\}\le\exp[-z^2/(2\beta^2D)]\quad(z>0).
\end{equation}
\end{lemma}

\begin{proof}
Construct a joint law $\mathbb Q$ from scratch for $P$. Start with masses $M_\varnothing(i)=\nu_i$. At a live prefix $v$ with $\sum_i M_v(i)=P(v)>0$, put $p=P(v+)/P(v)$ and $q=\sum_{\eta_j(i,v)=+1}M_v(i)/P(v)$. Write $a_\eta$ for the probabilities of a positive output in the fair channel from Section~\ref{sec:local_coupling} at $q$. Use
\[
 K_v(+\mid\eta)=
 \begin{cases}
  2p\,a_\eta,&p\le1/2,\\
  1-2(1-p)(1-a_\eta),&p>1/2 .
 \end{cases}
 \qquad M_{vb}(i)=M_v(i)K_v(b\mid\eta_j(i,v)).
\]
The two children sum to $M_v(i)$ for each $i$, and summing over indices gives $P(vb)$. This also covers forced bits. The two marginals are therefore $\nu$ and $P$. The second operation on the fair bit flips it with probability $|p-1/2|$ averaged at this node. It loses at most $\beta|2p-1|$ in score and cannot increase information. Optimality is used only for the auxiliary fair bit.

Let $q_j=\mathbb Q(\eta_j=1\mid\mathcal F_j)$ and $Y=(\eta_j)_{j<D}$. For fixed $x$, let $\pi_x$ be the distribution of $Y(i,x)$ under $\nu$. Its atoms are at most $e^{-m}$. With all entropies below taken under $\mathbb Q$, data processing at each fixed $x$ gives
\[
 m\le\E[-\log\pi_X(Y)]
 =H(Y\mid X)+\E_P D_{\rm KL}(\mathcal L(Y\mid X)\Vert\pi_X)
 \le H(Y\mid X)+\mathrm{MI}(i;X).
\]
On the other hand,
\[
 H(Y\mid X)\le\sum_j H(\eta_j\mid X_{\le j})
 =\sum_j\E h(q_j)-\mathrm{MI}(i;X).
\]
Indeed $\mathrm{MI}(i;X_j\mid\mathcal F_j)=\mathrm{MI}(\eta_j;X_j\mid\mathcal F_j)$ since the kernel reads $i$ only through its current sign. Thus $\sum_j\E h(q_j)\ge m$. Testing the Gibbs formula at each $x$ with the conditional law of $i$ costs exactly $\mathrm{MI}(i;X)$ on average. By the channel bound,
\begin{equation}\label{eq:transfer_W}
 \E_P\mathcal B\ge W-\beta T_P-|\lambda|\sum_j\E |1-2q_j|,
 \qquad W=\sum_j\E R_\beta(q_j).
\end{equation}
Use Jensen for $f_\beta+2|\lambda|\psi$, increasing and convex, and $|1-2q|=1-2\psi(h(q))$.

For the tail first define the bad event from $\mathcal B$, then choose the uniform law conditioned on that event if nonempty. Its relative entropy is minus the logarithm of its probability. Reconstruct the joint law using its prefix masses. Conditioning an already constructed fair coupling could change the hidden marginal. The chain rule and convexity give
\[
 D_{\rm KL}(P\Vert\mathcal U)=\sum_j\E_P I(p_j)
 \ge D I((1+T_P/D)/2)\ge T_P^2/(2D).
\]
This proves~\eqref{eq:transfer_tail}. The first inequality gives the sharper exponent $-D I((1+z/(\beta D))/2)$ for $0<z\le\beta D$. Larger deviations below $b_m$ are impossible.
\end{proof}

\para{Sharpness for predictable signs}
Take all sign strings of weight $\lfloor qD\rfloor$ with equal mass, independent of the past, where $0<q<1/2$ and $\lambda=0$. The word cap gives $m/D\to h(q)$. If $X$ has $M$ positive signs, the number $j$ of common positive positions has mass $\binom Mj\binom{D-M}{\lfloor qD\rfloor-j}/\binom D{\lfloor qD\rfloor}$. Uniform Stirling bounds give its log mass as minus $D$ times the empirical mutual information up to $O(\log D)$. There are at most $D+1$ tables. As $M/D\to1/2$, feasible tables approximate every limiting coupling by rounding $j$ within its feasible interval. Maximizing the tilted mass thus gives $\mathcal B/D\to f_\beta(h(q))$ in probability and in mean under $\mathcal U$. Further improvement requires structure beyond the cap.

\subsection{The arithmetic constraint across consecutive steps}\label{sec:arithmetic}
\begin{proof}[Proof of Theorem~\ref{thm:transfer}]
On a good prefix of Section~\ref{sec:two_word}, use its normalized law $\nu$ before the $D=\lfloor sL\rfloor$ fresh bits. Truncate $U$ to these bits $b_j$ and set $X_j=2b_j-1$. The entries are $B'_i+A_i^*U$ with $A_i^*=3^{K_i+v_i}$, of subexponentially many distinct slopes. The fixed reference index also gives predictable signs. Lemma~\ref{lem:remaining} supplies $m=LE-o(L)$ uniformly, so Lemma~\ref{lem:transfer} gives the second-block contribution for $G_{\rm ent}$.

\para{Information within a sector}
Write $Z'=B'_i\bmod 2^D$ and $V_j=(A_i^*,Z'\bmod 2^j)$. The cap at $U=0$ gives $H_\nu(Z'\mid A_i^*)\ge De-o(D)$ since $H_\nu(A_i^*)=o(D)$. Under the reconstruction for any $P$, the likelihood of an observed past is constant on each $V_j$. All previous parities are fixed there and each previous kernel uses only the corresponding sign. Hence the conditional law of $i$ given $(V_j,\mathcal F_j)$ is $\nu$ conditioned on $V_j$ on every live sector. Adding $2^j$ to the entry preserves the preceding parities and changes the state at time $j$ by an odd integer. With $x_j$ the smaller conditional probability of the two values of bit $j$ of $Z'$ given $V_j$ under $\nu$, this proves
\[
 \sum_j\E_\nu h(x_j)=H_\nu(Z'\mid A_i^*),\qquad
 J_j=\E_{\mathbb Q}h(q_j)-\E_\nu h(x_j)
 =\mathrm{MI}_{\mathbb Q}(\eta_j;V_j\mid\mathcal F_j)\ge0 .
\]

\para{Orientation of the children}
Fix $V_j$ and the past with $j<D-1$. Let $Y_i=T^j(B'_i+A_i^*U_{<j})$ using just the first $j$ bits, and $a'=A_i^*3^{N_j}$, where $N_j$ counts their odd steps in this block. This odd coefficient is common to the sector. Then $\eta_j=(-1)^{Y_i}$ and $\eta_{j+1}^{(b)}=(-1)^{T(Y_i+a'b)}$ for the choice $b_j=b$. For even and odd $Y$ the difference $T(Y+a')-T(Y)$ equals $Y+(3a'+1)/2$ and $-Y+(a'-1)/2$, respectively. Thus
\begin{equation}\label{eq:flip_collatz}
 \eta_{j+1}^{(1)}=(-1)^{(a'-1)/2}\eta_j\eta_{j+1}^{(0)} .
\end{equation}
Let $u'=\mathbb Q(\eta_j=+1\mid V_j,\mathcal F_j)$ and let $d_\pm$ be the two conditional means of $\eta_{j+1}^{(0)}$ given the branch $\eta_j=\pm1$. Assign arbitrary means in $[-1,1]$ to empty branches. Each occupied branch determines $V_{j+1}$, so $|d_\pm|=1-2x_{j+1}$ on that child. The current kernel leaves the internal distribution of either branch unchanged.

\para{Conditional variance}
Write $K_b^\pm$ for the rows of this kernel on bit $b$ and $\alpha_b=u'K_b^++(1-u')K_b^-$. In general $\alpha_b$ differs from $P(b_j=b\mid\mathcal F_j)$. The channel construction gives $K_b^\pm\ge2\kappa P(b_j=b\mid\mathcal F_j)$. Put $M=\E_{\mathbb Q}[\eta_{j+1}\mid V_{j+1},\mathcal F_{j+1}]$. Average $\operatorname{Var}(M\mid V_j,\mathcal F_{j+1})$ over the current bit given $V_j,\mathcal F_j$. By Bayes' formula and~\eqref{eq:flip_collatz}, the result is
\[
 \sum_{b:\alpha_b>0}\frac{u'(1-u')K_b^+K_b^-}{\alpha_b}
 (d_+-(-1)^b d_-)^2
 \ \ge\ 4\kappa\min(p_j,1-p_j)u'(1-u')(d_+^2+d_-^2).
\]
Here $K_b^+K_b^-/\alpha_b\ge\min(K_b^+,K_b^-)$ and a forced bit makes the lower bound zero. Total variance and the second derivative $-1/(1-m^2)$ of $h((1+m)/2)$ show that $J_{j+1}$ is at least half the expectation of the displayed variance. Since $u'(1-u')(d_+^2+d_-^2)\ge x_j[u'd_+^2+(1-u')d_-^2]$, averaging before the current bit gives
\begin{equation}\label{eq:transfer_J}
 J_{j+1}\ge\kappa\E_{\mathbb Q}[(1-|2p_j-1|)x_j(1-2x_{j+1})^2].
\end{equation}

\para{Two bounds on a single reward}
Put $N_{\rm out}=\sum_j\Prb_\nu(x_j\notin[l,r])$ and $\zeta=[De-H_\nu(Z'\mid A_i^*)]_+=o(D)$. By concavity and symmetry of $R_\beta$, $\E R_\beta(q_j)\ge\E_\nu R_\beta(x_j)$. Applying the tangent at $e$ and retaining $B(x_j)$ gives the first entry in the maximum below. Applying the tangent directly to $h(q_j)$ retains $dJ_j$. In~\eqref{eq:transfer_J}, each level outside the interval removes at most two adjacent pairs and the bias costs at most $T_P$ in the count. Here $(1-b)\mathbf1_G\ge\mathbf1_G-b$ for $0\le b\le1$ suffices, without independence. Hence
\[
\begin{aligned}
 W&\ge Df_\beta(e)-d\zeta+
 \max\{A_0N_{\rm out},A_1(D-1-2N_{\rm out}-T_P)\}\\
 &\ge Df_\beta(e)-d\zeta+\Delta(D-1-T_P).
\end{aligned}
\]
The last line uses weights $2A_1/(A_0+2A_1)$ and $A_0/(A_0+2A_1)$. In~\eqref{eq:transfer_W}, Jensen bounds the overlap loss by $D|\lambda|(1-2\psi(e-\zeta/D))$. Thus the center of the lower deviation bound becomes
\[
 D[f_\beta(e)+\Delta-|\lambda|(1-2\psi(e-\zeta/D))]-d\zeta-\Delta
\]
with $\beta+\Delta$ in place of $\beta$ in the tail. This center is independent of $P$.

\para{Physical law}
Apply the bound conditionally on the good first prefix with a deviation equal to a small fixed fraction of $L$. Use~\eqref{eq:two_price} and pay at most $|\lambda|\varepsilon H$ on the first block. At $h=H+D$ let $\mathcal I$ be the surviving first-block indices. The restricted physical log sum is
\[
 \log\sum_{i\in\mathcal I}a_i,\qquad
 a_i=2^{-L}\exp\left\{\beta S_{i,h}+
 \lambda\sum_{j<h}\sigma_j^{r_a}\sigma_j^i\right\}.
\]
These weights are known at time $h$. Start the continuation with them and update only by the future score factors. For the remaining fair bits the log-sum drift of Section~\ref{sec:prefix_extension} is nonnegative without coupling, its centered sum has variance at most $\beta^2(n-H-D)$, and the remaining overlap costs at most $|\lambda|(n-H-D)$. Bounded normalized physical logarithms allow passage to expectations. Let all tolerances tend to zero. The uncoupled zero option follows from the same drift starting at time zero. This proves~\eqref{eq:transfer_bound}.
\end{proof}

\begin{remark}[Zero information excess]
Take $A_i^*=1$, $B'_i=2^{D-k}i$ for uniform $0\le i<2^k$, $k=\lfloor De/\log2\rfloor$. The cap is $2^{-k}$ for every $U$. The first $D-k$ signs are determined by the observed past and the remaining hidden bits are conditionally fair. Thus all $J_j$ vanish even under reconstruction, while $W/D\to eg/\log2>f_\beta(e)$. The strict improvement here comes from the dispersion of the conditional entropies. This example concerns affine block inputs.
\end{remark}

\subsection{Optimization and separation of the sufficient horizons}\label{sec:transfer_range}
For fixed $\alpha,\beta>0$ define $T_{\rm ent}$ and $T_{\rm ar}$ by the supremum convention of Theorem~\ref{thm:two_blocks}, allowing the adaptive bound alone or the respective positive gain in~\eqref{eq:transfer_bound}. Each covers the interval from $\tau_c$ up to its open right endpoint. Indeed the interpolation of Section~\ref{sec:adaptive_width} keeps the window parameters fixed and never increases $C$. All strict gains persist to the right by continuity.

\begin{proposition}[Comparison of horizons]\label{prop:transfer_range}
One has $T_2\le T_{\rm ent}\le T_{\rm ar}<2\tau_c$. Both weak inequalities are strict when $\alpha\ge(1+c_3)/(2(1+a))$. A separate short-window comparison gives
\begin{equation}\label{eq:arith_separation}
 T_2(0.215,0.8)<4.484<4.594<T_{\rm ent}(0.215,0.8)<4.595<T_{\rm ar}(0.215,0.8).
\end{equation}
\end{proposition}
\begin{proof}
For the stopping rule of~\eqref{eq:two_slack}, $r<r_*<q_e$, so $R_2\le srg<sq_e g\le s f_\beta(e)/2$. For the upper endpoint, approaching $2\tau_c$ forces $w\to0$, $u\to1$ as in Section~\ref{sec:adaptive_width}. Then $E\le c_3pw\log2$ and $sf_\beta(e)\le Eg/\log2$. Also $\Delta\le A_1\le\kappa f_\beta'(\log2-)\psi(e)$ with finite endpoint derivative $\sinh^2\beta$ by~\eqref{eq:transfer_t}. Since $2\psi(e)\log2\le e$, the entire reward vanishes while the type cost tends to $\log2$.

For fixed preparation and $p$, the generic reward and the positive locking lower bound derived from it are both optimized at
\[
 s=\min(\alpha-w,c_3pw)
\]
whenever $E>0$ is possible. Up to saturation $e=\log2-wF(p)/s$ increases. Thereafter $E$ is constant, and $s f_\beta(E/s)$ and $s\psi(E/s)$ decrease by convexity. This argument makes no optimization claim about the arithmetic correction. Put $e_p=\log2-F(p)/(c_3p)$, $A_\beta(p)=\beta(2p-1)-I(p)$ and define on $[1/2,1]$ by continuity
\[
\begin{aligned}
 K_2&=\max\{g,\max_p[A_\beta(p)+c_3p\,\psi(e_p)g]\},\\
 K_{\rm ent}&=\max_p[A_\beta(p)+c_3p f_\beta(e_p)] .
\end{aligned}
\]
These bound the respective gross rewards per unit width. The thermal choice $p_\beta$ gives $K_{\rm ent}>g$. If $K_2>g$ its maximizer is interior, since its endpoint values inside the maximum are $c_3g/4$ and $\beta-\log2$. Equation~\eqref{eq:transfer_chord} gives $K_{\rm ent}>K_2$ there as well. A maximizer $p_{\rm opt}$ of the generic expression is interior since its endpoints give $c_3g/2$ and $\beta-\log2$. The arithmetic reward per unit width at $p_{\rm opt}$ and saturation is $K'=K_{\rm ent}+c_3p_{\rm opt}\Delta>K_{\rm ent}$, evaluated at $e_{p_{\rm opt}}$.

Apply the following comparison successively to $(K_2,K_{\rm ent})$ and $(K_{\rm ent},K')$, written $(K_0,K_1)$. Approach the earlier horizon by positive choices. With $b=\delta/(1-w)$, $Q_*=u+b\rho\theta<1$, $c=C/(1-w)$, we have
\[
 wK_0>(1-w)c,\quad \tau=(1-w)Q_*/a-w,\quad
 w<(1-a\tau)/(1+a)<1/2.
\]
Widths are bounded away from zero along the tail. Otherwise $c\to0$ along a subsequence, $u\to1/2$, $(b\rho\theta)^2\le b\rho c/2\to0$, contradicting an earlier horizon strictly above $\tau_c$. The saturated choice fits whenever
$\alpha>(1+c_3p_{\rm opt})(1-aT_{\rm ad})/(1+a)$, in particular under the stated length condition. Keep $u,b,\rho,\theta$ fixed and reduce $w$ by the fraction $\epsilon=(K_1-K_0)/(2(K_1+K_0))$. Feasibility persists as in Section~\ref{sec:two_range}. The net gain increases over the old upper bound by $w[K_1-K_0-\epsilon(K_1+c)]>0$, while the horizon increases by $\epsilon w(1+Q_*/a)$ uniformly away from zero.

\para{Short windows}
For $(\alpha,\beta)=(.215,.8)$ the positive choices of Table~\ref{tab:transfer} give $T_{\rm ent}>4.594$ and $T_{\rm ar}>4.595$ by strictness and continuity. The cell bounds and the dual test in Appendix~\ref{app:exclusions} give $K_2\le.337551$ and $K_{\rm ent}<.45619$. Substitution in the respective exclusion tests yields strict margins at $4.484$ and $4.595$, hence on neighborhoods of those points. This proves~\eqref{eq:arith_separation}. The separation quantifies the gain from the two-step constraint within this family of bounds.

\end{proof}

\begin{table}[!htbp]
\centering\small\setlength{\tabcolsep}{4pt}
\begin{tabular}{@{}rrrrrrrrr@{}}\toprule
$\tau$ & $\alpha$ & $\beta$ & $w$ & $\delta$ & $\rho$ & $\theta$ & $p$ & $s$\\\midrule
3.975&.05&.3&.025&.81&.45&.032&.63&.025\\
4.190&.10&.5&.050&.83&.40&.070&.67&.050\\
4.410&.215&.8&.095&.875&.364&.110&.80&.120\\
4.414&.215&.8&.095&.875&.364&.110&.80&.120\\
4.590&.215&.8&.097&.902&.342&.141&.718&.1103\\
4.594&.215&.8&.09715&.9038&.34345&.1416&.7178&.11053\\
4.595&.215&.8&.09715&.904&.3432&.1416&.7178&.11053\\
4.780&.26&1&.117&.94&.25&.18&.73&.135\\\bottomrule
\end{tabular}\par\medskip
\begin{tabular}{@{}rrrrrr@{}}\toprule
$\tau$&$l$&$r$&$[G_{\rm ent}]_+/\alpha$&$G_{\rm ar}/\alpha$&Locking bound\\\midrule
3.975&.321&.452&.00277971&.00278672&.00246198\\
4.190&.215&.371&.00163186&.00172722&.00141368\\
4.410&.090&.187&.04817263&.04840826&.03436128\\
4.414&.090&.187&.04704885&.04728449&.03356359\\
4.590&.163&.282&.00102741&.00125492&.00094596\\
4.594&.164&.282&.00016166&.00038853&.00029321\\
4.595&.164&.282&0&.00003382&.00002552\\
4.780&.159&.252&.00404633&.00425706&.00317712\\\bottomrule
\end{tabular}
\caption{Exact input decimals and lower bounds rounded down. The last column uses $G_{\rm ar}/(2\alpha-w-2sq_e)$ for a uniform reference. At $\tau=4.595$ the generic net gain is negative for this choice, while $G_{\rm ar}>0.0000072720895$. Proposition~\ref{prop:transfer_range} also excludes every other generic choice there.}
\label{tab:transfer}
\end{table}

\section{Two slices of the sufficient regions}\label{sec:slices}
The zero-pressure test of Section~\ref{sec:zero_region} persists when $\tau$ increases, $\alpha$ decreases or $\beta$ decreases. Indeed, at every successful test the coefficient of $1+\tau$ in~\eqref{eq:zero_test} is negative and the term $\alpha g(m\beta)$ increases with both $\alpha$ and $\beta$. In particular, for $\tau_c<\tau<2\tau_c$ the pressure vanishes at small positive $\beta$ and has positive lower limit at large $\beta$ by Theorem~\ref{thm:positive}. Whether the last zeros of the upper and lower limiting pressures coincide remains open.

\begin{table}[!htbp]
\centering\small
\begin{tabular}{@{}rrrrrr@{}}\toprule
$\tau$&$\alpha$&$\beta$&$m$&$\delta$&Upper bound on $D_{m,\delta}$\\\midrule
6&4&.116&.8632818&.13671820&$-.00003351$\\
6&.116&.7&.8640268&.13597320&$-.00005315$\\
22.73&4&.7&.3611478&.28758687&$-.00007088$\\
7.43&.215&.8&.8195821&.18041790&$-.00008688$\\
6&4&.1&.8669008&.13309920&$-.00519119$\\
6&.1&.7&.8658751&.13412490&$-.00282244$\\
6&.215&.508&.8636645&.13633550&$-.00001244$\\\bottomrule
\end{tabular}
\caption{Pointwise zero-pressure certificates. Inputs are exact decimals. The upper bounds are rounded upward. For $\log x$ use the first 48 terms of the odd series in $(x-1)/(x+1)$ with a geometric tail. For the positive exponential arguments below 2 the Taylor remainder after degree 37 is at most twice the first omitted term. A second check bounds the maximization in $H_m$ by a tangent minorant of $I$.}
\label{tab:zerotest}
\end{table}
At $(\alpha,\beta)=(.215,.8)$ the positive lower bound extends through $\tau=4.595$ and pressure vanishes from $\tau=7.43$ onward. At $(\tau,\alpha)=(6,4)$ pressure vanishes for $\beta\le.116$. At $\beta=3.45$ the admissible free prefix $x=.154$ gives $u_\tau(x)\in(.9524133610859,.9524133610861)$ and $\liminf\varphi_{\rm q,n}>.000046871875$ by Theorem~\ref{thm:positive}. Since $F_L(0)=0$ and $F_L$ is convex for each sample, $F_L(\beta)/\beta$ is nondecreasing for $\beta>0$. Thus the positive bound extends to larger $\beta$ both in mean and with high probability. The point $(6,4,.7)$ remains undecided.

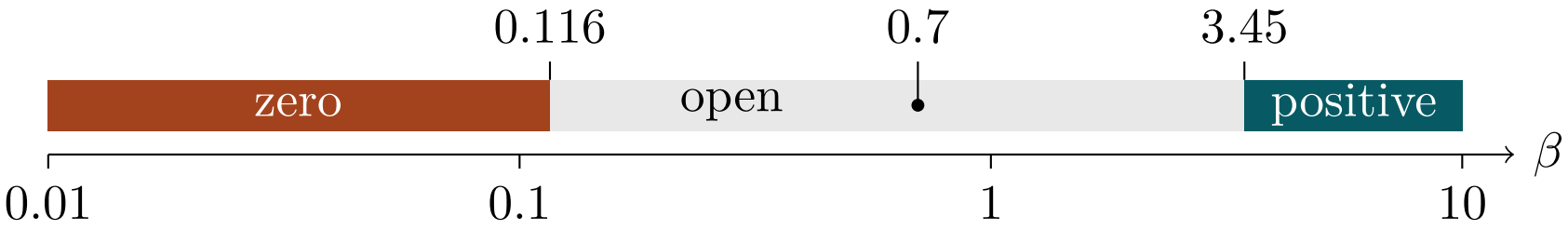
\begin{figure}[!ht]
\centering
\begin{tikzpicture}[x=3.35cm,y=1cm,font=\small]
\fill[rust] (-2,-.18) rectangle (-.93554,.18);
\fill[black!9] (-.93554,-.18) rectangle (.53782,.18);
\fill[jspblue] (.53782,-.18) rectangle (1,.18);
\node[white] at (-1.47,0){zero};
\node at (-.55,0){open};
\node[white] at (.77,0){positive};
\foreach \x/\s in {-.93554/{0.116},.53782/{3.45}}{
\draw (\x,.18)--(\x,.31) node[above]{$\s$};}
\draw[->] (-2,-.35)--(1.11,-.35) node[right]{$\beta$};
\foreach \x/\s in {-2/{0.01},-1/{0.1},0/1,1/10}
\draw (\x,-.35)--(\x,-.45) node[below]{$\s$};
\fill (-.1549,0) circle (1.3pt);
\draw (-.1549,0)--(-.1549,.31) node[above]{$0.7$};
\end{tikzpicture}
\caption{Changing the inverse temperature at fixed preparation $\tau=6$ and window length $\alpha=4$ (logarithmic axis). The same preparation admits both vanishing pressure and a positive lower limit. The marked intermediate point is unresolved by the two tests.}\label{fig:beta}
\end{figure}

\section{The cost of locking to a uniform reference}\label{sec:fp_phase}
For comparison, averaging the coupled pair partition sum before taking the logarithm gives a compensation field~\cite{Lechenault2026II}
\begin{equation}\label{eq:lambda_ann}
 \lambda_c^{\mathrm{ann}}(\beta) := -\frac{1}{2}\log\cosh(2\beta) \le 0 .
\end{equation}
Indeed the one-step factors on agreements and disagreements are $e^\lambda\cosh(2\beta)$ and $e^{-\lambda}$. We now fix the reference inside the disorder average. For a general reference temperature write
\begin{equation}\label{eq:FP_general}
 \Phi_n^{\mathrm{FP}}(\beta_a,\beta,\lambda) := \frac{1}{n}\E_{J,Z}\!\left[\sum_{r_a=0}^{2^L-1}\mu_{\beta_a,J,Z}(r_a)\log\!\left(2^{-L}\sum_{r_b=0}^{2^L-1}e^{\beta S_{r_b}(J,Z) + \lambda n\,Q(r_a,r_b;J,Z)}\right)\right].
\end{equation}
At $\beta_a=0$ this gives~\eqref{eq:FP0_def}.
\begin{equation}\label{eq:FPeq_def}
 \text{At equal temperatures,}\qquad \Phi_n^{\mathrm{FP,eq}}(\beta,\lambda) := \Phi_n^{\mathrm{FP}}(\beta,\beta,\lambda).
\end{equation}
To control the zero-field slope of $\Phi_n^{\mathrm{FP},0}(\beta,\lambda)$ uniformly in $\beta$ at fixed $\tau,\alpha$, let $q_{\beta_a,\beta,n}:=\left.\partial_\lambda\Phi_n^{\mathrm{FP}}(\beta_a,\beta,\lambda)\right|_{\lambda=0}=\E_{J,Z}[\langle Q(r_a,r_b;J,Z)\rangle_{\mu_{\beta_a,\omega}\otimes\mu_{\beta,\omega}}]$ denote the zero-field cross-overlap, writing $q_{0\beta,n}(\beta):=q_{0,\beta,n}$ at $\beta_a=0$ and $q_{\mathrm{EA},n}(\beta):=q_{\beta,\beta,n}$ at $\beta_a=\beta$.

\begin{lemma}[Uniform sub-unity bound on the zero-field quenched overlap]\label{lem:sub_unity}
Fix $\alpha>0$. For every $\tau\ge 0$, there exist constants $b>0$ and $\delta>0$ independent of~$L$ and~$\beta$ such that, for all sufficiently large~$L$ and all $\beta\ge 0$,
\begin{equation}\label{eq:q0b_bound}
 q_{\mathrm{EA},n}(0) \;\le\; 1 - 2b\delta \;<\; 1, \qquad
 q_{0\beta,n}(\beta) \;\le\; \sqrt{q_{\mathrm{EA},n}(0)\,q_{\mathrm{EA},n}(\beta)} \;\le\; \sqrt{1 - 2b\delta} \;<\; 1.
\end{equation}
\end{lemma}

\begin{proof}
We give the uniform-disorder argument of~\cite{Lechenault2026II} to specify the time scale in this bound. Track the difference $d$ of the two cumulative odd counts after the first $L$ steps. The initial difference is that of independent $\mathrm{Bin}(L,1/2)$ variables. Since both slopes are odd, a disagreement is predictable from the past and its direction is a fair sign. At disagreements the embedded walk is therefore simple symmetric, extended by independent signs if necessary. With probability bounded below by $c_0>0$ the initial difference exceeds $2\sqrt{t+n}$ by the central limit theorem. Conditional on such a start, the probability of hitting zero in the next $t+n$ steps is at most $1/4$ by the maximal inequality for the embedded walk.

We also need a bound in physical time. Extend the bit stream by fresh bits. At $d\ne0$, waiting more than $m$ steps for a disagreement requires the two states to agree modulo $2^m$. Their slope difference is an odd multiple of $3^{|d|}-1$, so this conditional probability is at most $2^{-[m-v(d)]_+}$ with $v(d)=\nu_2(3^{|d|}-1)\le2+\nu_2(|d|)$ by repeated squaring. Thus the mean waiting time is at most $v(d)+2$.

Starting at the window entrance, stop at zero or after $k\le n$ jumps, whichever comes first. The expected elapsed time is $O(k+\sqrt k\log(2+L))$ uniformly in the initial difference. To see this, condition on the entrance history and let $\sigma_i$ be elapsed time to jump $i$ and $H_0$ the first jump index with zero difference, including index zero. With $d_i$ the difference at jump index $i$, summing the conditional waiting times gives
\[
 \E[\sigma_{k\wedge H_0}\mid\mathcal G_{\rm in}]
 \le \sum_{i<k}\E[\mathbf 1_{\{i<H_0\}}(2+v(d_i))\mid\mathcal G_{\rm in}],
\]
where $\mathcal G_{\rm in}$ includes both residues and the preparation, and the summand is defined as zero after stopping. We do not condition on future avoidance. Before stopping $0<|d|\le L+t+n$. At jump index $i$ the probability of still running and having $2^j\mid d$ is at most $2^{1-j}+C/\sqrt{i+1}$ for $j\ge1$. Drop the killing and group the unimodal binomial masses of the walk into blocks of length $2^{j-1}$ on its parity lattice. The excess over the block averages sums to at most twice the largest atom. Summing over $j\le\log_2(L+t+n)$ and $0\le i<k$ gives the estimate.

Take $k=\lceil\delta n\rceil$ with $\delta>0$ small enough that the probability of exceeding $n$ steps is below $c_0/2$ for large $L$, by Markov's inequality. Intersecting with avoidance of zero gives $\Prb(D\ge\delta n)\ge b=c_0/4$. Hence $q_{\mathrm{EA},n}(0)=\E[1-2D/n]\le1-2b\delta$.

Writing $\bar\sigma_j(\omega)=2^{-L}\sum_r\sigma_j^r(\omega)$, Cauchy--Schwarz gives $q_{0\beta,n}(\beta)=n^{-1}\sum_{j=0}^{n-1}\E_\omega[\bar\sigma_j(\omega)\langle\sigma_j\rangle_{\mu_{\beta,\omega}}]\le (n^{-1}\sum_j\E[\bar\sigma_j^2])^{1/2}(n^{-1}\sum_j\E[\langle\sigma_j\rangle_{\mu_\beta}^2])^{1/2}=\sqrt{q_{\mathrm{EA},n}(0)q_{\mathrm{EA},n}(\beta)}$, and $q_{\mathrm{EA},n}(\beta)\le 1$ yields~\eqref{eq:q0b_bound}.
\end{proof}

We can now establish the following quenched locking envelopes of $\Phi_n^{\mathrm{FP},0}(\beta,\lambda)$ across $\tau_c$ and $\tau_{\mathrm{ext}}$. Note that for fixed $(\tau,\alpha,\beta)$, the convex functions $\lambda\mapsto\Phi_n^{\mathrm{FP},0}(\beta,\lambda)$ satisfy $|\partial_\lambda\Phi_n^{\mathrm{FP},0}|\le 1$ and boundedness at $\lambda=0$, so subsequential local uniform limits $\Phi^{\mathrm{FP},0}(\beta,\lambda)$ exist on~$\mathbb R$ by Arzel\`a--Ascoli. Whenever a limiting pressure and zero-field overlap appear together, we further extract a common subsequence for these bounded quantities. The overlap limit is not identified with a derivative at a nondifferentiable point of the limiting potential.

\begin{theorem}[Entropy barrier, high-field locking and a zero-pressure kink]\label{thm:fp0}
Set $t=\lfloor\tau L\rfloor$ and $n=\lfloor\alpha L\rfloor$ with $\alpha>0$ and $\beta\ge 0$.
\begin{enumerate}
\item \emph{(Subcritical entropy barrier, $0\le\tau<\tau_c$).} For every $0\le\tau<\tau_c$, zero-deficit high-coupling locking onto $\Phi=\lambda$ is impossible: every subsequential limit $\Phi^{\mathrm{FP},0}(\beta,\lambda)$ drops strictly below~$\lambda$ for all sufficiently large~$\lambda$ (and for all $\lambda>0$ when $\beta=0$), with high-coupling asymptote satisfying unconditionally
\begin{equation}\label{eq:subcrit_asymp}
\begin{aligned}
 -\frac{s_{\mathrm{cluster}}(\tau)}{\alpha}
 &\le \lim_{\lambda\to+\infty}\liminf_{L\to\infty}\big[\Phi_n^{\mathrm{FP},0}(\beta,\lambda)-\lambda\big] \\
 &\le \lim_{\lambda\to+\infty}\limsup_{L\to\infty}\big[\Phi_n^{\mathrm{FP},0}(\beta,\lambda)-\lambda\big]
 \le -\frac{s_{\mathrm{cluster}}(\tau)-s_{\mathrm{cluster}}(\tau+\alpha)}{\alpha} < 0,
\end{aligned}
\end{equation}
where both bounds coincide at $-s_{\mathrm{cluster}}(\tau)/\alpha<0$ whenever $\tau+\alpha\ge\tau_c$.
\item \emph{(Supercritical envelope and high-coupling locking, $\tau\ge\tau_c$).} At every finite $(L,t,n)$, $\Phi_n^{\mathrm{FP},0}(\beta,\lambda)$ obeys for all $\lambda\in\mathbb R$ the lower bound $\Phi_n^{\mathrm{FP},0}(\beta,\lambda)\ge\max\{\varphi_{\mathrm{q},n}(\beta)+\lambda q_{0\beta,n}(\beta),\,\lambda-n^{-1}\E_J[\HH_1(\PP_{L+t}(J))]\}$, and for all $\lambda\ge 0$ the upper bound
\begin{equation}\label{eq:fp0_ub}
 \Phi_n^{\mathrm{FP},0}(\beta,\lambda) \;\le\; \lambda + \min\!\Big\{\varphi_{\mathrm{q},n}(\beta),\;\; \varphi_{\mathrm{q},n}\big([\beta-\lambda]_+\big)\Big\}.
\end{equation}
Consequently, for every $\tau\ge\tau_c$, every subsequential limit $\Phi^{\mathrm{FP},0}(\beta,\lambda)$ satisfies $\Phi^{\mathrm{FP},0}(\beta,\lambda)\ge\lambda$ on~$\mathbb R$ and \emph{locks identically onto $\Phi^{\mathrm{FP},0}(\beta,\lambda)=\lambda$ for all $\lambda\ge\beta$}, with quenched locking threshold $\lambda_c^{\mathrm{FP},0}(\beta):=\inf\{\lambda\in\mathbb R:\Phi^{\mathrm{FP},0}(\beta,\lambda)=\lambda\}$ obeying
\begin{equation}\label{eq:lambda_c_bracket}
 0 \;\le\; \frac{\varphi_{\mathrm{q}}(\beta)}{1 - q_{0\beta}(\beta)} \;\le\; \lambda_c^{\mathrm{FP},0}(\beta) \;\le\; \beta
 \qquad \Big(\text{so }\lambda_c^{\mathrm{FP},0}(\beta)>0 \iff \varphi_{\mathrm{q}}(\beta)>0\Big),
\end{equation}
where $\varphi_{\mathrm{q}}(\beta)=\Phi^{\mathrm{FP},0}(\beta,0)$ and $1-q_{0\beta}(\beta)\ge 1-\sqrt{1-2b\delta}>0$.
\item \emph{(Unconditional first-order transition at $\lambda_c^{\mathrm{FP},0}=0$).} Whenever $\tau\ge\tau_c$ and $\varphi_{\mathrm{q},n}(\beta)\to0$ (in particular on the relative closure in Theorem~\ref{thm:zero_region} or at $\beta=0$), one has $\lim_{L\to\infty}\Phi_n^{\mathrm{FP},0}(\beta,\lambda)=\lambda$ for all $\lambda\ge 0$ ($\lambda_c^{\mathrm{FP},0}=0$), and every subsequential limit exhibits a first-order slope discontinuity at $\lambda=0$:
\begin{equation}\label{eq:kink_zero}
 D^-\Phi^{\mathrm{FP},0}(\beta,0^-) \;\le\; \sqrt{1 - 2b\delta} \;<\; 1 \;=\; D^+\Phi^{\mathrm{FP},0}(\beta,0^+).
\end{equation}
\end{enumerate}
\end{theorem}

\begin{proof}
Restricting the inner sum in~\eqref{eq:FP0_def} to $r_b\in\mathcal C_{\nu(r_a)}(J)$ (where $Q=1$, $S_{r_b}=S_{r_a}$, and $2^{-L}|\mathcal C_{\nu(r_a)}(J)|=W_{L+t}(r_a,J)$) and using $\E[S_{r_a}]=0$ gives $\Phi_n^{\mathrm{FP},0}(\beta,\lambda)\ge\lambda-n^{-1}\E_J[\HH_1(\PP_{L+t}(J))]$ for all $\lambda\in\mathbb R$, while factoring out $\ZZ_n(\omega;\beta)$ and applying Jensen's inequality under $\mu_{\beta,\omega}$ gives $\Phi_n^{\mathrm{FP},0}(\beta,\lambda)\ge\varphi_{\mathrm{q},n}(\beta)+\lambda q_{0\beta,n}(\beta)$. For $\lambda\ge 0$, $Q\le 1$ gives $\Phi_n^{\mathrm{FP},0}(\beta,\lambda)\le\lambda+\varphi_{\mathrm{q},n}(\beta)$. Furthermore, for any spin configurations, $S_{r_b}-S_{r_a}=\sum_{j:\sigma_j^{r_b}\neq\sigma_j^{r_a}}(\sigma_j^{r_b}-\sigma_j^{r_a})\le 2D(r_a,r_b)$ pointwise. Hence for $0\le\lambda\le\beta$,
\[
 \beta S_{r_b} + \lambda(n-2D) = \lambda(S_{r_b}-2D) + (\beta-\lambda)S_{r_b} + \lambda n \;\le\; \lambda S_{r_a} + (\beta-\lambda)S_{r_b} + \lambda n,
\]
which yields $\Phi_n^{\mathrm{FP},0}(\beta,\lambda)\le\lambda+\varphi_{\mathrm{q},n}(\beta-\lambda)$ via $\E[S_{r_a}]=0$. For $\lambda=\beta+h$ ($h\ge 0$), the same bound reads $\beta S_{r_b}+\lambda(n-2D)\le\beta S_{r_a}+\lambda n-2hD$, giving
\begin{equation}\label{eq:h_excess}
 \Phi_n^{\mathrm{FP},0}(\beta,\beta+h) - (\beta+h) \;\le\; \frac{1}{n}\,\E_{r_a,J,Z}\!\left[\log\!\left(\frac{1}{2^L}\sum_{r_b=0}^{2^L-1} e^{-2h D(r_a,r_b;J,Z)}\right)\right] \;\le\; 0,
\end{equation}
which establishes~\eqref{eq:fp0_ub} (since $\varphi_{\mathrm{q},n}(0)=0$).

For~(1), fix $0\le\tau<\tau_c$, $h>0$, and $\varepsilon\in(0,\frac12)$. Write $h_2$ for the binary entropy in nats, so $h_2(x)=-x\log x-(1-x)\log(1-x)$. At fixed $(J,Z)$, let $p(w):=2^{-L}\#\{r:\boldsymbol e(r;J,Z)=w\}$ be the probability mass function of $\QQ_{t,n}(J,Z)$ on $\{0,1\}^n$, with support $\mathcal S(J,Z)$ ($|\mathcal S|\le 2^n$) and Shannon entropy $\HH_1(\QQ_{t,n}(J,Z))$, and let $P_\varepsilon(w_a):=\sum_{w\in B_\varepsilon(w_a)}p(w)$ denote the mass of the Hamming ball $B_\varepsilon(w_a)=\{w\in\{0,1\}^n:\mathrm{dist}(w_a,w)\le\varepsilon n\}$ of uniform cardinality $|B_\varepsilon|=\sum_{d=0}^{\lfloor\varepsilon n\rfloor}\binom{n}{d}\le e^{n h_2(\varepsilon)}$. Splitting the sum over~$r_b$ at $D\le\varepsilon n$ vs.\ $D>\varepsilon n$ bounds $2^{-L}\sum_{r_b}e^{-2hD}\le P_\varepsilon(w_a)+e^{-2h\varepsilon n}$. By concavity of the logarithm on $\mathcal S(J,Z)$,
\[
 \sum_{w_a\in\mathcal S} p(w_a)\log\!\left(\frac{P_\varepsilon(w_a)+e^{-2h\varepsilon n}}{p(w_a)}\right)
 \;\le\; \log\!\left(\sum_{w_a\in\mathcal S} P_\varepsilon(w_a) + |\mathcal S|e^{-2h\varepsilon n}\right)
 \;\le\; \log\!\Big(|B_\varepsilon| + 2^n e^{-2h\varepsilon n}\Big),
\]
where we used $\sum_{w_a\in\mathcal S}\sum_{w\in B_\varepsilon(w_a)}p(w)\le\sum_{w\in\{0,1\}^n}p(w)|B_\varepsilon(w)|=|B_\varepsilon|$. Rearranging and substituting into~\eqref{eq:h_excess} gives
\[
 \Phi_n^{\mathrm{FP},0}(\beta,\beta+h) - (\beta+h) \;\le\; -\frac{\E_{J,Z}[\HH_1(\QQ_{t,n}(J,Z))]}{n} + \frac{1}{n}\log\!\Big(e^{n h_2(\varepsilon)} + e^{n(\log 2-2h\varepsilon)}\Big).
\]
By Theorem~\ref{thm:shannon}(2), $\liminf_{L\to\infty}n^{-1}\E[\HH_1(\QQ_{t,n})]\ge\delta_0(\tau,\alpha):=[s_{\mathrm{cluster}}(\tau)-s_{\mathrm{cluster}}(\tau+\alpha)]/\alpha>0$. Choosing $\varepsilon\in(0,\frac12)$ with $h_2(\varepsilon)\le\frac12\delta_0(\tau,\alpha)$ shows $\limsup_{L\to\infty}[\Phi_n^{\mathrm{FP},0}(\beta,\beta+h)-(\beta+h)]<0$ for all $h>(\log 2-\frac12\delta_0)/(2\varepsilon)$. For $\beta=0$, put $g(\lambda)=\Phi^{\mathrm{FP},0}(0,\lambda)-\lambda$. This function is convex and nonincreasing because the slopes of $\Phi$ are at most one, and $g(0)=0$. Choose $A>0$ with $g(A)<0$ by the large-coupling bound. Convexity gives $g(\lambda)\le(\lambda/A)g(A)<0$ for $0<\lambda<A$, and monotonicity gives $g(\lambda)\le g(A)<0$ for $\lambda\ge A$. No interchange of a derivative and the thermodynamic limit is needed. Sending $L\to\infty$, then $h\to+\infty$, and finally $\varepsilon\downarrow 0$ yields~\eqref{eq:subcrit_asymp}.

For~(2), when $\tau\ge\tau_c$, Theorem~\ref{thm:shannon}(1) gives $n^{-1}\E[\HH_1(\PP_{L+t})]\to s_{\mathrm{cluster}}(\tau)/\alpha=0$, so $\Phi^{\mathrm{FP},0}(\beta,\lambda)\ge\max\{\varphi_{\mathrm{q}}(\beta)+\lambda q_{0\beta}(\beta),\lambda\}$ on~$\mathbb R$, while~\eqref{eq:fp0_ub} gives $\Phi^{\mathrm{FP},0}(\beta,\lambda)\le\lambda$ for all $\lambda\ge\beta$, proving exact locking $\Phi^{\mathrm{FP},0}(\beta,\lambda)=\lambda$ on $[\beta,\infty)$. The deficit $\Phi^{\mathrm{FP},0}-\lambda$ is continuous and nonincreasing. The tangent lower bound excludes contact for $\lambda<0$ since $q_{0\beta}<1$. Thus the contact set is a closed ray with a nonnegative endpoint. Evaluating $\lambda=\Phi^{\mathrm{FP},0}(\beta,\lambda)\ge\varphi_{\mathrm{q}}(\beta)+\lambda q_{0\beta}(\beta)$ at $\lambda=\lambda_c^{\mathrm{FP},0}(\beta)$ and using $1-q_{0\beta}(\beta)\ge 1-\sqrt{1-2b\delta}>0$ (Lemma~\ref{lem:sub_unity}) yields~\eqref{eq:lambda_c_bracket}. Conversely, if $\varphi_{\mathrm q}(\beta)=0$ along this subsequence, then $\Phi^{\mathrm{FP},0}(\beta,0)=0$ and the endpoint must be zero.

For~(3), by hypothesis $\varphi_{\mathrm{q},n}(\beta)\to 0$, so~\eqref{eq:fp0_ub} and $\Phi^{\mathrm{FP},0}\ge\lambda$ force $\lim_{L\to\infty}\Phi_n^{\mathrm{FP},0}(\beta,\lambda)=\lambda$ for all $\lambda\ge 0$ ($D^+\Phi^{\mathrm{FP},0}(\beta,0^+)=1$), while for $\lambda<0$, $\Phi_n^{\mathrm{FP},0}(\beta,\lambda)\ge\lambda q_{0\beta,n}(\beta)\ge -|\lambda|\sqrt{1-2b\delta}$ forces $D^-\Phi^{\mathrm{FP},0}(\beta,0^-)\le\sqrt{1-2b\delta}<1$.
\end{proof}

\begin{corollary}[Positive locking threshold on an explicit domain]\label{cor:locking}
For $\beta>0$ and $\tau_c\le\tau<T_{\rm ar}(\alpha,\beta)$, every subsequential uniform-reference potential has a strictly positive threshold. More precisely, for each feasible choice in~\eqref{eq:adaptive_feasible} with $G>0$,
\begin{equation}\label{eq:lockprefix}
 0<\frac{G}{2\alpha-x}\le \lambda_c^{\mathrm{FP},0}(\beta)\le\beta .
\end{equation}
For each choice in Theorem~\ref{thm:two_blocks} with $G_2>0$,
\begin{equation}\label{eq:locktwo}
 0<\frac{G_2}{2\alpha-w-2sr_*}\le\lambda_c^{\mathrm{FP},0}(\beta)\le\beta .
\end{equation}
For each positive $G_*$ of Theorem~\ref{thm:transfer},
\begin{equation}\label{eq:lock_ar}
 0<\frac{G_*}{2\alpha-w-2sq_e}\le\lambda_c^{\mathrm{FP},0}(\beta)\le\beta .
\end{equation}
For $\tau_c\le\tau<T_+(\alpha,\beta)$, the lower bound $\max_{x\in\mathcal X_{\tau,\alpha}} B_\tau(x)/(2\alpha-x)$ also holds. The sign is opposite to that of~\eqref{eq:lambda_ann} for $\tau_c<\tau<T_{\rm ar}(\alpha,\beta)$.
\end{corollary}

\begin{proof}
For $G>0$ the lower bound~\eqref{eq:adaptive_bound} exceeds $\lambda$ for $\lambda\le0$ and for $0<\lambda<G/(2\alpha-x)$. Contact at large positive field follows from Theorem~\ref{thm:fp0}(2). Likewise~\eqref{eq:two_bound} exceeds $\lambda$ for $\lambda<G_2/(2\alpha-w-2sr_*)$ when $G_2>0$. Equation~\eqref{eq:transfer_bound} gives~\eqref{eq:lock_ar} by the same comparison. The definition of $T_{\rm ar}$ and Section~\ref{sec:transfer_range} ensure at least one positive choice throughout the indicated range. The same argument applies to $B_\tau(x)>0$ via~\eqref{eq:fp_prefix}. None of these arguments requires a sign assumption on the cross-overlap.

For the free-bit bound $B_\tau(x)/(2\alpha-x)$ the derivative has the sign of
\[
 D(x)=(2\alpha-x)B'_\tau(x)+B_\tau(x),\qquad
 D'(x)=(2\alpha-x)B''_\tau(x)<0 .
\]
Indeed $u=u_\tau(x)>1/2$ here, $B'_\tau(x)=g-aI'(u)-\ell(I'(u))$ and $B''_\tau(x)=-(a+u)^2 I''(u)/(1-x)$. If $x_*=\alpha$ in~\eqref{eq:optx}, that choice also maximizes the ratio. Otherwise $D(x_*)=B_\tau(x_*)>0$. Increase $x$ to the first zero of $D$ or to $\alpha$ if reached earlier. At an open endpoint $u\uparrow1$, $D(x)\to-\infty$, ensuring attainment.
\end{proof}

At $(\tau,\alpha,\beta)=(4,0.125,0.8)$, the pressure optimizer $x_*\simeq0.110136$ gives a locking lower bound of about $0.088311$. The longer duration $x=0.125$ improves this to $0.096516$. At $(4,0.1,0.8)$ both free-bit optimizers use the full window and give $\lambda_c^{\mathrm{FP},0}\ge0.122225$. The third row of Table~\ref{tab:adaptive} raises this lower bound to $0.15776827$.

\section{Discussion}
\label{sec:discussion}
A deletion rule based on the uniform masses can keep nearly every label and still remove the pressure. Above $\tau_c$, Corollary~\ref{cor:deletion} identifies a range in which the remaining pressure tends to zero for every fixed $\beta>0$. At the threshold the score argument gives a weaker conclusion. Under the hypotheses of Corollary~\ref{cor:rare}, take $B=A_d^c$ and $\beta\sqrt{2d/\alpha}<u<f$. Then $p(B)\to1$ in probability. The maximum score bound in its proof gives $F_L^B\le u$, so $F_L-F_L^B\ge f-u$ with probability tending to one. Neither pressure needs to have a limit for this comparison.

Counting alone also misses part of the phenomenon. In the slice of Figure~\ref{fig:bands}, at $\tau=7.5$ exponentially many candidates remain, but the cost of reaching those that have kept their width defeats the window gain. At $\tau=4.595$ the two-step constraint makes a quantitative difference. It forces additional gain beyond the guarantee available from entropy alone in our variational family.

Two questions remain even for this one slice. Do the upper and lower limiting pressures have the same zero set? Does the pressure itself converge throughout the intervening region? A different question concerns the Gibbs weights within the rare set. The mass estimate allows both concentration on a single class and competition among many. Distinguishing them requires joint control of scores and entry masses.

\para{Two ways to ask about competitors}
At $(7.5,.215,.8)$ the witness at $\tau=7.43$ gives $D_{m,\delta}\simeq-.00148507$. Meanwhile the lower bound on $L^{-1}\log U_t$ in Corollary~\ref{cor:count} is about $.01105$ before the arbitrary loss $\varepsilon$. The fixed-disorder selection theorem of~\cite{Gibbs} then gives one dominant entry class. This leaves the competition inside the rare set at $4.595$ open. What changes if we average the coupled two-replica weight over both labels and disorder before taking its logarithm? In that experiment a compensating field preserves the uniform preparation and allows two overlap sectors at the same point $7.5$~\cite{Lechenault2026II}.
In fact the two protocols can be distinguished from the disorder alone there, while their overlap laws retain common mass at one~\cite{Gibbs}. The choice of normalization is therefore experimentally visible even before inspecting the competing paths.

\subsection*{Statements and Declarations}
\para{Funding}
No specific funding was received for this work.

\para{Competing Interests}
The author declares no competing interests.

\para{Data and Code Availability}
Both figures display theoretical bounds. The source distribution includes the numerical inputs and rational checks for selected inequalities in the tables. No sampled trajectories enter the main results.

\para{AI Use Declaration}
Automated language and coding assistants were used during manuscript preparation and verification. The author retains full responsibility for the mathematical arguments, computations, citations, and final manuscript.

\appendix
\section{Fourier estimates for delayed parity weights}\label{app:filter}

We prove Lemma~\ref{lem:delayed} for the shortened map~\eqref{eq:T_def}. For any depth $h$ use the densities $f_{h,d}$ of~\eqref{eq:delayed} with $h_0$ replaced by $h$, and put $F_h=\widehat f_{h,0}$. If $e_i$ are the successive parities of $z$ and $C_i=\sum_{v<i}e_v$, inversion of the affine recursion gives, for $s\le h$,
\begin{equation}\label{eq:invert_filter}
 z\equiv c(e_{<s})+2^s3^{-C_s}T^s(z)\pmod{2^h},
 \qquad c(e_{<s})=-\sum_{i<s}2^i e_i3^{-C_{i+1}} .
\end{equation}
All inverses are taken modulo the indicated power of two. At $s=h$ this also proves the parity bijection by counting. Under density $f_{h,d}$ relative to uniform measure, the parities are independent, fair up to time $d$ and then Bernoulli with parameter $p=(1+\tanh\beta)/2$.

Write a nonzero frequency at depth $h_0$ as $2^{h_0-h}j$, with $j$ odd. Its character depends only on the first $h$ parities. The coefficient is zero if $d\ge h$. For $d\le s\le h$ the conditional character expectation given the first $s$ parities is
\begin{equation}\label{eq:conditional_character}
 e^{-2\pi i j c(e_{<s})/2^h} F_{h-s}(j3^{-C_s}),
\end{equation}
where $F_0=1$. The translation depends on the entire prefix. We take absolute values before grouping by $C_s$.

\subsection{High temperature and the crossover}

Suppose $1/2<p\le\log 2/\log 3$. Set $R=\lceil\log_2 L\rceil$. For $h<R$ at most $R$ terms contribute to the average and each has modulus at most one. For $h\ge R$ set $s=h-R$. Delays $s<d<h$ cost at most $R/M$. For $0\le d\le s$, $C_s$ has law $X_d=\mathrm{Bin}(d,1/2)+\mathrm{Bin}(s-d,p)$ with independent summands. For $m=\min(M,s+1)$ and $0\le l\le s$ we claim
\begin{equation}\label{eq:bin_tel}
 (p-1/2)\sum_{d=0}^{m-1}\Prb(X_d=l)=A_0-A_m\le1,\qquad
 A_d=\Prb\{\mathrm{Bin}(d,1/2)+\mathrm{Bin}(s+1-d,p)\ge l+1\}.
\end{equation}
Indeed, the two tails $A_d,A_{d+1}$ share $s$ trials with sum distributed as $X_d$. Replacing the last biased trial by a fair trial only changes the event when this sum equals $l$. Thus $A_d-A_{d+1}=(p-1/2)\Prb(X_d=l)$. This includes $s=0$ and the last comparison with $A_{s+1}$ when $m=s+1$. The divisor in the delayed average remains $M$.

For $R\ge3$ the order of $3$ modulo $2^R$ is $2^{R-2}$, since $v_2(3^{2^i}-1)=i+2$ for $i\ge1$ by successive factorization. Each odd frequency $j3^{-l}$ occurs at most $1+s/2^{R-2}\le1+4x$ times. Put $\kappa=1+(2p-1)^2$. Parseval and the product law give total squared Fourier mass $\kappa^R$. Projection gives $F_R(2k)=F_{R-1}(k)$, hence
\[
 \sum_{k\ {\rm odd}\bmod 2^R}|F_R(k)|^2
 =\kappa^R-\kappa^{R-1}=4(p-1/2)^2\kappa^{R-1}.
\]
Applying~\eqref{eq:conditional_character}, then~\eqref{eq:bin_tel} and Cauchy--Schwarz on the odd frequencies, yields
\[
 M\Delta_L\le R+\frac{1+4x}{p-1/2}\sum_{k\ {\rm odd}\bmod 2^R}|F_R(k)|
 \le R+2(1+4x)(2\kappa)^{(R-1)/2}.
\]
The apparent singularity at $p=1/2$ cancels. With $\eta=\log_2(1+4a^2)<1/5$ one obtains $L^{3/5}\log L\,\Delta_L^2=O_x(L^{-1/5+\eta}\log L)=o(1)$ uniformly in this range. At $p=1/2$ the densities are constant.

\subsection{Odd frequencies above the crossover}\label{app:odd}

Fix $\log 2/\log 3<p<1$. We show that, for every $A>0$,
\begin{equation}\label{eq:odd_decay}
 \sup_{k\ {\rm odd}}|F_h(k)|\le C_{A,p}(1+h)^{-A}.
\end{equation}
The conditioning on pair sums is inspired by the Fourier argument for a different, $3$-adic law in Tao~\cite[Section~7]{TaoCollatz}. We give the dyadic stopping argument in full.

\para{Pair conditioning}
Under $f_{h,0}$ let $D_j=e_{2j}+e_{2j+1}$, $l_j=\sum_{i<j}D_i$, $r_j=h-2j$, and let $z_j$ denote the centered integer representative of $k3^{-(l_j+1)}$ modulo $2^{r_j}$. The pair sums are independent with law $\mathrm{Bin}(2,p)$. At fixed sums, the orders of the pairs with $D_j=1$ are independent and equiprobable. By~\eqref{eq:invert_filter} the two phases differ, in turns and up to sign, by $z_j/2^{r_j}$ and leave subsequent terms unchanged. Conditioning also on any final unpaired bit gives
\[
 |F_h(k)|\le G_h(k):=\E\prod_{j<\lfloor h/2\rfloor}c_j,\qquad
 c_j=\begin{cases}|\cos(\pi z_j/2^{r_j})|,&D_j=1,\\1,&D_j\ne1.\end{cases}
\]
Use the empty product convention $G_0(k)=G_1(k)=1$.
The remaining product after $j$ pairs restarts at depth $r_j$ and frequency $k3^{-l_j}$. The filtration at $j$ reveals only $D_i$ for $i<j$.

\para{Finding a large valuation}
Call $j$ small if $|z_j|\le2^{r_j}/32$. At consecutive small points, $z_j=3^{D_j}z_{j+1}$ as integers. Indeed the congruence holds modulo $2^{r_j-2}$ and the absolute difference is at most $(4+9)2^{r_j-2}/32$. Set $b_h=\lfloor\sqrt h\rfloor$, $a_h=\lceil h^{1/4}\rceil$. Stop at the first small $j<b_h$ with $v_3(z_j)\ge a_h$, and at $b_h$ if none exists. Denote this stop by $J_*$ and put $P_j=\prod_{i<j}c_i$. Uniformly in odd $k$,
\begin{equation}\label{eq:uncaught}
 \E[\mathbf 1_{\{J_*=b_h\}}P_{b_h}]=o(1).
\end{equation}
For fixed integer $r\ge1$, fewer than $r$ nonsmall points force a small run of length at least $\lfloor(b_h-r)/(r+1)\rfloor$. Without an earlier stop, the sum of the $D_i$ on its internal transitions is less than $a_h$. A binomial lower-tail estimate and a union bound over at most $b_h$ starting positions give probability $o(1)$. For the other event, put $\theta=1-2p(1-p)(1-\cos(\pi/32))<1$. The process $P_j/\theta^{N_j}$, where $N_j$ counts preceding nonsmall points, is a nonnegative supermartingale starting at one because the classification is known before revealing $D_j$. The contribution from $N_{b_h}\ge r$ is at most $\theta^r$. Let $h$ and then $r$ tend to infinity.

\para{Passage through a large power of three}
On $J_*=j<b_h$ condition on the past, write $r=r_j$ and $z_j=3^s u$ with $3\nmid u$. Then $a_h\le s\le r\log 2/\log 3$ and $|u|\le2^r3^{-s}$. Extend the fresh bits independently if needed. Let $\xi$ be the number of fresh pairs required to exceed $s$ successes, and let $d\in\{1,2\}$ be the overshoot. Choose
\[
 \frac1{2p}<\gamma<\frac{\log3}{\log4},\qquad
 c=\frac{1-2\gamma\log2/\log3}{2}>0 .
\]
The binomial tail gives $\Prb(\xi>\lfloor\gamma s\rfloor)=o(1)$ uniformly for $s\ge a_h$. For fixed integer $H$, an on-time exit leaves $r-2(\xi+H)\ge ch$ for large $h$, since $r\ge h-2b_h$. Moreover
\begin{equation}\label{eq:tiny_shift}
 |u|\,2^{-r+2(\xi+i)}\le4^H(4^\gamma/3)^s=o(1)\qquad(0\le i\le H).
\end{equation}

For any fixed period $P$, the rank $U$ of the $(s+1)$st success in the fresh bits is a sum of $s+1$ independent geometric variables with parameter $p$ on the positive integers. If $\rho_P$ is the largest modulus of a nonconstant Fourier coefficient of one such variable modulo $2P$, then $\rho_P<1$ since both 1 and 2 have positive mass. Fourier inversion bounds the total variation distance of $U\bmod 2P$ from uniform by $(2P-1)\rho_P^{s+1}/2$. Now $\xi=\lceil U/2\rceil$. For even $U$ one has $d=1$, and for odd $U$ one has $d=1$ plus the next fresh bit. Each parity maps its $P$ residues bijectively to those of $\xi$. Thus the joint law of $(\xi\bmod P,d)$ is within the same distance of a uniform residue independent of an overshoot with probabilities $(1-p/2,p/2)$. Appending the next $H$ independent pair sums preserves this estimate. This comparison is made before imposing the time cutoff.

\para{Contraction beyond the exit}
Write $D'_i=D_{j+\xi+i}$, $d_i=d+\sum_{v<i}D'_v$ and $R_i=r-2(\xi+i)$. On an on-time exit $3^{d_i}z_{j+\xi+i}\equiv u\bmod 2^{R_i}$, by canceling $3^s$ in the congruence defining the centered residues. For $0\le i<H$ the phase in turns satisfies
\[
 \frac{z_{j+\xi+i}}{2^{R_i}}\equiv\frac{u/2^{R_i}+a_i}{3^{d_i}}\pmod1,\qquad
 a_i\equiv-u\,2^{-r}4^{\xi+i}\pmod{3^{d_i}},\quad 0\le a_i<3^{d_i}.
\]
Take $D=2+2H$ and $P=3^{D-1}$. The powers of $4$ modulo $3^D$ run through all units congruent to 1 modulo 3, since $v_3(4^{3^j}-1)=j+1$ by cubing. In the comparison law $A_0=-u2^{-r}4^\xi\bmod 3^D$ therefore has a prescribed nonzero lowest ternary digit and independent uniform remaining digits. Also $a_i=4^i A_0\bmod3^{d_i}$.

First replace the phases on the on-time event by $a_i/3^{d_i}$, using~\eqref{eq:tiny_shift}. The idealized product is defined for all exit times using the extended bits. Drop the indicator for this nonnegative product, then apply the joint law comparison. In that law condition on $d$ and the $H$ new sums. Test the odd $1\le i<H$ with $D'_{i-1}=D'_i=1$. Each such $i$ has $d_i=d_{i-1}+1$. After revealing the low $d_{i-1}$ digits of $A_0$, the leading digit of $a_i$ is uniform by invertibility of $4^i$ modulo 3. If this digit is 1, the absolute cosine is at most $1/2$. Revealing digits successively bounds each tested factor in conditional mean by $5/6$. The pairs of sums tested are disjoint. Dropping the other factors gives, conditionally on the past at $j$,
\begin{equation}\label{eq:passage_bound}
 \E\left[\mathbf1_{\{\xi\le\lfloor\gamma s\rfloor\}}
       \prod_{i=0}^{H-1}c_{j+\xi+i}\ \bigg|\ D_{<j}\right]
 \le \left(1-\frac{[2p(1-p)]^2}{6}\right)^{\lfloor H/2\rfloor}+o(1).
\end{equation}
The product with indicator is defined as zero on a late exit. The error is at most $\pi H4^H(4^\gamma/3)^{a_h}+(2P-1)\rho_P^{a_h+1}/2$, uniformly in the stopped past and odd frequency. Here $H$ and hence $P$ stay fixed as $h\to\infty$.

\para{Restart and summation}
Cut at $S=b_h$ if $J_*=b_h$. Otherwise, with $j=J_*$ and deadline $m_s=\lfloor\gamma s\rfloor$ known at $j$, cut at $j+m_s$ for $\xi>m_s$ and at $j+\xi+H$ for $\xi\le m_s$. This is a stopping time with $ch\le h-2S<h$ for large $h$. By~\eqref{eq:uncaught}, the late-exit probability and~\eqref{eq:passage_bound}, $\E P_S$ is at most the right side of~\eqref{eq:passage_bound} plus $o(1)$. In the on-time case we have bounded all factors before the exit by one before using the exit law. The exact restart gives, for $g_v^*=\sup_{k\ {\rm odd}}G_v(k)$,
\[
 G_h(k)=\E[P_S G_{h-2S}(k3^{-l_S})]
 \le \E[P_S]\max_{ch\le v<h}g_v^* .
\]
Thus all errors multiply the remaining maximum. Given $A>0$ choose $H$ so that the constant in~\eqref{eq:passage_bound} is below $c^A/2$, then take $h$ large enough for $\E P_S\le c^A$. Strong induction using $1+v\ge c(1+h)$ proves~\eqref{eq:odd_decay}. Finally take $s=d$ in~\eqref{eq:conditional_character}. Summing over $d<h$ bounds $\Delta_L$ by $M^{-1}\sum_{v\ge1}\sup_{k\ {\rm odd}}|F_v(k)|=O_\beta(M^{-1})$. This completes the proof of Lemma~\ref{lem:delayed}.

\section{A Gibbs reference at a second temperature}
We next derive the two-temperature variational envelope for the general two-temperature Franz--Parisi potential $\Phi_n^{\mathrm{FP}}(\beta_a,\beta,\lambda)$ of~\eqref{eq:FP_general}. Define the quenched reference mean window energy per step $e_{\mathrm{q},n}(\beta_a):=n^{-1}\E_{J,Z}[\langle S\rangle_{\mu_{\beta_a,J,Z}}]=\partial_{\beta_a}\varphi_{\mathrm{q},n}(\beta_a)\in[0,1]$, and denote by $H_{\PP}(\mu_{\beta_a,\omega}):=-\sum_{\nu=1}^{\widetilde U_t(J)}\mu_{\beta_a,\omega}(\mathcal C_\nu)\log\mu_{\beta_a,\omega}(\mathcal C_\nu)$ and $H_{\QQ}(\mu_{\beta_a,\omega}):=-\sum_{w\in\mathcal S(\omega)}\mu_{\beta_a,\omega}(w)\log\mu_{\beta_a,\omega}(w)$ the quenched Gibbs Shannon entropies over the partitions $\PP_{L+t}(J)$ and $\QQ_{t,n}(J,Z)$ (with $0\le H_{\QQ}\le H_{\PP}\le\log\widetilde U_t(J)$).

\begin{theorem}[Master two-temperature variational envelope and universal post-extinction collapse]\label{thm:two_temp}
For every finite $(L,t,n)$ and all $\beta_a\ge 0$, $\beta\ge 0$:
\begin{enumerate}
\item \emph{(Exact finite-size two-temperature bracket and high-coupling identity).} For all $\lambda\ge 0$,
\begin{equation}\label{eq:two_temp_ub}
 \Phi_n^{\mathrm{FP}}(\beta_a,\beta,\lambda) \;\le\; \lambda + \min\!\Big\{\varphi_{\mathrm{q},n}(\beta),\;\; \min(\lambda,\beta)\,e_{\mathrm{q},n}(\beta_a) + \varphi_{\mathrm{q},n}\big([\beta-\lambda]_+\big)\Big\},
\end{equation}
while for all $\lambda\in\mathbb R$,
\begin{equation}\label{eq:two_temp_lb}
 \Phi_n^{\mathrm{FP}}(\beta_a,\beta,\lambda) \ge \max\!\left\{\varphi_{\mathrm{q},n}(\beta) + \lambda q_{\beta_a,\beta,n},\; \lambda + \varphi_{\mathrm{q},n}(\beta_a) + (\beta-\beta_a)e_{\mathrm{q},n}(\beta_a) - \frac{\E[H_{\QQ}(\mu_{\beta_a})]}{n}\right\},
\end{equation}
with the exact finite-size high-coupling asymptote
\begin{equation}\label{eq:two_temp_exact_inf}
 \lim_{\lambda\to+\infty}\big[\Phi_n^{\mathrm{FP}}(\beta_a,\beta,\lambda) - \lambda\big]
 = \varphi_{\mathrm{q},n}(\beta_a) + (\beta-\beta_a)\,e_{\mathrm{q},n}(\beta_a) - \frac{\E_{J,Z}\big[H_{\QQ}(\mu_{\beta_a,J,Z})\big]}{n}.
\end{equation}
\item \emph{(Equal-temperature Gibbs-reference specialization and universal $\beta_a$-collapse beyond $\tau_{\mathrm{ext}}$).} At $\beta_a=\beta$, $\max\{\varphi_{\mathrm{q},n}(\beta)+\lambda q_{\mathrm{EA},n}(\beta),\,\lambda+\varphi_{\mathrm{q},n}(\beta)-n^{-1}\E[H_{\QQ}(\mu_{\beta,\omega})]\}\le\Phi_n^{\mathrm{FP,eq}}(\beta,\lambda)\le\lambda+\varphi_{\mathrm{q},n}(\beta)$ for all $\lambda\ge 0$. Moreover, for every $\tau\ge\tau_{\mathrm{ext}}$, every $\beta_a\ge 0$, every $\beta\ge 0$, and every $\lambda\ge 0$, one has unconditionally
\begin{equation}\label{eq:universal_collapse}
 \lim_{L\to\infty}\Phi_n^{\mathrm{FP}}(\beta_a,\beta,\lambda) = \lambda .
\end{equation}
\end{enumerate}
\end{theorem}

\begin{proof}
(1)~Since $Q\le 1$ gives $\Phi_n^{\mathrm{FP}}(\beta_a,\beta,\lambda)\le\lambda+\varphi_{\mathrm{q},n}(\beta)$ and $S_{r_b}-S_{r_a}\le 2D$ gives $\beta S_{r_b}+\lambda(n-2D)\le\min(\lambda,\beta)S_{r_a}+[\beta-\lambda]_+ S_{r_b}+\lambda n$ for all $\lambda\ge 0$, averaging under $\mu_{\beta_a,\omega}$ proves~\eqref{eq:two_temp_ub}. For the lower bound, Jensen's inequality under $\mu_{\beta,\omega}$ gives $\varphi_{\mathrm{q},n}(\beta)+\lambda q_{\beta_a,\beta,n}$. Grouping microstates into window parity-word classes $w\in\mathcal S(J,Z)$ of uniform mass $p(w)$ and window action $S_w$ (which determines $S_r$ uniquely since $S_r=\sum_j(2e_j^r-1)$), we have $\mu_{\beta_a,\omega}(w)=p(w)e^{\beta_a S_w}/\ZZ_n(\omega;\beta_a)$, hence $\log p(w)=\log\mu_{\beta_a,\omega}(w)-\beta_a S_w+\log\ZZ_n(\omega;\beta_a)$. Restricting the inner sum over~$r_b$ to the window-word class $w(r_a)$ (where $D=0,Q=1,S_{r_b}=S_{w(r_a)}$, and the exact $\lambda\to+\infty$ limit of $\log[2^{-L}\sum_{r_b}e^{\beta S_{r_b}+\lambda(n-2D)}]-\lambda n$ equals $\beta S_{w(r_a)}+\log p(w(r_a))$) yields both~\eqref{eq:two_temp_lb} and the exact finite-size identity~\eqref{eq:two_temp_exact_inf} upon summing against $\mu_{\beta_a,\omega}(w)$.

(2)~Setting $\beta_a=\beta$ cancels $(\beta-\beta_a)e_{\mathrm{q},n}(\beta_a)=0$. For $\tau\ge\tau_{\mathrm{ext}}$, Theorem~\ref{thm:multifractal}(2) gives $\varphi_{\mathrm{q},n}(\beta)\to 0$ and $\varphi_{\mathrm{q},n}(\beta_a)\to 0$; by convexity of $u\mapsto\varphi_{\mathrm{q},n}(u)$ on $[0,\infty)$ (with $\varphi_{\mathrm{q},n}\ge 0$), pointwise convergence to~$0$ forces its derivative $e_{\mathrm{q},n}(\beta_a)=\partial_{\beta_a}\varphi_{\mathrm{q},n}(\beta_a)\to 0$ for every $\beta_a\ge 0$ (at $\beta_a=0$, $e_{\mathrm{q},n}(0)=0$ identically). Meanwhile, $0\le n^{-1}\E[H_{\QQ}(\mu_{\beta_a,\omega})]\le n^{-1}\E[\log\widetilde U_t(J)]\to 0$ by Lemma~\ref{lem:cone} and $H_{\QQ}\le n\log 2$. Substituting into~\eqref{eq:two_temp_ub}--\eqref{eq:two_temp_lb} proves~\eqref{eq:universal_collapse}.
\end{proof}

\section{Numerical witnesses for the lower bounds}
The following tables give the intermediate tests in the order of the constructions. Only the final arithmetic comparison is needed for the slice in Figure~\ref{fig:bands}.
\begin{table}[!htbp]
\centering\small
\begin{tabular}{@{}rrrrrr@{}}\toprule
$\beta$ & $T_+(0.01,\beta)$ & $T_+(0.05,\beta)$ & $T_+(0.1,\beta)$ & $T_\infty$ & $x_s$\\\midrule
0.1 & 3.82638 & 3.82638 & 3.82638 & 3.82638 & 0.00156\\
0.5 & 3.95685 & 3.99398 & 3.99398 & 3.99398 & 0.03379\\
0.8 & 4.06026 & 4.21096 & 4.22183 & 4.22183 & 0.07066\\
1.5 & 4.26694 & 4.65830 & 4.81122 & 4.83610 & 0.13642\\
3.0 & 4.58406 & 5.32934 & 5.68695 & 5.80746 & 0.16011\\
5.0 & 4.87767 & 5.92315 & 6.39192 & 6.45827 & 0.12728\\\bottomrule
\end{tabular}
\caption{Sufficient horizons from~\eqref{eq:Tpositive}, rounded to five decimal places. The inequality on $\tau$ is strict. The last column gives the window length at which the sufficient horizon reaches $T_\infty$.}
\label{tab:prefix_horizons}
\end{table}
\begin{table}[!htbp]
\centering\small\setlength{\tabcolsep}{4.5pt}
\begin{tabular}{@{}rrrrrrrrr@{}}\toprule
$\tau$ & $\alpha$ & $\beta$ & $x$ & $\delta$ & $\rho$ & $\theta$ & $G/\alpha$ & $G/(2\alpha-x)$\\\midrule
4.223 & 0.1 & 0.8 & 0.070 & 0.063 & 0.100 & 0.100 & 0.00073719 & 0.00056707\\
4.350 & 0.1 & 0.8 & 0.087 & 0.869 & 0.379 & 0.098 & 0.00194576 & 0.00172191\\
4.000 & 0.1 & 0.8 & 0.100 & 0.800 & 0.360 & 0.100 & 0.15776827 & 0.15776827\\
4.000 & 0.1 & 0.45 & 0.030 & 0.810 & 0.440 & 0.037 & 0.00172902 & 0.00101707\\
5.380 & 1 & 2 & 0.143 & 1.080 & 0.120 & 0.300 & 0.00118512 & 0.00063819\\
4.100 & 0.01 & 0.8 & 0.010 & 0.825 & 0.450 & 0.030 & 0.01708524 & 0.01708524\\\bottomrule
\end{tabular}
\caption{Feasible choices for Theorem~\ref{thm:adaptive}. The last two columns give lower bounds on the pressure and the locking threshold (Corollary~\ref{cor:locking}), rounded down. These are witnesses, with no numerical optimization required. Only the third row already has $\mathcal B>0$ in~\eqref{eq:duration}.}
\label{tab:adaptive}
\end{table}
\begin{table}[!htbp]
\centering\small\setlength{\tabcolsep}{4.2pt}
\begin{tabular}{@{}rrrrrrrrr@{}}\toprule
$\tau$ & $\alpha$ & $\beta$ & $w$ & $s$ & $x_{\rm eq}$ & $y$ & Pressure & Locking\\\midrule
3.930 & .050 & .30 & .0240 & .0238 & .03180373 & .069 & .00205141 & .00172133\\
4.050 & .100 & .45 & .0450 & .0550 & .05496618 & .149 & .00133814 & .00099959\\
4.100 & .100 & .50 & .0475 & .0525 & .05768167 & .181 & .00103698 & .00080130\\
4.410 & .215 & .80 & .0950 & .1200 & .10789626 & .41157 & .00125402 & .00088011\\
4.414 & .215 & .80 & .0950 & .1200 & .10789626 & .41157 & .00013025 & .00009141\\
\bottomrule\end{tabular}

\smallskip
\begin{tabular}{@{}rrrrrrr@{}}\toprule
$\tau$ & $\delta$ & $\rho$ & $\theta$ & $p$ & $r$ & $\phi$\\\midrule
3.930 & .805 & .465 & .023 & .63 & .340 & .145\\
4.050 & .820 & .435 & .045 & .69 & .190 & .210\\
4.100 & .830 & .430 & .052 & .70 & .212 & .230\\
4.410 & .875 & .364 & .110 & .80 & .117 & .330\\
4.414 & .875 & .364 & .110 & .80 & .117 & .330\\
\bottomrule\end{tabular}
\caption{Two-block witnesses beyond $T_{\rm ad}$. Inputs are exact decimals. The equivalent duration and the lower bounds on pressure and the uniform-reference locking threshold are rounded down. The second row has $s>c_3pw$. Every row has $R_1-C<0$ and both brackets in~\eqref{eq:old_exclusion} negative at the indicated $y$.}\label{tab:two}
\end{table}

\FloatBarrier
\subsection{Excluding shorter-window constructions}\label{app:exclusions}
The following estimates complete the short-window part of Proposition~\ref{prop:transfer_range}. They exclude positive witnesses in the stated variational families. They do not give upper bounds on the physical pressure.
Table~\ref{tab:transfer} supplies positive choices. To exclude $T_2$ at $\beta=0.8$, replace $g$ in the second bracket of~\eqref{eq:old_exclusion} by $K_2\le0.337551$. Both brackets are strictly negative at $y=0.4713$, $\tau=4.484$. For the remaining temperatures the same test uses
\[
\begin{array}{c|ccc}
 \beta&0.3&0.5&1\\ \hline
 y&0.0935&0.22415&0.64815\\
 \tau&3.946&4.127&4.747\\
 \text{upper bound on }K_2&0.060399&0.150033&0.486536
\end{array}
\]

We detail the tighter test for $T_{\rm ent}$ at $\beta=0.8$. On any cell $[x,x']\subset[1/2,1]$, $e_p\le e_x$ since $pI'(p)-I(p)=-\log(2(1-p))\ge0$. For $K_2$ use the exact maximum $A_\beta(\min(x',\max(x,p_\beta)))$ on each of 256 equal cells. For $K_{\rm ent}$ use the tangent bound $A_\beta(x)+(x'-x)[2\beta-\log(x/(1-x))]_+$. Bound the second term by $c_3x'q^+g$ for $K_2$ and $c_3x'R_\beta(q^+)$ for $K_{\rm ent}$, using any $q^+\le1/2$ with $h(q^+)\ge e_x$. The ceiling for $K_2$ uses the exact cell maximum throughout. For the second test, dyadic subdivision, testing~\eqref{eq:transfer_functions} at rational $t$ and stopping below $0.45619$, gives 240 cells of depth at most 13, with
\[
 K_{\rm ent}\le0.456189991<0.45619<ya(1+t_0),\qquad y=0.62275,\quad t_0=4.595.
\]
For a positive generic choice at $\tau\ge t_0$ we have $(1-w)Q_*=a(\tau+w)$ and $(1-w)c<wK_{\rm ent}<wya(1+t_0)$. Subtracting gives $(1-w)(yQ_*-c)>ya(\tau-wt_0)\ge(1-w)yat_0$. Add $\mu\ge0$ times the slack $b[I(\rho)-\rho I(1/2+\theta)]-F(u)$ to $yQ_*-c$ and maximize in $\theta$. With
\[
 S_\mu(\rho)=\mu I(\rho)+(1+\mu)\rho\,g(y/(2(1+\mu))),
\]
this gives $yQ_*-c\le yu-I(u)-\mu F(u)+c_3u S_\mu(\rho)$. The convex function $S_\mu$ is bounded above by its maximum at the cell ends. Using $F(u)\ge I(u)+j(u\log3-\log2)$ for $j=0,1$ and maximizing in $u$ gives the upper bound on $yQ_*-c-yat_0$
\[
 (1+\mu)\ell\left(\frac{y+c_3 S_\mu(\rho)-\mu j\log3}{1+\mu}\right)
   +\mu j\log2-yat_0 .
\]
Use the following parameters in each cell.
\[
\begin{array}{c|ccccc}
32\rho &[0,8]&[8,10]&[10,11]&[11,12]&[12,16]\\ \hline
\mu &0&.028&.063&.077&.535\\
j&1&1&1&1&0
\end{array}
\] Every upper bound is below $-0.000011$. Strictness persists in a neighborhood of $t_0$. This excludes all generic widths and durations there. The strict positive margins in Table~\ref{tab:transfer} give~\eqref{eq:arith_separation} by continuity. The archive supplies the rational interval checks of each inequality.

\end{document}